\documentclass[pdflatex,sn-mathphys-num]{sn-jnl}

\usepackage[utf8]{inputenc}	

\usepackage{bm}		
\usepackage{slashed}	
\usepackage{graphicx}	
\usepackage{cancel}	

\usepackage{makecell}
\usepackage{amsmath,amssymb,amsfonts}
\usepackage{amsthm}
\usepackage{mathrsfs}
\usepackage[title]{appendix}
\usepackage{textcomp}
\usepackage{manyfoot}
\usepackage{booktabs}
\usepackage{algorithm}
\usepackage{algorithmicx}
\usepackage{algpseudocode}
\usepackage{listings}

\usepackage{xcolor}
\definecolor{darkgreen}{hsb}{.333,1,.5}
\definecolor{darkblue}{hsb}{.667,1,.75}
\usepackage{hyperref}
\hypersetup{colorlinks=true,
        linkcolor=darkblue,
        linktoc=all,
        citecolor=darkgreen,
        urlcolor=darkblue}
\allowdisplaybreaks[1]
\usepackage{url}

\DeclareMathOperator{\wedgie}{\wedge}

\begin{document} 

\newcommand{\Cl}{\textrm{Cl}}
\newcommand{\EE}{E}
\newcommand{\FF}{F}
\newcommand{\GG}{G}
\newcommand{\GL}{\textrm{GL}}
\newcommand{\OO}{\textrm{O}}
\newcommand{\SL}{\textrm{SL}}
\newcommand{\SO}{\textrm{SO}}
\newcommand{\spp}{\textrm{sp}}
\newcommand{\Sp}{\textrm{Sp}}
\newcommand{\Spin}{\textrm{Spin}}
\newcommand{\SU}{\textrm{SU}}
\newcommand{\U}{\textrm{U}}

\title{Clifford(11,1) String Theory I: Geometry}

\author*[1]{\fnm{Andrew J.\ S.} \sur{Hamilton}}\email{Andrew.Hamilton@colorado.edu}
\affil*[1]{\orgdiv{JILA and Dept.\ Astrophysical \& Planetary Sciences}, \orgname{U. Colorado Boulder}, \orgaddress{\street{Box 440}, \city{Boulder}, \postcode{80309}, \state{CO}, \country{USA}}}

\author[2]{\fnm{Tyler} \sur{McMaken}}\email{tcmcmaken@umary.edu}
\affil[2]{\orgdiv{Dept.\ of Mathematics and Physics}, \orgname{University of Mary}, \orgaddress{\street{7500 University Drive}, \city{Bismarck}, \postcode{58504}, \state{ND}, \country{USA}}}

\abstract{
\unboldmath
This paper explores
tachyonic, open bosonic string theory in which fermions are not strings,
but rather reside on the D-brane boundary of open strings.
The open-string tachyon is identified with a Higgs field
transforming in the adjoint representation.
The fermions of a generation of the standard model,
including both internal and Weyl degrees of freedom,
occupy a spinor representation of $\Spin(11,1)$,
and the Brauer-Weyl algebra of tensor products of the spinors
is the Clifford algebra $\Cl(11,1)$ in 11+1 dimensions.
The Chan-Paton condition that open strings transform
in a tensor representation of the fermions at its endpoints
requires the gauge group to be the group $G^2(10) = \U(16)$
generated by multivectors of grade 2~(mod~4)
of the transverse Clifford algebra $\Cl(10)$.
The $\U(1)$ factor of $\U(16)$ generates a transverse spatial rotation
of the 3+1 large spacetime dimensions,
leaving as internal gauge group the rank 15 subgroup $\SU(16)$.
The 11+1 dimensions of the fermionic D-brane and the 15 dimensions
of the bosonic torus combine to a total of $12{+}15 = 27$ dimensions,
one more than the 26 dimensions required by bosonic string theory.
Grand symmetry breaking breaks $\SU(16)$ to
the rank 14 group $\SU(8)_R \times \SU(8)_L$,
yielding a spacetime of $12{+}14 = 26$ dimensions,
as required by bosonic string theory.
After Pati-Salam symmetry breaking to the standard model,
the 10 compact dimensions of the fermionic D-brane
become the product of a weak Calabi-Yau 2-fold and a colour Calabi-Yau 3-fold.
}




\maketitle

\newcommand{\ee}{e}	
\newcommand{\ii}{\iota}
\newcommand{\im}{i}	
\newcommand{\transpose}{\top}

\newcommand{\fback}{\mkern-1.8mu f}	
\newcommand{\pback}{\mkern-1.5mu}	
\newcommand{\mback}{\mkern-5mu}	
\newcommand{\mforward}{\mkern+9mu}	

\newcommand{\dd}{d}			
\newcommand{\dext}{\textrm{d}}		
\newcommand{\DD}{D}			
\newcommand{\bDD}{\bm{\DD}}
\newcommand{\ddi}[1]{\dd^{#1}\mkern-1.5mu}	
\newcommand{\Dext}{\textrm{D}}		

\newcommand{\binomial}[2]{\bigl(\!\begin{smallmatrix}#1\\#2\end{smallmatrix}\!\bigr)}

\newcommand{\conj}[1]{\bar{#1}}		
\newcommand{\reverse}[1]{\tilde{#1}}	
\newcommand\longconj[1]{\ThisStyle{%
  \setbox0=\hbox{$\SavedStyle#1$}%
  \stackengine{1.3\LMpt}{$\SavedStyle#1$}{\rule{\dimexpr\wd0-2\LMpt\relax}{.3\LMpt}}{O}{c}{F}{t}{S}%
}}

\newcommand{\upTup}{{\upT}{\uparrow}}
\newcommand{\upTdown}{{\upT}{\downarrow}}
\newcommand{\downTup}{{\downT}{\uparrow}}
\newcommand{\downTdown}{{\downT}{\downarrow}}
\newcommand{\Upup}{{{\Uparrow}{\uparrow}}}
\newcommand{\Downdown}{{{\Downarrow}{\downarrow}}}
\newcommand{\Downup}{{{\Downarrow}{\uparrow}}}
\newcommand{\Updown}{{{\Uparrow}{\downarrow}}}
\newcommand{\upup}{{{\uparrow}{\uparrow}}}
\newcommand{\downdown}{{{\downarrow}{\downarrow}}}

\newcommand{\alphac}{\bar{\alpha}}
\newcommand{\kc}{\bar{k}}
\newcommand{\pc}{\bar{p}}
\newcommand{\Lc}{\bar{L}}
\newcommand{\Nc}{\bar{N}}
\newcommand{\Xc}{\bar{X}}
\newcommand{\zc}{\bar{z}}

\newcommand{\spinordot}{{\mkern2mu \cdot}}

\newcommand{\ba}{\bm{a}}
\newcommand{\bA}{\bm{A}}
\newcommand{\balpha}{\bm{\alpha}}
\newcommand{\bb}{\bm{b}}
\newcommand{\bbeta}{\bm{\beta}}
\newcommand{\bB}{\bm{B}}
\newcommand{\bC}{\bm{C}}
\newcommand{\be}{\bm{e}}
\newcommand{\bedual}{\bm{\edual}}
\newcommand{\bE}{\bm{E}}
\newcommand{\bepsilon}{\bm{\epsilon}}
\newcommand{\bF}{\bm{F}}
\newcommand{\bgamma}{\bm{\gamma}}
\newcommand{\bGamma}{\bm{\Gamma}}
\newcommand{\bH}{\bm{H}}
\newcommand{\bj}{\bm{j}}
\newcommand{\bk}{\bm{k}}
\newcommand{\bkc}{\bar{\bm{k}}}
\newcommand{\bl}{\bm{l}}
\newcommand{\bldual}{\bm{\ldual}}
\newcommand{\bL}{\bm{L}}
\newcommand{\blambda}{\bm{\lambda}}
\newcommand{\bmm}{\bm{m}}
\newcommand{\bM}{\bm{M}}
\newcommand{\bn}{\bm{n}}
\newcommand{\bN}{\bm{N}}
\newcommand{\bomega}{\bm{\omega}}
\newcommand{\bp}{\bm{p}}
\newcommand{\bP}{\bm{P}}
\newcommand{\bq}{\bm{q}}
\newcommand{\bR}{\bm{R}}
\newcommand{\bS}{\bm{S}}
\newcommand{\bsigma}{\bm{\sigma}}
\newcommand{\bT}{\bm{T}}
\newcommand{\bV}{\bm{V}}
\newcommand{\bW}{\bm{W}}
\newcommand{\bx}{\bm{x}}
\newcommand{\bX}{\bm{X}}
\newcommand{\bz}{\bm{z}}
\newcommand{\bY}{\bm{Y}}

\newcommand{\edual}{\hat{e}}
\newcommand{\kdual}{\hat{k}}
\newcommand{\ldual}{\hat{l}}

\newcommand{\II}{{\cal I}}

\newcommand{\unit}[1]{\, {\rm #1}}		

\newcommand\Ttab{\rule{0pt}{2.6ex}}		
\newcommand\Btab{\rule[-1.2ex]{0pt}{0pt}}	

\newcommand{\ls}{l_\textrm{s}}

\makeatletter
\DeclareRobustCommand{\cev}[1]{%
  \mathpalette\do@cev{#1}%
}
\newcommand{\do@cev}[2]{%
  \fix@cev{#1}{+}%
  \reflectbox{$\m@th#1\vec{\reflectbox{$\fix@cev{#1}{-}\m@th#1#2\fix@cev{#1}{+}$}}$}%
  \fix@cev{#1}{-}%
}
\newcommand{\fix@cev}[2]{%
  \ifx#1\displaystyle
    \mkern#23mu
  \else
    \ifx#1\textstyle
      \mkern#23mu
    \else
      \ifx#1\scriptstyle
        \mkern#22mu
      \else
        \mkern#22mu
      \fi
    \fi
  \fi
}
\makeatother

\newcommand{\latticetilefig}{
    \begin{figure}[t!]
    \begin{center}
    \leavevmode
    \includegraphics[scale=.65]{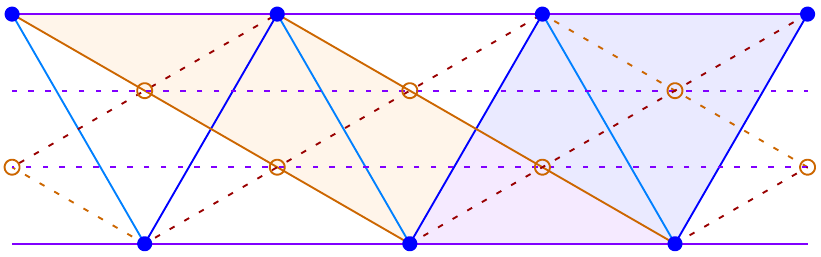}
    \caption[SU(3) tile]{
    \label{latticetile}
Standard (blue)
and self-dual $m = 1$ (orange) $\SU(n{+}1 = 3)$ lattices.
Vertices with integral coordinates are coloured blue;
those with nonintegral fraction coordinates are coloured orange.
The blue-shaded region (two equilateral triangles)
is a fundamental tile of the standard
$\SU(3)/\mathbb{Z}_3$ lattice,
generated by the two simple roots $\be_1$ and $\be_2$,
signified by the purple and blue solid lines.
Altogether there are $\frac{1}{2}n(n{+}1) = 3$ simple roots of
length squared equal to two,
signified by the purple/blue/cyan solid lines,
which represent massless gauge bosons;
the simple roots are raising operators in one direction,
lowering operators in the opposite direction,
for a total of $n(n{+}1) = 6$ degrees of freedom.
The self-dual (orange) $\SU(3)$ $\{m,k,l = 1,3,1\}$ lattice
contains spinor roots (dashed orange/maroon lines)
of length squared $(km{-}1)/k = 2/3$, equation~(\ref{spk}),
which is less than two,
which would represent tachyonic (negative mass-squared) gauge bosons
if they were present.
These tachyonic roots are eliminated by taking the $(l{=}3)$-fold cover
of the self-dual lattice.
The orange-shaded region is a fundamental tile of the
self-dual $\SU(3)/\mathbb{Z}_3$ $\{1,3,3\}$ lattice,
generated by the spinor root $l \bsigma_p = 3 \bsigma_2$
together with the simple root $\be_2$,
signified by the orange and purple solid lines.
The 3-fold cover of the self-dual lattice
is again self-dual, and its nearest-neighbour roots of length squared two
coincide with those of the standard lattice.
The group $\SU(3)/\mathbb{Z}_3$ associated with the self-dual lattice
coincides with that of the standard non-self-dual lattice,
but the direction of periodicity of the spinor root $3 \bsigma_2$
differs from that of the standard root $\be_1$.
    }
    \end{center}
    \end{figure}
}

\newcommand{\grouptab}{
    \begin{table}[t!]
    \caption[The $G^2$ group and the dimensions of its representations]{
The $G^2$ group and the dimensions of its representations \cite{Shirokov:2016}
    }
    \label{group}
    \begin{tabular}{c@{\ \,}c@{\ \,}c@{\ \,}c@{\ \,}c@{\ \,}c@{\ \,}c@{\ \,}c}
\toprule
$N$ &
$G^2(N)$ & rank & $\hat{\tfrac{1}{2}}$ & $\hat{0}$ & $\hat{1}$ & $\hat{2}$ & $\hat{3}$  
\rule[-1.2ex]{0pt}{0pt}
\\
\midrule
\phantom{1}2 &
$\U(1)$ & 1 & $2 \times 1$ & $1 \times 1$ & $1 \times 2$ & $1 \times 1$  
\\
\phantom{1}3 &
$\Sp(1)$ & 1 & $2$ & $1 \times 1$ & $1 \times 3$ & $1 \times 3$ & $1 \times 1$  
\\
\phantom{1}4 &
$\Sp(1) \times \Sp(1)$ & 2 & $2 \times 2$ & $2 \times 1$ & $2 \times 2$ & $2 \times 3$ & $2 \times 2$  
\\
\phantom{1}5 &
$\Sp(2)$ & 2 & $4$ & $2 \times 3$ & $2 \times 3$ & $2 \times 5$ & $2 \times 5$  
\\
\phantom{1}6 &
$\U(4)$ & 4 & $2 \times 4$ & $4 \times 4$ & $4 \times 3$ & $4 \times 4$ & $4 \times 5$  
\\
\phantom{1}7 &
$\Spin(8)$ & 4 & $8$ & $4 \times 9$ & $4 \times 7$ & $4 \times 7$ & $4 \times 9$  
\\
\phantom{1}8 &
$\Spin(8) \times \Spin(8)$ & 8 & $2 \times 8$ & $8 \times 9$ & $8 \times 8$ & $8 \times 7$ & $8 \times 8$  
\\
\phantom{1}9 &
$\Spin(16)$ & 8 & 16 & $8 \times 17$ & $8 \times 17$ & $8 \times 15$ & $8 \times 15$  
\\
10 &
$\U(16)$ & 16 & $2 \times 16$ & $16 \times 16$ & $16 \times 17$ & $16 \times 16$ & $16 \times 15$  
\\
11 &
$\Sp(16)$ & 16 & 32 & $16 \times 31$ & $16 \times 33$ & $16 \times 33$ & $16 \times 31$  
\\
12 &
$\Sp(16) \times \Sp(16)$ & 32 & $2 \times 32$ & $32 \times 31$ & $32 \times 32$ & $32 \times 33$ & $32 \times 32$  
\\
13 &
$\Sp(32)$ & 32 & $64$ & $32 \times 63$ & $32 \times 63$ & $32 \times 65$ & $32 \times 65$  
\\
\botrule
    \end{tabular}
    \end{table}
}

\newcommand{\outprodtab}{
    \begin{table}[t!]
    \caption[Grades $\hat{p}$ of antisymmetric and symmetric products of spinors]{
Grades $\hat{p}$ of antisymmetric and symmetric products of spinors
    }
    \label{outprod}
    \begin{tabular}{c@{\ \ }c@{\quad\ \ }c@{\ \ }c@{\ \ }c@{\quad\ }c@{\quad}c@{\ }c@{\ \ }c@{\ \ }c@{\ \ }c}
\toprule
  & \multicolumn{4}{l}{\rule[.5ex]{4.5em}{.4pt}$~~\varepsilon~~$\rule[.5ex]{4.5em}{.4pt}} & \multicolumn{4}{l}{\rule[.5ex]{4.5em}{.4pt}$~~\varepsilon_\textrm{alt}~~$\rule[.5ex]{4.5em}{.4pt}}
\\
  $N ~(\mbox{mod}~8)$
  &
  $\varepsilon$
  &
  $C$
  &
  $\{ \bepsilon_a , \bepsilon_b \} \spinordot$
  &
  $[ \bepsilon_a , \bepsilon_b ] \spinordot$
  &
  $\varepsilon_\textrm{alt}$
  &
  $C_\textrm{alt}$
  &
  $\{ \bepsilon_a , \bepsilon_b \} \spinordot$
  &
  $[ \bepsilon_a , \bepsilon_b ] \spinordot$
\\
\midrule
  \noalign{\vskip .5ex}
  $2$
  & $+$ & $+$
  & $\hat{0},\hat{1}$ & $\hat{2},\hat{3}$
  & $-$ & $+$
  & $\hat{1},\hat{2}$ & $\hat{3},\hat{0}$
\\
  $4$
  & $-$ & $+$
  & $\hat{1},\hat{2}$ & $\hat{3},\hat{0}$
  & $-$ & $-$
  & $\hat{2},\hat{3}$ & $\hat{0},\hat{1}$
\\
  $6$
  & $-$ & $-$
  & $\hat{2},\hat{3}$ & $\hat{0},\hat{1}$
  & $+$ & $-$
  & $\hat{3},\hat{0}$ & $\hat{1},\hat{2}$
\\
  $8$
  & $+$ & $-$
  & $\hat{3},\hat{0}$ & $\hat{1},\hat{2}$
  & $+$ & $+$
  & $\hat{0},\hat{1}$ & $\hat{2},\hat{3}$
\\
\botrule
    \end{tabular}
    \end{table}
}

\newcommand{\oddeventab}{
    \begin{table}[t!]
    \caption[Whether products of like- and oppositely-handed spinors have even or odd grade]{
Whether products of like- and oppositely-handed spinors have even or odd grade
    }
    \label{oddeven}
    \begin{tabular}{ccc}
\toprule
  & like-handed & oppositely-handed
\\
  $N$~(mod~4)
  & $( \bepsilon_R \bepsilon_R \spinordot
  ~\mbox{or}~
  \bepsilon_L \bepsilon_L \spinordot )$
  & $( \bepsilon_R \bepsilon_L \spinordot
  ~\mbox{or}~
  \bepsilon_L \bepsilon_R \spinordot )$
\\
\midrule
  2 & odd & even
\\
  4 & even & odd
\\
\botrule
    \end{tabular}
    \end{table}
}

\newcommand{\etab}{
    \begin{table}[t!]
    \caption[Self-dual root systems and matrices of groups of ranks 1 and 2]{
Self-dual root systems and matrices of groups of ranks 1 and 2
    }
    \label{etab}
    \begin{tabular}{c@{\ }c@{\,}c@{\,}c@{\ }c@{\,}c@{\,}c@{\,}c@{\!\!\!}c@{}}
\toprule
Group & $\be$ & $\bedual$ & $\be_i \cdot \be_i$ & $\bedual_i \cdot \bedual_i$ & $\be_i \cdot \bedual_j$ & $C$ & $C^{-1}$ & \makecell{non-tachyonic?\\simply-laced?} \\
\midrule
\Ttab
$\SU(2)$ $\{1,2,1\}$ & 
  $\begin{pmatrix}
  \tfrac{1}{2} & \mback-\tfrac{1}{2}
  \end{pmatrix}$ &
  $\begin{pmatrix}
  \tfrac{1}{2} & \mback-\tfrac{1}{2}
  \end{pmatrix}$ &
  $\{ \tfrac{1}{2} \}$ &
  $\{ \tfrac{1}{2} \}$ &
  $\begin{pmatrix}
  \tfrac{1}{2}
  \end{pmatrix}$ &
  $\begin{pmatrix}
  1
  \end{pmatrix}$ &
  $\begin{pmatrix}
  1
  \end{pmatrix}$ &
  $\times\checkmark$
\\[1ex]
$\SU(2)/\mathbb{Z}_2$ $\{1,2,2\}$ & 
  $\begin{pmatrix}
  1 & -1
  \end{pmatrix}$ &
  $\begin{pmatrix}
  1 & -1
  \end{pmatrix}$ &
  $\{ 2 \}$ &
  $\{ 2 \}$ &
  $\begin{pmatrix}
  2
  \end{pmatrix}$ &
  $\begin{pmatrix}
  1
  \end{pmatrix}$ &
  $\begin{pmatrix}
  1
  \end{pmatrix}$ &
  $\checkmark\checkmark$
\\[1ex]
$\SU(3)$ $\{1,3,1\}$ &
  $\begin{pmatrix}
  \tfrac{1}{3} & \tfrac{1}{3} & \mback-\tfrac{2}{3}
  \\[.5ex]
  0 & 1 & \mback-1
  \end{pmatrix}$ &
  $\begin{pmatrix}
  \mforward \tfrac{2}{3} & \mback-\tfrac{1}{3} & \mback-\tfrac{1}{3}
  \\[.5ex]
  -1 & \mforward 1 & \mforward 0
  \end{pmatrix}$ &
  $\{ \tfrac{2}{3} , \, 2 \}$ &
  $\{ \tfrac{2}{3} , \, 2 \}$ &
  $\begin{pmatrix}
  \tfrac{1}{3} & 0
  \\[.5ex]
  0 & 1
  \end{pmatrix}$ &
  $\begin{pmatrix}
  2 & 1
  \\
  3 & 2
  \end{pmatrix}$ &
  $\begin{pmatrix}
  \mforward 2 & \mback-1
  \\
  -3 & \mforward 2
  \end{pmatrix}$ &
  $\times\checkmark$
\\[1ex]
$\SU(3)/\mathbb{Z}_3$ $\{1,3,3\}$ &
  $\begin{pmatrix}
  1 & 1 & -2
  \\[.5ex]
  0 & 1 & \mback-1
  \end{pmatrix}$ &
  $\begin{pmatrix}
  \mforward 2 & -1 & -1
  \\[.5ex]
  -1 & \mforward 1 & \mforward 0
  \end{pmatrix}$ &
  $\{ 6 , \, 2 \}$ &
  $\{ 6 , \, 2 \}$ &
  $\begin{pmatrix}
  3 & 0
  \\[.5ex]
  0 & 1
  \end{pmatrix}$ &
  $\begin{pmatrix}
  2 & 3
  \\
  1 & 2
  \end{pmatrix}$ &
  $\begin{pmatrix}
  \mforward 2 & \mback-3
  \\
  -1 & \mforward 2
  \end{pmatrix}$ &
  $\checkmark\checkmark$
\\[2ex]
$\Spin(5)$ &
  $\begin{pmatrix}
  \tfrac{1}{2} & \mforward \tfrac{1}{2}
  \\[.5ex]
  0 & \mback-1
  \end{pmatrix}$ &
  $\begin{pmatrix}
  \mforward 1 & 0
  \\[.5ex]
  -\frac{1}{2} & \frac{1}{2}
  \end{pmatrix}$ &
  $\{ \tfrac{1}{2} , \, 1 \}$ &
  $\{ 1 , \, \tfrac{1}{2} \}$ &
  $\begin{pmatrix}
  \tfrac{1}{2} & 0
  \\[.5ex]
  0 & \tfrac{1}{2}
  \end{pmatrix}$ &
  $\begin{pmatrix}
  1 & 1
  \\
  1 & 2
  \end{pmatrix}$ &
  $\begin{pmatrix}
  \mforward 2 & \mback-1
  \\
  -1 & \mforward 1
  \end{pmatrix}$ &
  $\times\times$
\\[2ex]
$\Sp(2)/\mathbb{Z}_2$ &
  $\begin{pmatrix}
  1 & 1
  \\[.5ex]
  0 & 2
  \end{pmatrix}$ &
  $\begin{pmatrix}
  \mforward 2 & 0
  \\[.5ex]
  -1 & 1
  \end{pmatrix}$ &
  $\{ 2 , \, 4 \}$ &
  $\{ 4 , \, 2 \}$ &
  $\begin{pmatrix}
  2 & 0
  \\[.5ex]
  0 & 2
  \end{pmatrix}$ &
  $\begin{pmatrix}
  1 & 1
  \\
  1 & 2
  \end{pmatrix}$ &
  $\begin{pmatrix}
  \mforward 2 & \mback-1
  \\
  -1 & \mforward 1
  \end{pmatrix}$ &
  $\checkmark\times$
\\[2ex]
$\GG_2$ &
  $\begin{pmatrix}
  0 & \mforward1 & \mback-1
  \\[.5ex]
  1 & \mback-2 & \mforward1
  \end{pmatrix}$ &
  $\begin{pmatrix}
  1 & \mforward0 & \mback-1
  \\[.5ex]
  2 & \mback-1 & \mback-1
  \end{pmatrix}$ &
  $\{ 2 , \, 6 \}$ &
  $\{ 2 , \, 6 \}$ &
  $\begin{pmatrix}
  1 & 0
  \\[.5ex]
  0 & 3
  \end{pmatrix}$ &
  $\begin{pmatrix}
  \mforward2 & \mback-1
  \\
  \mback-3 & \mforward2
  \end{pmatrix}$ &
  $\begin{pmatrix}
  2 & 1
  \\
  3 & 2
  \end{pmatrix}$ &
  $\checkmark\times$
\\
\botrule
    \end{tabular}
    \end{table}
}

\newcommand{\notationtab}{
    \begin{table}[t!]
    \caption[Notation for $\SU(n{+}1)$ $\{m,k,l\}$ lattices]{
Notation for $\SU(n{+}1)$ $\{m,k,l\}$ lattices
    }
    \label{notation}
    \begin{tabular}{cl}
\toprule
Integer & Meaning
\\
\midrule
$p$ & index of spinor root $\bsigma_p$ with Dynkin coordinate $\{ ...0..., \overset{p}{1}, ...0... \}$ \\
$m$ & $m = n {+} 1 {-} p$ \\
$k$ & $k = (n{+}1)/m^2$ \\
$l$ & take spinor root to be $l \bsigma_p$, where $l \in [1,k]$ is a divisor of $k$
\\
\botrule
    \end{tabular}
    \end{table}
}

\newcommand{\couplingfig}{
    \begin{figure}[t!]
    \begin{center}
    \leavevmode
    \includegraphics[scale=.65]{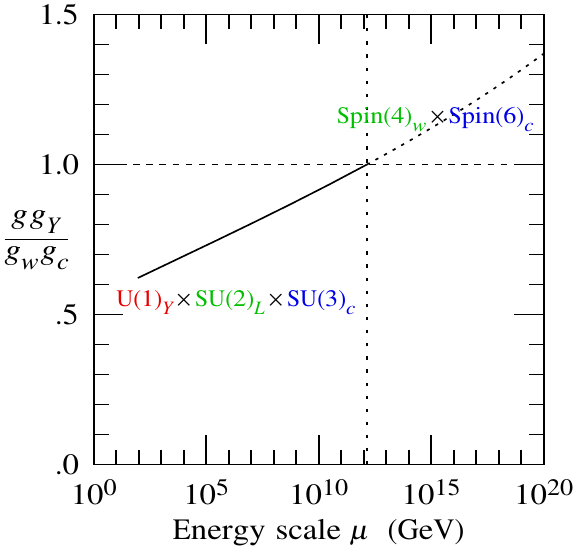}
    \includegraphics[scale=.65]{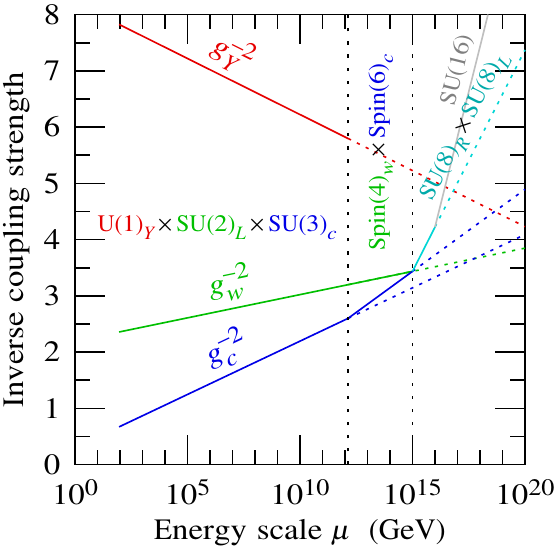}
    \caption[Running of coupling parameters with energy]{
    \label{coupling16}
Reproduced from \cite{Hamilton:2026}.
(Left)
Symmetry breaking of the Pati-Salam group $\Spin(4)_w \times \Spin(6)_c$
to the standard model should occur where $g g_Y / ( g_w g_c ) = 1$
with $g \equiv \sqrt{g_w^2 + g_c^2}$,
which happens at energy scale $\mu \approx 10^{12} \unit{GeV}$
\cite[eq.~(86)]{Hamilton:2022b}.
(Right)
Running of the standard-model coupling parameters $g_Y$, $g_w$, and $g_c$
with renormalization energy scale $\mu$, equation~(\ref{grunning}).
The solid blue line ($g_c^{-2}$) tracks the colour force $\SU(3)_c$
below the $\Spin(4)_w \times \Spin(6)_c$ transition energy,
then $\Spin(6)_c$ above the transition energy.
The solid green line ($g_w^{-2}$) tracks the weak force $\SU(2)_L$
below the transition energy,
then $\Spin(4)_w$ above the transition energy.
The weak and colour couplings $g_w$ and $g_c$ merge
at $\mu \approx 10^{15} \unit{GeV}$.
The solid cyan line tracks the gauge group $\SU(8)_R \times \SU(8)_L$
above the weak-colour merger scale $\mu \approx 10^{15} \unit{GeV}$.
Grand symmetry breaking, mediated by the grand Higgs field $\bT$,
equation~(\ref{Higgsnuvac}),
could occur at any energy at or above the merger scale
$\mu \approx 10^{15} \unit{GeV}$.
Grand symmetry breaking from $\SU(16)$,
mediated by the grand Higgs field $\bT$, equation~(\ref{Higgsnuvac}),
could occur at any energy at or above the merger scale
$\mu \approx 10^{15} \unit{GeV}$.
The grey line tracks the grand unified group $\SU(16)$
with grand symmetry breaking taken at
$\mu = 10^{16} \unit{GeV}$.
The lines are straight lines when $g^{-2}$
is plotted versus log energy.
    }
    \end{center}
    \end{figure}
}

\section{Introduction}
\label{intro-sec}

\subsection{Is supersymmetry necessary?}

Supersymmetry is commonly held to be essential to string theory.
But the continuing absence of evidence for supersymmetry
\cite{Baer:2015,Boubaa:2020,Bose:2022,Fox:2022,Constantin:2025}
prompts a reappraisal.
Before studying the present paper and its companion
\cite{Hamilton:2026b},
the reader may consult \cite{Hamilton:2026},
which confronts the claim that supersymmetry is essential to string theory.

The basic problem with supersymmetry is that it predicts an algebraic relation
\cite{Sohnius:1985}
between fermions and bosons
that does not agree with the actual algebraic relation observed
in the standard model.
In the standard model,
fermions transform in the spinor representation of the gauge group,
while gauge bosons transform in the adjoint representation.
The observed algebraic relation between fermions and gauge bosons accords
with the Brauer-Weyl (1935) \cite{Brauer:1935} theorem,
which states that the algebra of outer (tensor) products of spinors
is isomorphic to the Clifford algebra of multivectors,
in any number of spacetime dimensions.



A string theory that {\em does\/} agree with the Brauer-Weyl theorem
is classic 1970s-style open bosonic string theory,
which is expounded in detail in all the textbooks.
However, the textbooks
\cite[Ch.~4, p.~185]{Green:1987a},
\cite[\S3.7, p.~115]{Polchinski:1998a},
\cite[Ch.~4, p.~109]{Becker:2007}
all dismiss open bosonic string theory on the grounds that
(1) it does not admit fermions,
and (2) the ground state of the open string is tachyonic.

\cite{Hamilton:2026} points out the flaws in these textbook arguments.
The conclusion that bosonic string theory does not admit fermions
is premised on the assumption that fermions are themselves strings,
a precise (correct) statement being
``the spectrum (of both open and closed strings) does not contain fermions''
\cite[Ch.~4, p.~109]{Becker:2007}.
But the earliest (1970) version \cite{Susskind:1970} of string theory
envisaged fermions not as strings themselves,
but rather as the endpoints of strings.
Specifically, the strong force was conjectured to be mediated by mesons (pions)
conceived as quark-antiquark pairs joined by a string.
The theory was abandoned in favour of quantum chromodynamics (QCD)
in the mid 1970s.
However, string theory is now understood to be quintessentially a quantum
theory of gravity, and it makes sense to revisit string theory as
a theory of all the forces, not just the strong force.
In this interpretation,
it is the gluon rather than the meson
that is a quark-antiquark pair joined by a fundamental string.

As to the second objection,
it is certainly true that the ground state of the open string is tachyonic,
meaning it has negative mass squared, and is therefore unstable.
However,
the ground state of the Higgs field of the standard model,
the state where all components of the Higgs multiplet vanishes,
is similarly tachyonic.
The potential $V(\phi)$ of the electroweak Higgs field $\phi$ has,
in addition to a tachyonic negative mass squared core
$- m \phi^2$,
a stabilizing positive quartic $\lambda \phi^4$ contribution.
Consequently, the unstable ground state where $\phi = 0$ is interpreted
as a ``false'' vacuum, while the ``true'' vacuum state of the Higgs field is
displaced to a finite expectation value $\langle \phi \rangle$.
It is natural to conjecture that the open-string tachyon is the Higgs field.


Historically, that conjecture foundered on the fact that the tachyon potential
seemed to be irretrievably unstable
\cite{Samuel:1988,Kostelecky:1988,Bluhm:1989,Gerasimov:2000}.
%
%
%
However, all those calculations incorrectly ignored the coupling of the tachyon
to fermionic fields, on the grounds that,
as \cite{Kostelecky:1988} put it, the
``open bosonic string [...] cannot describe the world
since it contains no fermions.''
\cite[p.~10]{Sen:2000} state
``Since the tachyon is neutral,
the gauge field cannot acquire mass via the Higgs mechanism.''
By contrast,
the potential of the electroweak Higgs field
\cite{Sher:1989,Degrassi:2012,Buttazzo:2013,Martin:2015,Agrawal:2020,Reyes:2022,Hiller:2024}
depends crucially on the masses of the fermions and gauge bosons
to which the electroweak Higgs couples.
It is true that a Higgs field does not endow the vacuum with charge.
Nevertheless, the component of the electroweak Higgs multiplet
that acquires an expectation value carries (broken) weak charge,
and the Higgs field generates mass for the gauge bosons and fermions
to which that expectation value couples
\cite{Sher:1989,Reyes:2022}.
The masses of gauge and fermion fields generated by a Higgs field
are necessarily positive and finite, and proportional to the expectation value
$\langle \phi \rangle$ of the Higgs field.
%

It would be desirable to recalculate the potential of the open-string tachyon
including its couplings to fermions and gauge bosons,
along the lines of modern calculations of the Higgs potential,
but this is beyond the scope of the present paper.

\subsection{The Chan-Paton condition on the gauge group}
\label{chanpaton-sec}

The purpose of the present paper is to explore
what might be the possible geometry of an open bosonic string theory
that fits the standard model.
As summarized by \cite{Hamilton:2026},
the constraints imposed by open bosonic string theory,
coupled with those imposed by the standard model,
prove to be highly restrictive.

As first pointed out by
\cite{Georgi:1975,Fritzsch:1975},
the fermions of a generation of the standard model
$\U(1)_Y \times \SU(2)_L \times \SU(3)_c$
fit neatly into the spinor representation of $\Spin(10)$,
with $2^{[10/2]} = 32$ components.
The Brauer-Weyl (1935) theorem \cite{Brauer:1935} states that
the algebra of tensor products of the spinors of a spin group $\Spin(K,M)$
is isomorphic to the Clifford algebra $\Cl(K,M)$
of multivectors of grades 0 to $K{+}M$,
in any number $K{+}M$ of spacetime dimensions
\cite{Hamilton:2023a}.
Each fermion of $\Spin(10)$ is actually a massless chiral (Weyl) spinor
with two real components,
so each fermion generation contains $2^6 = 64$ real components.
The Clifford algebra whose spinor representation has dimension $2^6$
and which has one time dimension is $\Cl(11,1)$.
As emphasized by \cite{Hamilton:2022b},
the standard model and Dirac algebras are commuting subalgebras
of $\Cl(11,1)$,
in compliance with the Coleman-Mandula no-go theorem
\cite{Coleman:1967,Mandula:2015}.
The fact that the 10 dimensions of $\Spin(10)$ and the 3+1 dimensions
of the Lorentz group $\Spin(3,1)$ fit inside a Clifford algebra of just 11+1
rather than 13+1 dimensions
is a consequence of the well-known fact that standard model chirality
(right- or left-handed from the perspective of weak interactions)
coincides with Dirac chirality
(right- or left-handed from the perspective of spacetime),
implying a redundancy between the internal and Dirac algebras.

It has been understood since 1995
\cite{Polchinski:1995mt,Polchinski:1997}
that the endpoints of open bosonic strings reside on D-branes,
and that a D-brane is a nonperturbative dynamical object
that must be treated self-consistently with the strings that terminate on it.
D-branes exist in both bosonic string theory and superstring theory
\cite[\S8.7]{Polchinski:1998a}, \cite{Sen:1999a}.

In a bosonic string theory with fermions living on the D-brane boundary
of open strings,
the gauge group must satisfy the Chan-Paton \cite{Paton:1969}
condition that the group transform in a tensor representation
of the spinor representation \cite{Marcus:1987,Angelantonj:2002}.
All the textbooks cover the Chan-Paton condition
\cite[\S6.1.1, p.~292]{Green:1987a},
\cite[\S6.5, p.~184]{Polchinski:1998a},
\cite[\S6.1, p.~196]{Becker:2007}.
Physical excitations of strings are transverse,
and the Chan-Paton condition applies only to the transverse dimensions,
not to the time and longitudinal dimensions.
If the fermions transform in a spinor representation of a spin group
$\Spin(N)$ in $N$ transverse dimensions,
then the Chan-Paton condition implies \cite{Hamilton:2026} that the gauge group
is the group $G^2(N)$ generated by multivectors of grade
$\hat{2} \equiv 2$~(mod~4),
\begin{equation}
  \hat{p} \equiv p \mbox{~(mod~4)}
  \ .
\end{equation}
Commutators and anticommutators of multivectors of grade~$\hat{p}$ satisfy
\begin{subequations}
\label{commutators}
\begin{alignat}{9}
  [ \hat{p} , \hat{p} ] &= \hat{2}
  \ , \ \ &
  [ \hat{2} , \hat{p} ] &= \hat{p}
  \ , \ \ &
  [ \hat{0} , \hat{1} ] &= \hat{3}
  \ , \ \ &
  [ \hat{0} , \hat{3} ] &= \hat{1}
  \ , \ \ &
  [ \hat{1} , \hat{3} ] &= \hat{0}
  \ ,
\\
  \{ \hat{p} , \hat{p} \} &= \hat{0}
  \ , \ \ &
  \{ \hat{0} , \hat{p} \} &= \hat{p}
  \ , \ \ &
  \{ \hat{1} , \hat{2} \} &= \hat{3}
  \ , \ \ &
  \{ \hat{2} , \hat{3} \} &= \hat{1}
  \ , \ \ &
  \{ \hat{3} , \hat{1} \} &= \hat{2}
  \ .
\end{alignat}
\end{subequations}

\grouptab

Table~\ref{group},
an abbreviated version of which was given by \cite{Hamilton:2026},
gives the group $G^2(N)$ in $N$ transverse dimensions
\cite{Shirokov:2016},
and the dimensions of their (not necessarily irreducible) spinor
($\smash{\hat{\frac{1}{2}}}$) and multivector ($\hat{p}$) representations.
The notation for the groups in Table~\ref{group}
conforms to that of \cite[p.~150]{Cornwell:1997}
(and of \cite{Shirokov:2016}).
In all cases the spinor representation $\smash{\hat{\tfrac{1}{2}}}$
is the fundamental representation of the group,
while the ``bivector'' representation $\hat{2}$ is the adjoint representation
of the group, as required by Chan-Paton.
Table~\ref{group} demonstrates explicitly that the Chan-Paton
condition can be satisfied by open bosonic strings with fermionic endpoints
if the gauge group is $G^2(N)$, with any $N$.
If for example the transverse spinor representation is that of $\Spin(10)$,
as in the standard model, then the gauge group is $G^2(10) = \U(16)$.

The only known way to implement a gauge group on open bosonic strings
is for the strings to live on a self-dual, simply-laced, compact maximal torus
of the gauge group, as in heterotic superstring theory
\cite{Gross:1985a}.
The dimension of the torus equals the rank of the gauge group.
The fermions occupy a fermionic D-brane that carries
the endpoints of the open strings.
Bosonic strings necessarily live in 26 spacetime dimensions
because only in those dimensions does the conformal (Weyl) anomaly vanish
\cite{Goddard:1973,Polyakov:1981,Friedan:1986,Fujikawa:1988}.
If the fermionic D-brane has the 11+1 dimensions of the Clifford algebra
$\Cl(11,1)$,
then the bosonic compactification torus must occupy $26{-}12 = 14$ dimensions,
so the gauge group must have rank~14.

We choose not to play a game of numerology, seeking a gauge group of rank 14.
Rather, we ask in \S\ref{geomDbrane-sec}
what number of dimensions the fermionic D-brane could occupy if,
as in the standard model,
the fermions occupy a spinor representation of an internal spin group,
and fill 3+1 large spacetime dimensions satisfying the Dirac algebra
$\Cl(3,1)$ and commuting with the internal algebra
as required by the Coleman-Mandula no-go theorem
\cite{Coleman:1967,Mandula:2015}.

The conclusion is that the fermionic D-brane must have
$N$ compact dimensions with $N = 2$~(mod~8), equation~(\ref{N2mod8}),
consistent with the preference $N = 10$ of the standard model.
Including the 3+1 large spacetime dimensions, the fermionic D-brane
occupies a total of $N{+}2$ dimensions.
The bosonic compactification torus is that of the
rank $2^{N/2-1}{-}1$ subgroup
$\SU(2^{N/2-1})$ of $G^2(N) = \U(2^{N/2-1})$.
For $N = 10$, the compactification torus has dimension $2^{10/2-1}{-}1 = 15$.
The 12 dimensions of the fermionic D-brane
plus the 15 dimensions of the compactification torus come to
$12{+}15 = 27$,
one more than the number 26 of spacetime dimensions demanded by bosonic string
theory.

However, the primordial $\SU(16)$ gauge symmetry is thoroughly broken in
today's low-energy era.
As argued in \cite{Hamilton:2022b} and discussed in \S\ref{grandsym-sec},
the grand Higgs field $\langle \bT \rangle$ that broke grand symmetry is
given by equation~(\ref{Higgsnuvac}).
That grand Higgs field breaks $\SU(16)$
to $\U(1)_{rgb} \times \SU(8)_R \times \SU(8)_L$,
transformation~(\ref{SU16SU8SU8}),
in which the $\U(1)_{rgb}$ is the group of transverse rotations
of the large spacetime dimensions.
The remaining compact group $\SU(8)_R \times \SU(8)_L$ has rank 14,
for a total number $12{+}14 = 26$ of dimensions,
consistent with the requirement of bosonic string theory.

Then, in \S\ref{geomtorus-sec},
we ask what the geometry of the bosonic compactification torus looks like
if the gauge group is (a subgroup of) the $G^2(N)$ group,
as required by the Chan-Paton condition.
We show that for $N = 7,0,1,2$~(mod~8), excluding $N = 7,8,9$,
the gauge group admits compactification tori that are
self-dual, non-tachyonic, and simply-laced,
as required by a consistent string theory.

Section~\ref{holonomy-sec}
considers the holonomy group of the fermionic D-brane,
showing that it necessarily becomes a Calabi-Yau manifold
at Pati-Salam symmetry breaking to the standard model.
Finally, \S\ref{conclusions-sec} summarizes the conclusions.

We have chosen to limit the scope of this paper to the question of
the possible geometry of the fermionic D-brane
and the bosonic compactification torus,
and how those coexist with the 3+1 large dimensions of spacetime.
In a companion paper \cite{Hamilton:2026b}
we explore the string-theory aspects of the theory.

\section{Preliminaries}
\label{prelim-sec}

This section contains some preliminaries needed in the rest of the paper.
It defines the notation for spinors and multivectors,
and,
in Tables~\ref{outprod} and~\ref{oddeven},
summarizes some properties of tensor products of spinors
as a function of the number of dimensions.

Let $\bepsilon_a$ denote a basis of $2^{[N/2]}$ column spinors
of a spinor representation of $\Spin(K,M)$ with $K{+}M = N$
space+time dimensions.
The index $a$ runs over a bitcode with $[N/2]$ bits.
Each bit can be either up $\uparrow$ or down $\downarrow$,
signifying a charge of $+\tfrac{1}{2}$ or $-\tfrac{1}{2}$.

For example, the grand unified group $\Spin(10)$ has $10/2 = 5$ bits
\cite{Wilczek:1998,Baez:2009dj},
which \cite{Hamilton:2022b} calls $y,z,r,g,b$,
consisting of 2 weak bits $y,z$ and 3 colour bits $r,g,b$.
The charges $y,z,r,g,b$ are linearly related to the conventional
hypercharge $Y$, weak isospin $I_L$, and colour charges $R,G,B$
of the standard model \cite[eqs.~(2)]{Hamilton:2022b}.
The algebra acquires one extra bit, the $t$-bit, or time bit,
when the algebra is enlarged to $\Cl(11,1)$
in order to accommodate the Dirac algebra $\Cl(3,1)$
and the standard model algebra as commuting subalgebras \cite{Hamilton:2022b},
in accordance with the Coleman-Mandula no-go theorem
\cite{Coleman:1967,Mandula:2015}.

The $2^6 = 64$ spinors of a generation of the standard model,
listed in chart~(\ref{tyzrgbtab}) from \cite[chart~(18)]{Hamilton:2022b},
comprise 8 species: neutrinos $\nu$, electrons $e$,
and up $u^c$ and down $d^c$ quarks in each of 3 colours $c = r,g,b$,
\begin{equation}
\label{smfermions}
  \{ \nu , e , u^c , d^c \}
  \ .
\end{equation}
Each of the 8 species comes in $2^3 = 8$ versions,
comprising (1) all-bit-flips,
(2) right- and left-handed,
and (3) spinor and antispinor.
For example, the $t$-bit-up right-handed neutrino $\nu_\Upup$
has (1) an all-bit-flip $\nu_\Downdown$
(which is just $\nu_\Upup$
spatially rotated to point in the opposite direction),
(2) a left-handed partner $\nu_\Downup$ (flip the $y$-bit),
and (3) a conjugate antispinor partner $\bar{\nu}_\Updown$
(flip all bits but the $t$-bit).

Associated with each basis column spinor $\bepsilon_a$ is a row spinor
\begin{equation}
\label{erow}
  \bepsilon_a \spinordot
  \equiv
  \bepsilon_a^\transpose \varepsilon
  \ ,
\end{equation}
where $\varepsilon$ denotes the spinor metric
\cite{Hamilton:2023a}.
The inner product of a row spinor and a column spinor is
\begin{equation}
\label{spinorinnerprod}
  \bepsilon_a \cdot \bepsilon_b
  \equiv
  \bepsilon_a^\transpose \varepsilon \, \bepsilon_b
  =
  \pm_b \delta_{\bar{a}b}
  \ ,
\end{equation}
where $\bar{a}$ denotes the bit-flip of $a$,
and the $\pm_b$ sign is the sign of the scalar product
$\bepsilon_{\bar b} \cdot \bepsilon_b = \pm 1$,
given by \cite[eqs.~(23) or (24)]{Hamilton:2023a}.
The inner product is nonzero only between a spinor and its bit-flip,
as must be the case for the inner product to be a chargeless scalar.

In even $N = 2n$ spacetime dimensions,
there are two possible choices of spinor metric,
called $\varepsilon$ and $\varepsilon_\textrm{alt}$
by \cite{Hamilton:2023a},
differing by a factor of the chiral operator $\varkappa_N$ (\ref{IN}),
\begin{equation}
  \varepsilon_\textrm{alt}
  =
  \varkappa_N \varepsilon
  \ .
\end{equation}
In the standard 3+1 dimensions of familiar spacetime,
the spinor metric is the standard Dirac metric $\varepsilon$.
In odd $N{+}1$ dimensions,
there is just one choice of spinor metric,
equal to the alternate spinor metric $\varepsilon_\textrm{alt}$ in $N$ dimensions.

Multiplying a column and a row spinor in the opposite order
yields their outer (tensor) product $\bepsilon_a \, \bepsilon_b \spinordot$,
whose charge is the integral sum $a{+}b$
of the half-integral charges $a$ and $b$ of the spinors.
Column and row spinors behave like fermionic destruction and creation
operators,
in that the products of a column spinor with column spinor
or of a row spinor with a row spinor yield nothing,
$\bepsilon_a \bepsilon_b = ( \bepsilon_a \spinordot ) ( \bepsilon_b \spinordot ) = \varnothing$
(or just 0, in the conventional notation of quantum field theory).
The trailing dot on the row spinor $\bepsilon_a \spinordot$
defined by equation~(\ref{erow})
signifies the spinor metric $\varepsilon$;
its presence ensures that the outer product
$\bepsilon_a \, \bepsilon_b \spinordot$ transforms like a multivector.
The trailing dot notation,
introduced by \cite{Hamilton:2023a},
is extremely convenient because it makes transparent
the associativity of inner and outer products of spinors:
\begin{alignat}{3}
\label{outprodtrans}
  ( \bepsilon_a \, \bepsilon_b \spinordot ) \, \bepsilon_c
  &=
  \bepsilon_a \, ( \bepsilon_b \cdot \bepsilon_c )
  &&=
  \pm_c \delta_{\bar{b}c} \bepsilon_a
  \ ,
\nonumber
\\
  \bepsilon_a \spinordot \, ( \bepsilon_b \, \bepsilon_c \spinordot )
  &=
  ( \bepsilon_a \cdot \bepsilon_b ) \, \bepsilon_c \spinordot
  &&=
  \pm_b \delta_{\bar{a}b} \bepsilon_c \spinordot
  \ .
\end{alignat}

The antispinor partner of a basis spinor $\bepsilon_a$
is its conjugate $\bar{\bepsilon}_a$,
\begin{equation}
  \bar{\bepsilon}_a
  \equiv
  C \bepsilon_a
  \ ,
\end{equation}
where $C$ is the conjugation operator
\cite[\S6]{Hamilton:2023a}.
With 1 time dimension, whereas the spinor metric $\varepsilon$ flips all bits,
the conjugation operator $C$ flips all bits {\em except\/} the $t$-bit.
The conjugate spinor $\bar{\bepsilon}_a$ has all charges
except its $t$-charge opposite to those of the spinor $\bepsilon_a$.
Do not confuse the all-but-$t$-bit-flipped conjugate $\bar{\bepsilon}_a$
with the all-bit-flip $\bepsilon_{\bar{a}}$.
More generally,
the conjugate of a spinor $\psi = \psi^a \bepsilon_a$ is defined by
\begin{equation}
  \bar{\psi} \equiv C \psi^\ast
  =
  \psi^{a\ast} \bar{\bepsilon}_a
  \ .
\end{equation}
In the literature $\bar{\psi}$ is commonly used to denote
the row spinor $\bar{\psi} \spinordot$,
but that usage is potentially confusing;
in the present paper $\bar{\psi}$ is a column spinor,
and it is the antispinor partner of the column spinor $\psi$.

The Brauer-Weyl \cite{Brauer:1935} theorem states that the
algebra of outer products of column and row spinors
is isomorphic to the Clifford algebra
$\Cl(K,M)$
of multivectors of all grades in any number $K{+}M = N$ of spacetime dimensions
(\cite{Hamilton:2023a} gives a constructive proof of the Brauer-Weyl theorem).
Spinors have a natural complex structure,
so live naturally in even dimensions.
In even $N = 2n$ spacetime dimension,
the $N$ orthonormal vectors
$\bgamma^+_k$ and $\bgamma^-_k$
constitute the real and imaginary parts of a complex chiral (null) vector
$\bgamma_k$ whose complex conjugate is $\bgamma_{\bar k}$,
\begin{equation}
\label{gammakpm}
  \bgamma_k
  \equiv
  {\bgamma^+_k + \im \bgamma^-_k \over \sqrt{2}}
  \ , \quad
  \bgamma_{\bar k}
  \equiv
  {\bgamma^+_k - \im \bgamma^-_k \over \sqrt{2}}
  \ .
\end{equation}
The index $k$ runs over the $n = N/2$ charges of the algebra.
The conjugate of a multivector $\ba$ is defined by
$\bar{\ba} = C \ba^\ast C^{-1}$
where $C$ is the conjugation operator.
The chiral vectors defined by equations~(\ref{gammakpm})
are conjugates of each other,
\begin{equation}
  \bar{\bgamma}_k
  =
  \bgamma_{\bar{k}}
  \ , \quad
  \bar{\bgamma}_{\bar{k}}
  =
  \bgamma_k
  \ .
\end{equation}
The chiral vector $\bgamma_k$ and its conjugate $\bgamma_{\bar k}$
have $k$-charge respectively $+1$ and $-1$ (and no other charge).
It is convenient to regard all orthonormal vectors $\bgamma^\pm_k$ as spacelike,
and to treat a timelike vector as the product $\im \bgamma^+_k$
or $\im \bgamma^-_k$
of the commuting imaginary $\im$ and a spacelike vector $\bgamma^\pm_k$.
The scalar product of orthonormal vectors $\bgamma^\pm_k$ is Euclidean,
and the corresponding scalar product of chiral vectors is
\begin{equation}
\label{gammametric}
  \bgamma_k \cdot \bgamma_l
  =
  \tfrac{1}{2} \{ \bgamma_k , \bgamma_l \}
  =
  \delta_{\bar{k}l}
  \ .
\end{equation}
Multivectors of grade $p$ are defined to be antisymmetrized products
of $p$ vectors
\begin{equation}
  \bgamma_{[kl ... m]}
  \equiv
  \bgamma_k \wedgie \bgamma_l \wedgie ... \wedgie \bgamma_m
  \quad (p ~\mbox{factors})
  \ .
\end{equation}
Often the wedge sign $\wedgie$ is omitted when there is no ambiguity.
The charge of a multivector expressed in the chiral basis
is the sum of the charges of the factors.

A pseudoscalar $I_{k ... m}$ over $p$ charges $k ... m$ is defined to be
the grade $2p$ product of $p$ diagonal bivectors
$I_k \equiv \bgamma^+_k \bgamma^-_k = \im \bgamma_k \bgamma_{\bar k}$,
and is related to the chiral operator $\varkappa_{k ... m}$
whose square is one, $\varkappa_{k ... m}^2 = 1$, by
\begin{equation}
\label{Ikm}
  I_{k ... m}
  \equiv
  I_k ... I_m
  \equiv
  \bgamma^+_k \bgamma^-_k
  ...
  \bgamma^+_m \bgamma^-_m
  =
  \im^p
  \varkappa_{k ... m}
  =
  \im^p
  \bgamma_k \bgamma_{\bar k}
  ...
  \bgamma_m \bgamma_{\bar m}
  \ .
\end{equation}
Acting on a spinor,
the chiral operator $\varkappa_{k ... m}$ is $\pm 1$ depending
on whether the number of $k ... m$ up-bits of the spinor is even or odd,
with all-bits-up having $\varkappa_{k ... m} = +1$.
The highest grade multivector,
the product of all $N$ vectors of the algebra,
defines the pseudoscalar $I_N$,
and the associated chiral operator $\varkappa_N$ whose square is one,
$\varkappa_N^2 = 1$,
\begin{equation}
\label{IN}
  I_N
  \equiv
  I_{1...n}
  \equiv
  \bgamma^+_1 \bgamma^-_1
  ...
  \bgamma^+_n \bgamma^-_n
  =
  \im^n
  \varkappa_N
  =
  \im^n
  \bgamma_1 \bgamma_{\bar 1}
  ...
  \bgamma_n \bgamma_{\bar n}
  \ .
\end{equation}
A spinor is called right- or left-handed as its chirality $\varkappa_N$
is $+1$ or $-1$,
with all-bits-up being right-handed.

The Clifford algebra is conventionally generalized to odd
$N{+}1$ spacetime dimensions
by identifying the $N{+}1$ dimensional chiral operator with unity,
$\varkappa_{N+1} = 1$,
as in the Pauli algebra, where the pseudoscalar,
the product
$I_3 = \sigma_1 \sigma_2 \sigma_3$
of the 3 Pauli vectors $\sigma_i$,
is identified with $\im$ times the unit matrix.
Rotations generated by bivectors involving the odd extra dimension
$\bgamma_{N+1}$ flip chirality,
so chirality is an eigenstate only in even dimensions.
The fact that fermions are observed to be chiral
strongly suggests that the number $N$ of dimensions is even.
In what follows it will be assumed, unless stated otherwise, that $N$ is even.


\outprodtab

The Brauer-Weyl
\cite{Brauer:1935}
algebra includes both anticommutators
$\{ \bepsilon_a , \bepsilon_b \} \spinordot$
and commutators
$[ \bepsilon_a , \bepsilon_b ] \spinordot$,
\begin{equation}
  \{ \bepsilon_a , \bepsilon_b \} \spinordot
  \equiv
  \bepsilon_a \bepsilon_b \spinordot
  +
  \bepsilon_b \bepsilon_a \spinordot
  \ , \quad
  [ \bepsilon_a , \bepsilon_b ] \spinordot
  \equiv
  \bepsilon_a \bepsilon_b \spinordot
  -
  \bepsilon_b \bepsilon_a \spinordot
  \ .
\end{equation}
An outer product of spinors is always a product of
a column spinor on the left and a row spinor on the right.
From the iterative, constructive proof of the Brauer-Weyl theorem
by \cite{Hamilton:2023a},
it can be shown by induction that, in even $N = 2n$ spacetime dimensions,
a multivector of grade $p$
is an anticommutator ($+$) or commutator ($-$) according to the formula
\begin{equation}
  (-)^{[(s+n-p)/2]}
  \ ,
\end{equation}
where $s = 0$ and $1$
for respectively $\varepsilon$ and $\varepsilon_\textrm{alt}$.
Table~\ref{outprod} explicitly gives the grades $\hat{p}$ of
anticommutators and commutators of spinors as a function of the number
$N$ of dimensions.
Table~\ref{outprod} includes
columns labelled $\varepsilon$ or $\varepsilon_\textrm{alt}$
giving the symmetry of the spinor metric,
$\varepsilon^\transpose = \pm \varepsilon$,
which is $+$ if the spinor metric is symmetric,
$-$ if the spinor metric is antisymmetric
\cite[Table~1]{Hamilton:2023a};
and columns labelled $C$ or $C_\textrm{alt}$ giving
the symmetry of the conjugation operator
$C^\transpose = \pm C$,
which, given that the conjugation operator is unitary, $C C^\dagger = 1$,
is the same as $C C^\ast = \pm 1$,
and therefore determines whether conjugating a spinor
twice leaves it unchanged or flips its sign,
$\bar{\bar{\psi}} \equiv C ( C \psi^\ast )^\ast = C C^\ast \psi = \pm \psi$
\cite[Table~4]{Hamilton:2023a}.
Strictly, the symmetry of the conjugation operator depends on the number of
time dimensions;
column $C$ or $C_\textrm{alt}$ in Table~\ref{outprod}
is for the standard choice of 1 time dimension
(if there are no time dimensions,
then $C$ coincides with $\varepsilon$).

For odd $N{+}1$ dimensions,
Table~\ref{outprod} is the same as that for $N$
with the choice $\varepsilon_\textrm{alt}$ of spinor metric.

In even $N$ dimensions, where chirality is an eigenstate,
the algebra of symmetric and antisymmetric outer products of spinors
splits further into
outer products of like- and oppositely-handed spinors.
Outer products of like- and oppositely-handed spinors
have even or odd grade in accordance with Table~\ref{oddeven}.
Table~\ref{oddeven} holds regardless of how many of the $N$
spacetime dimensions are spacelike or timelike;
but in the situation considered in the present paper,
there is 1 time dimension.
For example,
in $\Cl(11,1)$ with the standard (Dirac-like)
antisymmetric metric $\varepsilon$,
Tables~\ref{outprod} and~\ref{oddeven}
together imply that the algebra of anticommutators
of like- and oppositely-handed spinors
yields respectively ``bivectors'' of grade $\hat{2}$
and ``vectors'' of grade $\hat{1}$.

\oddeventab

Gauge bosons are generated by the bivectors $\hat{2}$,
which are anticommutators
$\{ \bepsilon_a , \bepsilon_b \} \spinordot$
or commutators
$[ \bepsilon_a , \bepsilon_b ] \spinordot$
depending on $N$ and the choice of spinor metric
in accordance with Table~\ref{outprod}.
For the $N = 11{+}1$ dimensions of $\Cl(11,1)$,
and for the standard (Dirac) choice $\varepsilon$ of spinor metric,
gauge bosons are generated by anticommutators
$\{ \bepsilon_a , \bepsilon_b \} \spinordot$,
consistent with the demand of quantum field theory that fermionic operators
should anticommute.

\section{Geometry of the fermionic D-brane}
\label{geomDbrane-sec}

This section~\ref{geomDbrane-sec} is based in part on \cite{Hamilton:2022b}.
\cite{Hamilton:2022b}
considered the Clifford algebra $\Cl(11,1)$ in 11+1 spacetime dimensions
as a candidate for a grand unified theory that
accommodates both the standard model algebra and the Dirac algebra $\Cl(3,1)$
as commuting subalgebras of $\Cl(11,1)$,
in compliance with the Coleman-Mandula no-go theorem
\cite{Coleman:1967,Mandula:2015}.
The present paper goes beyond \cite{Hamilton:2022b},
in that the present paper imposes constraints from string theory,
and those constraints lead to different conclusions about
the gauge group (\S\ref{chanpaton-sec})
and the dimensionality of spacetime (\S\ref{pregrandsym-sec})
before grand symmetry breaking.
But the basic picture up to grand symmetry breaking (\S\ref{grandsym-sec}),
including the identity of the Higgs fields that mediate symmetry breaking,
and the running of coupling parameters (\S\ref{couple-sec}),
remains the same.

\cite{Hamilton:2022b} worked bottom-up,
starting from the standard model and working up to grand unification.
\cite{Hamilton:2022b}
concluded that $\Cl(11,1)$ admits a unique minimal
symmetry-breaking chain from the grand unified group,
through the Pati-Salam group $\Spin(4)_w \times \Spin(6)_c$
\cite{Pati:1974},
to the standard model
$\U(1)_Y \times \SU(2)_L \times \SU(3)_c$.
The associated minimal Higgs sector transforms, like the gauge bosons,
in the adjoint representation of the gauge group.
The open-string tachyon necessarily
transforms in the adjoint representation of the gauge group,
and a Higgs sector transforming in the adjoint is consistent with the
conjecture that the open-string tachyon is the Higgs field.

\cite{Hamilton:2022b} proposed that the primordial spacetime would
have 11+1 spacetime dimensions,
and that the grand unified group would be $\Spin(11,1)$,
or perhaps $\Spin(10,1)$.
Section~\ref{pregrandsym-sec} points to a different beginning,
which is that spacetime has 3+1 large spacetime dimensions throughout,
and that the primordial gauge group was $\SU(16)$,
which contains $\Spin(10)$ as a subgroup.
A feature of a Higgs field transforming in the adjoint representation
is that every massless gauge boson has a matching scalar Higgs field
available to give the gauge boson mass at symmetry breaking,
offering some flexibility in the identity of the grand unified gauge group.

One of the puzzles that emerged from the analysis of \cite{Hamilton:2022b}
concerned the 4 time-weak bivectors
$\bgamma^+_t \bgamma^\pm_k$, $k = y,z$,
which \cite{Hamilton:2022b} argued
mediated electroweak symmetry breaking.
The problem is that those 4 time-weak bivectors
did not commute with the grand Higgs scalar $\langle \bT \rangle$,
equation~(\ref{Higgsnuvac}),
that mediates grand symmetry breaking,
so those bivectors could not have generated any gauge symmetry
before grand symmetry breaking, because if they did,
then after grand symmetry breaking the associated four spin~1 gauge bosons
would combine by the Goldstone mechanism \cite{Goldstone:1962}
with four spin~0 Higgs bosons having the same symmetry,
whereas those 4 scalar bosons
apparently persisted to produce electroweak symmetry breaking.
The only way that \cite{Hamilton:2022b} were able to make sense of this
puzzle was to postulate that the primordial $\Spin(11,1)$ symmetry
was somehow broken to $\Spin(10,1)$
already prior to grand symmetry breaking,
so that $\bgamma^+_t$ did not participate in any gauge symmetry.

The analysis of \S\ref{pregrandsym-sec}
provides an elegant alternative solution to the puzzle,
which is that
the longitudinal dimension $\bgamma^+_t$ was already part of the
3+1 large spacetime dimensions, equation~(\ref{vectorsspinNg3}),
and was not available to be part of any internal gauge symmetry.

\subsection{Before grand symmetry breaking}
\label{pregrandsym-sec}

The hypothesis being pursued in this paper is that the fermionic D-brane
occupies $N$ transverse dimensions.
If the spin group of the fermions is $\Spin(10)$, then $N = 10$.
The $2^{10/2} = 32$ fermions of a generation of the standard model
are natively (before electroweak symmetry breaking)
massless chiral (Weyl) fermions.
In a spacetime frame whose time and longitudinal directions
$\im \bgamma^-_t$ and $\bgamma^+_t$
are aligned with the momentum of a fermion $\psi$ on the D-brane
(the fermion's $t$-bit is up $\uparrow$),
the $N$ compact dimensions are transverse to that frame,
and a free fermion $\psi$ evolves in $N{+}2$ dimensions,
oscillating as $\psi \sim \ee^{\im p \cdot x}$
(locally) in the time and longitudinal directions.

In the preferred $t$-bit-up frame,
the chirality of a spinor is the eigenvalue of the $N$-dimensional
chiral operator $\varkappa_N$ associated with the
$N$-dimensional pseudoscalar $I_N$, equation~(\ref{IN}).
The pseudoscalar $I_N$ commutes with all generators of $G^2(N)$.

If $N = 2$~(mod~4),
thus $N = 2, 6, 10, ...$,
then $I_N$ has grade $\hat{2}$ and belongs to the algebra of the
group $G^2(N)$,
which equals the unitary group
$G^2(N) = \U(2^{N/2-1})$ \cite{Shirokov:2016},
per Table~\ref{group}.
The pseudoscalar $I_N$ can be recognized as generating the abelian factor
$\U(1)_N$ of the gauge group,
\begin{equation}
\label{USU}
  \U(2^{N/2-1}) = \U(1)_N \times \SU(2^{N/2-1})
  \ .
\end{equation}
If the chirality of the gauge group coincides with spacetime chirality,
as it does in the case of the grand unified group $\Spin(10)$,
then the pseudoscalar $I_N$ can consistently be interpreted as
generating a spatial rotation in the transverse plane,
which commutes with the remaining gauge group $\SU(2^{N/2-1})$,
consistent with the Coleman-Mandula no-go theorem
\cite{Coleman:1967,Mandula:2015}.

If $N = 0$~(mod~4),
thus $N = 4, 8, 12, ...$,
then the pseudoscalar $I_N$ still commutes with all generators of $G^2(N)$,
but it has grade $\hat{0}$ and is therefore not part of the $G^2(N)$ algebra.

The real world has 3+1 large spacetime dimensions,
which transform into each other under the Lorentz group.
In the Lorentz algebra
$I_N^2 = -1$ for the generator of a spatial rotation,
which is true if $N = 2$~(mod~4),
but not if $N = 0$~(mod~4) (which has $I_N^2 = 1$).
Thus the pseudoscalar $I_N$ can be interpreted as generating
a spatial rotation in the transverse plane if and only if $N = 2$~(mod~4).

Each fermion of the standard model is a massless Weyl spinor,
with two bits, a boost bit and a spin bit.
The boost bit aligns with the null 4-momentum of the spinor.
The null 4-momentum defines a boost 2-plane generated by the time pseudoscalar
$I_t \equiv -\im \bgamma^+_t \bgamma^-_t$,
the product of the time axis $\im \bgamma^-_t$
and its longitudinal spacelike partner $\bgamma^+_t$.
The null momentum of a spinor defines a preferred frame
where its $t$-bit is up.

The spin bit of a Weyl spinor either aligns (right-handed)
or antialigns (left-handed) with the boost bit.
When the frame is Lorentz transformed,
the boost direction changes in 3 dimensions,
but the boost and spin bit retain their (anti)alignment.
The $N$-dimensional pseudoscalar $I_N$ defines the $N$-plane
transverse to the boost plane $I_t$.
When the frame is Lorentz transformed,
the transverse $N$-plane rotates with it,
remaining transverse to the boost plane $I_t$.

The time and transverse pseudoscalars $I_t$ and $I_N$
themselves generate respectively a Lorentz boost along the null direction,
and a spatial rotation in the transverse direction.
Their product defines the $N{+}2$ dimensional pseudoscalar $I_{N+2}$ of
$\Cl(N{+}1,1)$, here denoted $J$,
\begin{equation}
\label{Jrotboost}
  J
  \equiv
  I_{N+2}
  =
  \underset{\textrm{boost}}{I_t} ~
  \underset{\textrm{rotation}}{I_N}
  \ .
\end{equation}

The pseudoscalar $I_N$ is a product of $N/2$ pseudoscalars $I_k$;
equivalently the transverse $N$-plane is a product of $N/2$ 2-planes.
Rotations in the 2-planes define the $N/2$ charges of a spinor.
The $k$-charge of a spinor is $\tfrac{1}{2}$ the eigenvalue of
the $k$th chiral operator $\varkappa_k$, equation~(\ref{Ikm}),
either $+\tfrac{1}{2}$ ($\uparrow$) or $-\tfrac{1}{2}$ ($\downarrow$).

To ensure that all charges of a spinor
are invariant under Lorentz transformations,
each generator of a Lorentz transformation
must preserve the orientation of each bit (up or down)
relative to the $t$-bit
(so guaranteeing that the charge is the same
as it is in the $t$-bit-up frame).
The two commuting generators $I_t$ and $I_N$ have this property
by virtue of leaving all bits unchanged.
Other Lorentz generators must flip some bits.
If a Lorentz generator flips the $t$-bit,
then it must simultaneously flip all bits.
Such a generator must have a full set of $N/2{+}1$ charges
(including $t$-charge),
and must therefore be a multivector of grade $N/2{+}1$.
Each $k$-factor of the multivector
must flip both $k$-bit up to $k$-bit down and vice versa,
so must be a linear combination
of both chiral vectors $\bgamma_k$ and $\bgamma_{\bar{k}}$;
with a suitable choice of phase,
each $k$-factor is $\bgamma^+_k$ or $\bgamma^-_k$.

The generators of Lorentz transformations of the 3+1 large spacetime dimensions
comprise 3 spatial generators $J \sigma_i$,
and 3 boost generators $\sigma_i$,
where $\sigma_i$ are multivectors satisfying the Pauli algebra
and commuting with $J$.
The commuting boost and rotation generators are
$\sigma_3 = I_t$ and $J \sigma_3 = I_N$.
The two spatial generators $J \sigma_1$ and $J \sigma_2$
must be multivectors of grade $N/2{+}1$,
and they must each square to $-1$.
Therefore $N/2{+}1 = 2$~(mod~4),
whence
\begin{equation}
\label{N2mod8}
  N = 2~(\textrm{mod}~8)
  \ .
\end{equation}

With a suitable choice of (the a priori arbitrary) phases
about each of the $N/2$ 2-planes,
the Lorentz generators of the 3+1 large spacetime dimensions are
\begin{subequations}
\label{lorentzspinNg}
\begin{alignat}{3}
\label{lorentzspinNgJs1}
  J \sigma_1
  &=
  \bgamma^+_t
  \bgamma^-_k ... \bgamma^-_m
  \quad
  &&
  (\mbox{grade}~N/2{+}1)
  \ ,
\\
\label{lorentzspinNgJs2}
  J \sigma_2
  &=
  \bgamma^+_t
  \bgamma^+_k ... \bgamma^+_m
  \quad
  &&
  (\mbox{grade}~N/2{+}1)
  \ ,
\\
\label{lorentzspinNgJs3}
  I_N
  =
  J \sigma_3
  &=
  \bgamma^+_k \bgamma^-_k ... \bgamma^+_m \bgamma^-_m
  \quad
  &&
  (\mbox{grade}~N)
  \ ,
\\
\label{lorentzspinNgs1}
  \sigma_1
  &=
  \im \bgamma^-_t
  \bgamma^+_k ... \bgamma^+_m
  \quad
  &&
  (\mbox{grade}~N/2{+}1)
  \ ,
\\
\label{lorentzspinNgs2}
  \sigma_2
  &=
  \im \bgamma^-_t
  \bgamma^-_k ... \bgamma^-_m
  \quad
  &&
  (\mbox{grade}~N/2{+}1)
  \ ,
\\
\label{lorentzspinNgs3}
  I_{t}
  =
  \sigma_3
  &=
  -\im \bgamma^+_t \bgamma^-_t
  \quad
  &&
  (\mbox{grade}~2)
  \ .
\end{alignat}
\end{subequations}
The generators $J \sigma_i$ and $\sigma_i$ satisfy the usual
Lie algebra of Lorentz transformations in 3+1 spacetime dimensions.
For $N = 2$~(mod~8),
all Lorentz generators~(\ref{lorentzspinNg}) have grade $\hat{2}$.

The 3+1 Dirac vectors $\bgamma_i$, $i = 0,1,2,3$,
that yield the Lorentz generators~(\ref{lorentzspinNg})
can be deduced from $\sigma_i = \bgamma_0 \bgamma_i$, $i = 1,2,3$,
and are
\begin{subequations}
\label{vectorsspinNg}
\begin{alignat}{3}
\label{vectorsspinNg0}
  \bgamma_0
  &=
  \im \bgamma^-_t
  \quad
  &&
  (\mbox{grade}~1)
  \ ,
\\
\label{vectorsspinNg1}
  \bgamma_1
  &=
  \bgamma^+_k ... \bgamma^+_m
  \quad
  &&
  (\mbox{grade}~N/2)
  \ ,
\\
\label{vectorsspinNg2}
  \bgamma_2
  &=
  \bgamma^-_k ... \bgamma^-_m
  \quad
  &&
  (\mbox{grade}~N/2)
  \ ,
\\
\label{vectorsspinNg3}
  \bgamma_3
  &=
  \bgamma^+_t
  \quad
  &&
  (\mbox{grade}~1)
  \ .
\end{alignat}
\end{subequations}
For $N = 2$~(mod~8),
all Dirac vectors have grade $\hat{1}$.
The Dirac vectors~(\ref{vectorsspinNg}) satisfy the Dirac algebra:
they anticommute, and their scalar products form the Minkowski metric.

Fermions transform in two separate representations of
$G^2(N) = \U(2^{N/2-1})$,
of opposite $\Cl(N{+}1,1)$ chirality.
Right-handed fermions and antifermions transform
in the representation of positive $\Cl(N{+}1,1)$ chirality,
while their left-handed antifermion and fermion partners transform
in the conjugate representation of negative $\Cl(N{+}1,1)$ chirality.
For $N = 10$, the positive $\Cl(11,1)$ chirality spinors,
chart~(\ref{tyzrgbtab}), are explicitly the 16 spinors
\begin{equation}
\label{U16order}
  \U(16)
  :
  \quad
  \{ \nu_\Upup , e_\Upup , u^c_\Upup , d^c_\Upup ,
  \bar{\nu}_\Downdown , \bar{e}_\Downdown , \bar{u}^{\bar c}_\Downdown , \bar{d}^{\bar c}_\Downdown \}
  \ ,
\end{equation}
with $c = r,g,b$ running over the 3 colours.
The same chirality holds for both factors
$\U(1)_N \times \SU(2^{N/2-1})$ of the $\U(2^{N/2-1})$ group,
thanks to the fact that spacetime chirality coincides with
that of the gauge group.

The Coleman-Mandula theorem
\cite{Coleman:1967,Mandula:2015}
requires that the Dirac algebra commute with the internal symmetry algebra,
here the algebra of the subgroup $\SU(2^{N/2-1})$ of $G^2(N) = \U(2^{N/2-1})$.
But whereas real grade $\hat{2}$ multivectors
(those having an even number of imaginary factors $\bgamma^-_k$
and an even number of real factors $\bgamma^+_k$)
commute with all Dirac vectors~(\ref{vectorsspinNg}),
imaginary grade $\hat{2}$ multivectors
(those having an odd number of imaginary factors $\bgamma^-_k$
and an odd number of real factors $\bgamma^+_k$)
anticommute with the Dirac vectors $\bgamma_1$ and $\bgamma_2$.

The solution to the problem is to adjust all imaginary generators $\bgamma_M$
of $\SU(2^{N/2-1})$ by multiplying them by the chiral operator
$\varkappa_N$,
while leaving all real generators unchanged:
\begin{equation}
\label{adjustgen}
  \underset{\textrm{real}}{\bgamma_M}
  \rightarrow
  \bgamma_M
  \ , \quad
  \underset{\textrm{imaginary}}{\bgamma_M}
  \rightarrow
  \bgamma_M \varkappa_N
  \ .
\end{equation}
So adjusted, all the generators of $\SU(2^{N/2-1})$
commute with all Dirac vectors~(\ref{vectorsspinNg}),
as required by Coleman-Mandula.
The nature and necessity for the adjustment~(\ref{adjustgen})
can be deduced from the following argument.
A spinor in its own $t$-bit-up frame is $\bepsilon_a$
with the $t$-bit of $a$ up.
In a Lorentz-transformed frame,
the spinor becomes a complex linear combination of itself $\bepsilon_a$
and its all-bit-flip $\bepsilon_{\bar{a}}$ with $t$-bit down.
A rotation in the $k$-plane generated by $\bgamma^+_k \bgamma^-_k$
rotates $\bepsilon_a$ and $\bepsilon_{\bar{a}}$ by opposite phases,
as if they had opposite $k$-charges,
whereas in fact they have the same charge.
The solution is to adjust the generator to
$\bgamma^+_k \bgamma^-_k \varkappa_N$,
which rotates $\bepsilon_a$ and $\bepsilon_{\bar{a}}$ by the same phase.
The chirality operator $\varkappa_N$ commutes
with all the original generators of $\SU(2^{N/2-1})$,
so leaves the algebra of $\SU(2^{N/2-1})$ unchanged.
An alternative adjustment might be to multiply all imaginary
$\SU(2^{N/2-1})$ generators by the time chiral operator $\varkappa_t$,
but the resulting adjusted generators would all anticommute with the Dirac
vectors~(\ref{vectorsspinNg}),
rather than commuting as they should.

Under the modification~(\ref{adjustgen}),
the unadjusted real generators remain grade $\hat{2}$,
while the adjusted imaginary generators become grade $\hat{0}$.
The product of two adjusted imaginary generators is a real grade $\hat{2}$
generator which,
since $\varkappa_N^2 = 1$,
coincides with the corresponding unadjusted real generator.
Similarly, the product of an adjusted imaginary with a real generator
is an adjusted imaginary grade $\hat{0}$ generator with the same
$\varkappa_N$ adjustment factor.
Thus the adjustment~(\ref{adjustgen}) leaves the $\SU(2^{N/2-1})$
algebra unchanged,
while accomplishing the goal of making it commute with the Dirac algebra.

To summarize,
after the adjustment~(\ref{adjustgen}) is made
to the generators of the gauge group $\SU(2^{N/2-1})$,
the gauge algebra and the Dirac algebra
are commuting subalgebras of the $\Cl(N{+}1,1)$ algebra,
as required by Coleman-Mandula.
In this fashion the $N$ compact internal dimensions of the
fermionic D-brane
and the 3+1 large spacetime dimensions accommodate into a spacetime
of dimension $N{+}2$.
The procedure works only for $N = 2$~(mod~8),
equation~(\ref{N2mod8}),
which, gratifyingly, agrees with the standard model preference for $N = 10$.

\subsection{After grand symmetry breaking}
\label{grandsym-sec}

Section~\ref{chanpaton-sec} argued that a bosonic string theory
in which the endpoints of open bosonic strings lie on a fermionic D-brane
is tightly constrained.
If, as suggested by the standard model,
the fermions of a generation occupy a spinor representation of
the Clifford algebra $\Cl(N{+1},1)$,
then the Chan-Paton constraint
(with $N = 2$~(mod~8), equation~(\ref{N2mod8}))
implies that the compact internal gauge group
must be the rank $2^{N/2-1}{-}1$ subgroup $\SU(2^{N/2}{-}1)$
of $G^2(N) = \U(2^{N/2-1})$, Table~\ref{group}.
With the value $N = 10$ preferred by the fermions of the standard model,
the fermionic D-brane occupies $(N{+}1){+}1 = 11{+}1$ dimensions,
and the bosonic compactification torus fills another
$2^{N/2-1}{-}1 = 15$ dimensions,
for a total of $12{+}15 = 27$ dimensions.
This is one more than the 26 dimensions required by anomaly-free
bosonic string theory.
However,
the gauge group today is thoroughly broken from its primordial condition.
What effect does symmetry breaking have?

\cite{Hamilton:2022b} find that,
after grand symmetry breaking,
the relation between Lorentz generators
of the Dirac algebra
and $\Cl(11,1)$ multivectors
is \cite[eqs.~(24)]{Hamilton:2022b}
\begin{subequations}
\label{lorentzspin10ew}
\begin{align}
\label{lorentzspin10ewJs1}
  J \sigma_1
  &=
  - \bgamma^+_t \bgamma^+_y \bgamma^+_z \bgamma^-_r \bgamma^-_g \bgamma^-_b
  \ ,
\\
\label{lorentzspin10ewJs2}
  J \sigma_2
  &=
  \bgamma^+_t \bgamma^+_y \bgamma^+_z \bgamma^+_r \bgamma^+_g \bgamma^+_b
  \ ,
\\
\label{lorentzspin10ewJs3}
  I_{rgb}
  =
  J \sigma_3
  &=
  \bgamma^+_r \bgamma^-_r \bgamma^+_g \bgamma^-_g \bgamma^+_b \bgamma^-_b
  \ ,
\\
\label{lorentzspin10ews1}
  \sigma_1
  &=
  \im \bgamma^-_t \bgamma^-_y \bgamma^-_z \bgamma^+_r \bgamma^+_g \bgamma^+_b
  \ ,
\\
\label{lorentzspin10ews2}
  \sigma_2
  &=
  \im \bgamma^-_t \bgamma^-_y \bgamma^-_z \bgamma^-_r \bgamma^-_g \bgamma^-_b
  \ ,
\\
\label{lorentzspin10ews3}
  I_{tyz}
  =
  \sigma_3
  &=
  -\im \bgamma^+_t \bgamma^-_t \bgamma^+_y \bgamma^-_y \bgamma^+_z \bgamma^-_z
  \ ,
\end{align}
\end{subequations}
which is similar to, but different from,
the Lorentz algebra~(\ref{lorentzspinNg}) derived earlier.
As earlier,
the Lorentz generators $J \sigma_i$ and $\sigma_i$ (\ref{lorentzspin10ew})
satisfy the usual Lie algebra of Lorentz transformations
in 3+1 spacetime dimensions,
and all Lorentz generators~(\ref{lorentzspin10ew}) have grade $\hat{2}$
(in fact they all have grade 6).

The 3+1 Dirac vectors $\bgamma_i$, $i = 0,1,2,3$,
that yield the Lorentz generators~(\ref{lorentzspin10ew})
can be deduced from $\sigma_i = \bgamma_0 \bgamma_i$, $i = 1,2,3$,
and are \cite[eqs.~(25)]{Hamilton:2022b}
\begin{subequations}
\label{vectorsspin10ew}
\begin{align}
\label{vectorsspin10ew0}
  \bgamma_0
  &=
  \im \bgamma^-_t
  \ ,
\\
\label{vectorsspin10ew1}
  \bgamma_1
  &=
  \bgamma^-_y \bgamma^-_z \bgamma^+_r \bgamma^+_g \bgamma^+_b
  \ ,
\\
\label{vectorsspin10ew2}
  \bgamma_2
  &=
  \bgamma^-_y \bgamma^-_z \bgamma^-_r \bgamma^-_g \bgamma^-_b
  \ ,
\\
\label{vectorsspin10ew3}
  \bgamma_3
  &=
  \bgamma^+_t \bgamma^+_y \bgamma^-_y \bgamma^+_z \bgamma^-_z
  \ ,
\end{align}
\end{subequations}
which is again similar to, but different from,
the Dirac algebra~(\ref{vectorsspinNg}) derived earlier.
As earlier,
all Dirac vectors~(\ref{vectorsspin10ew}) satisfy the Dirac algebra:
they anticommute, their scalar products form the Minkowski metric,
and they all have grade $\hat{1}$.
As argued by \cite{Hamilton:2022b}
and echoed below, adjustment~(\ref{adjustrgb}),
the internal symmetry algebra commutes with
all Dirac vectors~(\ref{vectorsspin10ew}),
as required by Coleman-Mandula,
provided that all imaginary internal generators are adjusted by
multiplying them by the chiral operator $\varkappa_{rgb}$
\cite[adjustment~(17)]{Hamilton:2022b},
similarly to the adjustment~(\ref{adjustgen}) before grand symmetry breaking.

The salient difference between the pre- and post-grand
Lorentz algebras~(\ref{lorentzspinNg}) and~(\ref{lorentzspin10ew})
is that the commuting boost and spin generators
are $\sigma_3 = I_t$ and $J \sigma_3 = I_N = I_{yzrgb}$
in the pre-grand Lorentz algebra~(\ref{lorentzspinNg}),
versus $\sigma_3 = I_{tyz}$ and $J \sigma_3 = I_{rgb}$
in the post-grand Lorentz algebra~(\ref{lorentzspin10ew}).

The argument that the post-grand Lorentz algebra
is given by equations~(\ref{lorentzspin10ew}) is, briefly, as follows
\cite[\S4]{Hamilton:2022b}.
In the standard model,
flipping the $y$-bit of a fermion flips it between its right- and left-handed
versions, while keeping the spin unchanged
(spin being a definite observed property of massive fermions).
At the same time,
flipping the $y$-bit must flip the Weyl boost bit of the spinor
(flipping the boost bit being what allows the fermion to acquire mass).
The available operators that commute with all
standard model generators and that could potentially generate 
mutually commuting Lorentz boost and spin operators
are $I_t$, $I_{yz}$, and $I_{rgb}$.
The boost and spin operators compatible with the behaviour under flipping
the $y$-bit are $I_{tyz}$ and $I_{rgb}$,
as in the post-grand Lorentz algebra~(\ref{lorentzspin10ew}).
The chart~(\ref{tyzrgbtab}),
reproduced from \cite[chart~(18)]{Hamilton:2022b},
shows the fermions of one generation (the electron generation)
of the standard model, arranged by the number of $\Cl(10)$ up-bits.

\cite{Hamilton:2022b} concluded that the grand Higgs field
that causes grand symmetry breaking
by acquiring a nonzero expectation value $\langle \bT \rangle$ is
\cite[eq.~(46)]{Hamilton:2022b}
proportional to the $t$-bivector $\im \bgamma^+_t \bgamma^-_t$
multiplied by the colour chiral operator $\varkappa_{rgb}$,
\begin{equation}
\label{Higgsnuvac}
  \langle \bT \rangle
  =
  - \im
  \langle T \rangle
  \bgamma^+_t \bgamma^-_t
  \varkappa_{rgb}
  =
  \langle T \rangle \varkappa_{trgb}
  =
  \im \langle T \rangle I_{trgb}
  \ .
\end{equation}
The grand Higgs field~(\ref{Higgsnuvac}) is picked out by the property that
it is a Lorentz-invariant scalar field that
breaks $\Spin(10)$ to
the Pati-Salam group $\Spin(4)_w \times \Spin(6)_c$ \cite{Pati:1974}:
the grand Higgs field $\langle \bT \rangle$ commutes with all the generators of
the Pati-Salam group,
and fails to commute with the generators of $\Spin(10)$ not in
the Pati-Salam group.

However, the pre-grand gauge group considered in the present paper
is not $\Spin(10)$,
but rather the subgroup $\SU(16)$ of $G^2(10) = \U(16)$.
The grand Higgs field $\langle \bT \rangle$, equation~(\ref{Higgsnuvac}),
preserves the generators of $\SU(16)$ that commute with $I_{rgb}$,
and breaks the generators of $\SU(16)$ that fail to commute with $I_{rgb}$.
The grand Higgs field $\langle \bT \rangle$ breaks $\SU(16)$ to
\begin{equation}
\label{SU16SU8SU8}
  \SU(16)
  \rightarrow
  \U(1)_{rgb} \times \SU(8)_R \times \SU(8)_L
  \ ,
\end{equation}
where $\U(1)_{rgb}$ is the abelian group generated by $I_{rgb}$.
Whereas before grand symmetry breaking
the 10 dimensional pseudoscalar $I_N = I_{yzrgb}$
generated a transverse spatial rotation,
equation~(\ref{lorentzspinNgJs3}),
after grand symmetry breaking
the colour pseudoscalar $I_{rgb}$
generates a transverse spatial rotation,
equation~(\ref{lorentzspin10ewJs3}).

The compact internal group remaining after grand symmetry breaking is
\begin{equation}
\label{SU8SU8}
  \SU(8)_R \times \SU(8)_L
  \ ,
\end{equation}
which has rank $7{+}7 = 14$.
The 12 dimensions of the fermionic D-brane
combine with the 14 dimensions of the bosonic compactification torus
to make a total of
$12{+}14 = 26$,
which is the correct number of dimensions for a bosonic string theory.
The gauge group undergoes more symmetry breaking,
but if the proposed bosonic string theory is correct,
then the compactification torus must presumably continue to be that of
$\SU(8)_R \times \SU(8)_L$ down to the present low energy era.

The separation of $\SU(16)$ into $\SU(8)_R \times \SU(8)_L$
splits spinors, chart~(\ref{tyzrgbtab}),
into two disjointly transforming sets of opposite weak chirality $R$ and $L$,
\begin{subequations}
\label{SU8order}
\begin{alignat}{2}
\label{SU8orderR}
  \SU(8)_R
  &:
  \quad
  &&
  \{ \nu_\Upup , e_\Upup , u^c_\Upup , d^c_\Upup \}
  \ ,
\\
\label{SU8orderL}
  \SU(8)_L
  &:
  \quad
  &&
  \{ \bar{\nu}_\Downdown , \bar{e}_\Downdown , \bar{u}^{\bar c}_\Downdown , \bar{d}^{\bar c}_\Downdown \}
  \ ,
\end{alignat}
\end{subequations}
with $c = r,g,b$ running over the 3 colours.
Antiparticles transform in a matching conjugate representation of
$\SU(8)_R \times \SU(8)_L$.
Fermions~(\ref{SU8orderL}) transforming under the left-handed factor
$\SU(8)_L$ are actually right-handed antifermions;
they are left-handed in the sense that they transform under the
left-handed weak group $\SU(2)_L$.
Fermions transforming under the right-handed factor $\SU(8)_R$
transform under the right-handed weak group $\SU(2)_R$.

The Coleman-Mandula theorem
\cite{Coleman:1967,Mandula:2015},
requires that the Dirac algebra~(\ref{vectorsspin10ew})
commute with the internal symmetry algebra $\SU(8)_R \times \SU(8)_L$.
This can be accomplished,
similarly to the adjustment~(\ref{adjustgen}) before grand symmetry breaking,
by multiplying all imaginary generators $\bgamma_M$
of $\SU(8)_R \times \SU(8)_L$ by the colour chiral operator $\varkappa_{rgb}$,
while leaving all real generators unchanged, as previously argued by
\cite[adjustment~(17)]{Hamilton:2022b},
\begin{equation}
\label{adjustrgb}
  \underset{\textrm{real}}{\bgamma_M}
  \rightarrow
  \bgamma_M
  \ , \quad
  \underset{\textrm{imaginary}}{\bgamma_M}
  \rightarrow
  \bgamma_M \varkappa_{rgb}
  \ .
\end{equation}

\cite{Hamilton:2022b} argued that the gauge group after grand symmetry breaking
was the Pati-Salam group $\Spin(4)_w \times \Spin(6)_c$ \cite{Pati:1974},
which is evidently not the same as $\SU(8)_R \times \SU(8)_L$.
The argument leading to the Pati-Salam group was empirical:
the running of coupling parameters
from the standard model through Pati-Salam to grand unification
shows that the weak and coupling parameters $g_w$ and $g_c$ remain
separate until they unify at grand unification
\cite[Fig.~3]{Hamilton:2022b}.
The separation requires that the weak and colour groups be distinct,
so that their coupling parameters run differently,
whereas the two factors of $\SU(8)_R \times \SU(8)_L$ are the same.

The two pictures can be reconciled by admitting the possibility
that both happen, \S\ref{couple-sec}:
the group is Pati-Salam up to the energy where
the weak and coupling parameters $g_w$ and $g_c$ meet;
and then the group is $\SU(8)_R \times \SU(8)_L$
at higher energies, with a single common weak-colour coupling parameter $g$.
Both phases occur only after grand symmetry breaking by the grand Higgs field
$\langle \bT \rangle$, equation~(\ref{Higgsnuvac}).

\subsection{Running of coupling parameters}
\label{couple-sec}

The calculation of the running of coupling parameters
is a well-trodden path in renormalization group theory.
To leading (one-loop) order,
the coupling parameter $g$ associated with a gauge group $G$ varies
with the log of the cutoff energy $\mu$ as
(this is eq.~(78) of \cite{Hamilton:2022b},
but an equivalent equation can be found in many sources,
e.g.\ \cite[eq.~(2.6)]{Kazakov:2000ra})
\begin{equation}
\label{grunning}
  {\dd g^{-2} \over \dd \ln \mu}
  =
  {1 \over 8\pi^2}
  \Bigl(
  \tfrac{11}{3} S_2 ( G , \mbox{adjoint} )
  -
  \tfrac{2}{3}
  S_2 ( G , \mbox{spinor} )
  n_{\fback}
  -
  \tfrac{1}{6}
  S_2 ( G , \mbox{scalar} )
  n_s
  \Bigr)
  \ ,
\end{equation}
where $S_2 ( G , \mbox{rep} )$
is the Dynkin index
of the representation of the group,
and $n_{\fback}$ and $n_s$ are respectively the number of
fermion and real scalar multiplets that couple to the gauge group $G$.
The relevant Dynkin indices and fermion and scalar multiplicities
are presented in \S9 of \cite{Hamilton:2022b}.
For $\SU(N)$, the relevant Dynkin indices are
\begin{equation}
\label{dynkin2SU}
  S_2 ( \SU(N) ,\, \mbox{adjoint} )
  =
  N
  \ , \quad
  S_2 ( \SU(N) ,\, \mbox{spinor} )
  =
  \tfrac{1}{2}
  \ ,
\end{equation}
where the spinor representation is the fundamental representation.
Whereas the standard model and Pati-Salam groups transformed
4 fermion multiplets in each of 3 generations,
for $n_{\fback} = 4 \times 3 = 12$,
each $\SU(8)$ group transforms
just 1 fermion multiplet in each of 3 generations,
for $n_{\fback} = 3$.
In the $\Cl(11,1)$ model there is just one scalar multiplet, $n_s = 1$,
the Higgs multiplet, transforming in the adjoint representation.

\couplingfig

Figure~\ref{coupling16},
reproduced from \cite{Hamilton:2026},
illustrates the running of the three standard-model coupling parameters
$g_Y$, $g_w$, $g_c$.
The left panel of Figure~\ref{coupling16},
reproduced from \cite[Fig.~3]{Hamilton:2022b},
shows how the condition $g g_Y / (g_w g_c) = 1$
with $g \equiv \sqrt{g_w^2 + g_c^2}$
\cite[eq.~(77)]{Hamilton:2022b}
determines the energy scale $\approx 10^{12} \unit{GeV}$
of Pati-Salam symmetry breaking.
The right panel of Figure~\ref{coupling16}
is mostly from \cite[Fig.~3]{Hamilton:2022b},
but it has an extra regime showing the running of the combined
weak-colour coupling parameter $g$ of $\SU(8)_R \times \SU(8)_L$
at energies above the energy scale $\approx 10^{15} \unit{GeV}$
at which the weak and colour parameters $g_w$ and $g_c$
of the Pati-Salam group $\Spin(4)_w \times \Spin(6)_c$ meet.

Proton decay becomes possible
not when the weak and colour parameters meet,
but rather when the weak and colour forces unify
\cite{King:2021b}.
The primary channels for proton ($uud$) decay are
$p \rightarrow \pi^0 + \bar{e}$ and $p \rightarrow \pi^+ + \bar{\nu}$,
or in terms of quarks and leptons,
\begin{equation}
\label{uddecay}
  u + u \rightarrow \bar{d} + \bar{e}
  \  \mbox{and} \ 
  u + d \rightarrow \bar{d} + \bar{\nu}
  \ .
\end{equation}
The decay involves transforming a quark into an antilepton,
which occur in $\Spin(10)$ and $\SU(16)$
transitions~(\ref{SU16SU8}) and~(\ref{SU16}),
but not in
Pati-Salam or $\SU(8)$
transitions~(\ref{nueudUpup})--(\ref{SU8}).
Thus the energy scale of proton decay is that of grand symmetry breaking
of $\SU(16)$,
not where the weak and colour coupling parameters meet.
The predicted energy $\approx 10^{15} \unit{GeV}$ at which
the weak and colour parameters meet is less than the lower limit of
$\approx 4 \times 10^{15} \unit{GeV}$ on the scale of grand unification
obtained by
\cite{King:2021b}
from the Super-Kamiokande lower limit on proton lifetime \cite{Takenaka:2020}.
The presence of a $\SU(8)_R \times \SU(8)_L$ phase
would allow grand unification to occur at any energy above
$10^{15} \unit{GeV}$,
alleviating the possible tension with the absence of proton decay
remarked by \cite{Hamilton:2022b}.
Figure~\ref{coupling16} takes grand unification to $\SU(16)$ at
$10^{16} \unit{GeV}$.


\section{Geometry of the bosonic compactification torus}
\label{geomtorus-sec}


The present paper follows heterotic string theory \cite{Gross:1985a}
in hypothesizing that the additional dimensions required by bosonic strings
over and above the $N = 10$ compact dimensions of the fermionic D-brane
are supplied by a simply-laced, self-dual, compact maximal torus
of the gauge group
(maximal means that the dimension of the torus equals the rank of the group).

The Lie group of a bosonic compactification torus
must satisfy certain conditions.
One condition, addressed in the companion paper \cite{Hamilton:2026b},
is that the resulting gauge theory must be free of
gauge and gravitational anomalies
\cite{Alvarez-Gaume:1983b,Alvarez-Gaume:2022}.

A second condition is that,
to ensure a consistent theory of interacting
strings,
the theory must be modular-invariant,
that is, it must have symmetry under exchange $\tau \leftrightarrow \sigma$
of the string's two worldtube coordinates $\{ \tau , \sigma \}$.
This requires that the theory must be unchanged
under exchange of momentum and winding modes of the compactification torus,
which requires that the Lie group's Cartan matrix
and its dual (its inverse) both be integral.
The dual of an integral matrix is integral if and only if
its determinant is unity.
Such Cartan matrices are called self-dual.

A third condition arises from the requirement that the compactification
torus of the group yield a full complement of massless gauge bosons.
When bosonic strings are quantized,
zero-mass gauge bosons arise from modes of momentum squared equal to 2
\cite{Gross:1985a}.
On a compactification torus,
the modes of momentum squared 2 arise from
(1) Kaluza-Klein modes (bosons of charge $a\bar{a}$), and
(2) periodically identified pairs on the torus
with separation squared equal to 2
(bosons of charge $a\bar{b}$ or $ab$, $a \neq b$)
\cite{Gross:1985a}.
For a gauge group of rank $n$ and dimension $d$,
there are $n$ Kaluza-Klein modes,
and a full complement of massless gauge bosons requires that
there be exactly $d{-}n$ nearest-neighbour pairs of separation squared 2.
There can be no nearest-neighbour pairs with separations squared less than 2,
which would yield problematic tachyonic gauge bosons;
and if there were fewer than $d{-}n$ nearest-neighbour pairs
of separation squared 2,
then the full complement of massless gauge bosons of the gauge group
would not be realized.
A compactification torus with exactly $d{-}n$ nearest-neighbour pairs
of separation squared 2 is said to be simply-laced.

\notationtab

Section~\ref{selfdualroots-sec}
shows that $\SU(n{+}1)$, $\Spin(4k{+}1)$, $\Sp(2k)$, and $\Spin(8k)$
all admit self-dual compactification tori,
provided that one of the standard roots is replaced by a spinor root,
as in heterotic $\Spin(32)/\mathbb{Z}_2$ theory \cite{Gross:1985a}.
Section~\ref{evadetachyon-sec}
shows that some lattices of small rank are tachyonic,
and these must be excluded.
The self-dual lattice of $\Spin(8)$ is tachyonic, therefore inadmissible,
while the self-dual lattice of $\Spin(16)$ is actually that of
the exceptional group $\EE_8$.
Section~\ref{sep2-sec}
shows that only $\SU(n{+}1)$ and $\Spin(8k)$
admit compactification tori that are simply-laced;
$\Spin(4k{+}1)$ and $\Sp(2k)$ do not admit simply-laced tori,
and are not viable as gauge groups.
In summary,
the viable compact groups $G^2(N)$ of Table~\ref{group}
admitting simply-laced self-dual compactification tori
are those for $N = 7,0,1,2$~(mod~8), excluding $N = 7,8,9$.

Self-dual $\SU(n{+}1)$ lattices come in several varieties
labelled by 3 integers $\{m,k,l\}$, Table~\ref{notation}
(see equation~(\ref{spkl})).
The centre of the group $\SU(n{+}1)$ is $\mathbb{Z}_{n+1}$,
and the group associated with a self-dual $\SU(n{+}1)$ $\{m,k,l\}$ lattice
with $n{+}1 = km^2$
is actually $\SU(n{+}1)/\mathbb{Z}_{lm}$.
The centre of the group $\Spin(8k)$ is $\mathbb{Z}_2{\times}\mathbb{Z}_2$,
and $\Spin(8k)$ has just one self-dual lattice,
that of the group $\Spin(8k)/\mathbb{Z}_2$
(see equation~(\ref{spj}))
obtained by modding out with respect to the diagonal combination
of the two $\mathbb{Z}_2$ factors,
as noted by \cite{Gross:1985a}.
Lattices of a group modded out by an element of its centre are called
orbifolds of the group \cite{Dienes:2006}.
Modding out a group by an element of its centre leaves
the adjoint representation unchanged,
since by definition
all generators of a group commute with all elements of its centre.

The simple roots of the standard lattices
$\SU(n{+}1)/\mathbb{Z}_{n+1}$
and $\Spin(2n)/(\mathbb{Z}_2{\times}\mathbb{Z}_2)$
raise and lower charges by integral amounts,
transforming fermions into fermions and bosons into bosons.
$\SU(n{+}1)/\mathbb{Z}_{n+1}$ $\{1,n{+}1,n{+}1\}$ lattices
are standard and self-dual for all $n \geq 1$.
In particular, $\SU(8)/\mathbb{Z}_8$ $\{1,8,8\}$ and
$\SU(16)/\mathbb{Z}_{16}$ $\{1,16,16\}$
lattices are standard and self-dual.

Spinor roots of self-dual lattices transform
the charges of eigenstates by fractional amounts.
The self-dual lattices of $\Spin(8k)/\mathbb{Z}_2$ are half-integral,
and their spinor roots transform eigenstates with integral charges
into those with half-integral charges, and vice versa.
Such transitions exist in superstring theory,
but not in nonsupersymmetric bosonic string theory.
The self-dual lattices of $\SU(n{+}1)/\mathbb{Z}_{(n+1)/2}$
are similarly half-integral.
The self-dual lattices of $\SU(8)/\mathbb{Z}_4$
are actually lattices of $\EE_7/\mathbb{Z}_2$, not of $\SU(8)$.
Self-dual lattices of $\SU(16)/\mathbb{Z}_8$ on the other hand do exist,
and they are sublattices of the $\Spin(32)/\mathbb{Z}_2$ heterotic lattice.

Most of the self-dual $\SU(n{+}1)$ lattices in this paper have
Cartan matrices that are not symmetric,
and whose metric is therefore non-Euclidean.
These non-Euclidean lattices do not appear in \cite{Conway:1982}'s list
of unimodular lattices.
\cite{Conway:1982} were interested in the lattices of quadratic forms,
whose Cartan matrix is symmetric and whose metric is therefore Euclidean.
The only self-dual $\SU(n{+}1)$ $\{m,k,l\}$ lattices that have a symmetric
Cartan matrix are those of $\SU((lm)^2)$ with $k = l^2$ and $lm \geq 4$,
and these lattices are included in \cite{Conway:1982}'s list.
The self-dual $\Spin(8k)$ lattices obtained in this paper have symmetric
Cartan matrices, and they too appear in \cite{Conway:1982}'s list.

\subsection{Self-dual root systems and Cartan matrices}
\label{selfdualroots-sec}

The classification of finitely generated simple Lie groups
was completed by Cartan in 1894 \cite{Hawkins:2000},
and made transparent by Dynkin in the 1950s \cite{Dynkin:1952a,Dynkin:1952b}.
A comprehensive reference is \cite{Yamatsu:2015}.
The finitely generated simple Lie groups
comprise four infinite sequences
$\SU(n{+}1)$, $\Spin(2n{+}1)$, $\Sp(n)$, $\Spin(2n)$,
where $n$, a positive integer, is the rank of the group,
along with five exceptional groups $\GG_2$, $\FF_4$,
$\EE_6$, $\EE_7$, $\EE_8$ of ranks 2, 4, 6, 7, 8.

The Lie algebra of each group is generated by
a judiciously chosen minimal set of $n$ raising operators,
called the simple roots $\be_i$, $i = 1 , ... , n$, of the Lie algebra.
For the non-exceptional Lie groups,
a standard set of simple roots $\be_i$ is
\begin{equation}
\label{cartanweylraisecharges}
  \be_1 , ... , \be_n
  \equiv
  \{ 1 , -1 , .. 0 .. \}
  , \,
  \{ 0 , 1 , -1 , .. 0 .. \}
  , \,
  ...
  ,
  \left\{
  \begin{array}{ll}
  \{ .. 0 .. , 1 , -1 \}
  & \SU(n{+}1) \ ,
  \\
  \{ .. 0 .. , 1 \}
  & \Spin(2n{+}1) \ ,
  \\
  \{ .. 0 .. , 2 \}
  & \Sp(n) \ ,
  \\
  \{ .. 0 .. , 1 , 1 \}
  & \Spin(2n) \ ,
  \end{array}
  \right.
\end{equation}
where $.. 0 ..$ denotes a (possibly empty) sequence $0, ... , 0$ of zeros.
The negative $-\be_i$ of each raising operator $\be_i$ defines
a corresponding lowering operator.
The roots $\be_i$ define a nonorthogonal basis for an integral lattice
in an $n$~dimensional Euclidean space.
The space is compactified to a torus
by identifying each simple root as a periodic vector.
The lengths squared of the simple roots $\be_i$ (\ref{cartanweylraisecharges})
are
\begin{equation}
\label{ee}
  \be_i \cdot \be_i
  =
  \left\{
  \begin{array}{ll}
  1
  & \Spin(2n{+}1) ~\mbox{and}~ i = n \ ,
  \\
  4
  & \Sp(n) ~\mbox{and}~ i = n \ ,
  \\
  2
  & \mbox{otherwise} \ .
  \end{array}
  \right.
\end{equation}

The Cartan matrix $C_{ij}$ associated with the root system $\be_i$
is defined by the $n \times n$ matrix
(the dot denotes the Euclidean scalar product)
\begin{equation}
\label{Cmx}
  C_{ij}
  \equiv
  c_j \,
  \be_i \cdot \be_j
  \ , \quad
  c_j \equiv \frac{C_{jj}}{\be_j \cdot \be_j}
  \ ,
\end{equation}
in which the diagonal elements $C_{jj}$ are all set to 2,
a choice that ensures that all entries of the Cartan matrix are integral.
The Cartan matrix is symmetric if and only if
$c_j = 1$ for all $j$.
For $\SU(n{+}1)$, the standard Cartan matrix is
\begin{equation}
\label{SUn1Cmx}
  \SU(n{+}1) : \quad
  C_{ij}
  =
  \left(
  \begin{array}{c@{\quad}c@{\quad}c@{\quad}c@{\quad}c@{\quad}c@{\quad}c@{\quad}c@{\quad}c}
  2 & \mback-1 &  0 & 0 & \cdots & 0 & 0 & 0 & 0 \\
  \mback-1 &  2 & \mback-1 & 0 & \cdots & 0 & 0 & 0 & 0 \\
  0 & \mback-1 &  2 & \mback-1 & \cdots & 0 & 0 & 0 & 0 \\
    &    &    &   & \vdots &   &   &   & \\
  0 &  0 &  0 & 0 & \cdots & \mback-1 & 2 & \mback-1 & 0 \\
  0 &  0 &  0 & 0 & \cdots & 0 & \mback-1 & 2 & \mback-1 \\
  0 &  0 &  0 & 0 & \cdots & 0 & 0 & \mback-1 & 2
  \end{array}
  \right)
  \ .
\end{equation}
For $\Spin(2n{+}1)$, $\Sp(n)$, and $\Spin(2n)$,
the standard Cartan matrix
is the same as that of~(\ref{SUn1Cmx}) for $\SU(n{+}1)$,
but with the final rows replaced by:
\begin{subequations}
\label{spinCmx}
\begin{align}
\label{Spin2n1Cmx}
  \Spin(2n{+}1) : \quad
  &
  C_{ij}
  =
  \left(
  \begin{array}{c@{\quad}c@{\quad}c@{\quad}c@{\quad}c@{\quad}c@{\quad}c@{\quad}c@{\quad}c}
    &    &    &   & \vdots &   &   &   & \\
  0 &  0 &  0 & 0 & \cdots & 0 & \mback-1 & 2 & \mback-2 \\
  0 &  0 &  0 & 0 & \cdots & 0 & 0 & \mback-1 & 2
  \end{array}
  \right)
  \ ,
\\
\label{SpnCmx}
  \Sp(n) : \quad
  &
  C_{ij}
  =
  \left(
  \begin{array}{c@{\quad}c@{\quad}c@{\quad}c@{\quad}c@{\quad}c@{\quad}c@{\quad}c@{\quad}c}
    &    &    &   & \vdots &   &   &   & \\
  0 &  0 &  0 & 0 & \cdots & 0 & \mback-1 & 2 & \mback-1 \\
  0 &  0 &  0 & 0 & \cdots & 0 & 0 & \mback-2 & 2
  \end{array}
  \right)
  \ ,
\\
\label{Spin2nCmx}
  \Spin(2n) : \quad
  &
  C_{ij}
  =
  \left(
  \begin{array}{c@{\quad}c@{\quad}c@{\quad}c@{\quad}c@{\quad}c@{\quad}c@{\quad}c@{\quad}c}
    &    &    &   & \vdots &   &   &   & \\
  0 &  0 &  0 & 0 & \cdots & \mback-1 & 2 & \mback-1 & \mback-1 \\
  0 &  0 &  0 & 0 & \cdots & 0 & \mback-1 & 2 & 0 \\
  0 &  0 &  0 & 0 & \cdots & 0 & \mback-1 & 0 & 2
  \end{array}
  \right)
  \ .
\end{align}
\end{subequations}
The standard Cartan matrices of $\SU(n{+}1)$ and $\Spin(2n)$ are symmetric,
while the Cartan matrices of $\Spin(2n{+}1)$ and $\Sp(n)$
are not symmetric, and are transposes of each other.
The determinants of the standard Cartan matrices are
\begin{equation}
\label{detCxm}
  | C |
  =
  \left\{
  \begin{array}{cl}
  n{+}1 & \SU(n{+}1) \ ,
  \\
  2 & \Spin(2n{+}1) ~\mbox{or}~ \Sp(n) \ ,
  \\
  4 & \Spin(2n) \ .
  \end{array}
  \right.
\end{equation}

The root basis $\bedual$ dual to the root basis $\be$ is defined by
\begin{equation}
\label{eedual}
  \bedual = C^{-1} \be
  \ , \quad
  \be = C \bedual
  \ ,
\end{equation}
where $C$ is the standard Cartan matrix~(\ref{Cmx}).
The roots $\be_i$ and their duals $\bedual_j$ are orthogonal,
\begin{equation}
\label{eedualmetric}
  \be_i \cdot \bedual_j
  =
  \frac{1}{c_i}
  \delta_{ij}
  \ ,
\end{equation}
with $c_i$ from equation~(\ref{Cmx}).
The metric defined by equation~(\ref{eedualmetric})
is Euclidean if and only if
$c_i = 1$
for all $i$,
the same condition as for the Cartan matrix to be symmetric.
The metric is Euclidean
for $\SU(n{+}1)$ and $\Spin(2n)$,
but not for $\Spin(2n{+}1)$ and $\Sp(n)$.
The scalar products of the dual roots satisfy
\begin{equation}
\label{Cinvmx}
  (C^{-1})_{ij}
  \equiv
  c_j \,
  \bedual_i \cdot \bedual_j
  \ ,
\end{equation}
again with $c_j$ from equation~(\ref{Cmx}).

None of the standard Cartan matrices of the non-exceptional Lie groups
is self-dual, since none of them have unit determinant.
The only standard Cartan matrices that are self-dual,
having unit determinant, are those of the exceptional groups
$\GG_2$, $\FF_4$, and $\EE_8$.
The Cartan matrices of the exceptional groups
are symmetric for $\EE_n$, $n=6,7,8$,
but not symmetric for $\GG_2$ or $\FF_4$.
The only Lie group whose standard Cartan matrix is self-dual
and symmetric is $\EE_8$.

Self-dual Cartan matrices for the non-exceptional Lie groups
are obtained by replacing the first standard simple root $\be_1$
with a spinor root,
in much the same way that \cite{Gross:1985a} were able to construct
a self-dual $\Spin(32)$ torus for heterotic theory
by substituting one of its roots with a spinor root.
Spinor roots $\bsigma_p$ constitute a subset of
the roots with Dynkin coordinate
$\{ ..0.. , \overset{p}{1} , ..0.. \}$
(1 in the $p$th place, 0 elsewhere).
Equivalently,
spinor roots constitute a subset $\bsigma_p = \bedual_p$
of the dual roots of the standard set of simple roots $\be_i$.

For $\SU(n{+}1)$, 
the $n$ spinor roots $\bsigma_p$, $p = 1 , ... , n$
are given by the $n \times (n{+}1)$ matrix
\begin{equation}
\label{SUnspinor}
  \SU(n{+}1) : \quad
  \sigma_{pj}
  =
  \frac{1}{n{+}1}
  \left(
  \begin{array}{c@{\ }c@{\ }c@{\ }c@{\ }c@{\ }c@{\ }c@{\ }c@{\ }c@{\ \ \,}c}
  n &    -1 &    -1 & \ldots & -1 & -1 & -1 \\
  n{-}1 & n{-}1 & -2    & \ldots & -2 & -2 & -2 \\
  n{-}2 & n{-}2 & n{-}2 & \ldots & -3 & -3 & -3 \\
        &       &       & \vdots &    &    &    \\
  2     &     2 &     2 & \ldots &  2 & -(n{-}1) & -(n{-}1) \\
  1     &     1 &     1 & \ldots &  1 & 1 & -n
  \end{array}
  \right)
  \ .
\end{equation}
For each of $\Spin(2n{+}1)$ and $\Sp(n)$
there is just one spinor root $\bsigma_n$,
given by the $1 \times n$ matrices
\begin{subequations}
\label{Spin2n1Spnspinor}
\begin{align}
\label{Spin2n1spinor}
  \Spin(2n{+}1) : \quad
  &
  \sigma_{nj}
  =
  \left(
  \begin{array}{c@{\quad}c@{\quad}c}
  \tfrac{1}{2} & \ldots & \tfrac{1}{2}
  \end{array}
  \right)
  \ ,
\\
\label{Spnspinor}
  \Sp(n) : \quad
  &
  \sigma_{nj}
  =
  \left(
  \begin{array}{c@{\quad}c@{\quad}c}
  1 & \ldots & 1
  \end{array}
  \right)
  \ .
\end{align}
\end{subequations}
For $\Spin(2n)$,
there are two spinor roots $\bsigma_p$, $p = n{-}1,n$,
given by the $2 \times n$ matrix
\begin{equation}
\label{Spin2n1simple}
  \Spin(2n) : \quad
  \sigma_{pj}
  =
  \left(
  \begin{array}{c@{\quad}c@{\quad}c@{\quad}c@{\quad}}
  \tfrac{1}{2} & \ldots & \tfrac{1}{2} & \mback-\tfrac{1}{2} \\[.5ex]
  \tfrac{1}{2} & \ldots & \tfrac{1}{2} & \tfrac{1}{2} \\
  \end{array}
  \right)
  \ .
\end{equation}
The lengths squared of the spinor roots $\bsigma_p$ are
\begin{equation}
\label{spsp}
  \bsigma_p \cdot \bsigma_p
  =
  \left\{
  \begin{array}{cl}
  \displaystyle p(n{+}1{-}p)/(n{+}1) & \SU(n{+}1) \ ,
  \\
  \displaystyle n/4 & \Spin(2n{+}1) ~\mbox{or}~ \Spin(2n) \ ,
  \\
  \displaystyle n & \Sp(n) \ .
  \end{array}
  \right.
\end{equation}

The Cartan matrix associated with the root system
$\{ \bsigma_p , \be_2 , ... , \be_n \}$,
in which the spinor root $\bsigma_p$ replaces the first simple root $\be_1$,
is given by equation~(\ref{Cmx})
with the first row and column replaced by
\begin{align}
\label{Cp}
  C_{1j}
  &=
  c_j \,
  \bsigma_p \cdot \be_j
  \quad
  ( j > 1 )
  \ ,
\nonumber
\\
  C_{i1}
  &=
  \frac{C_{11}}{\bsigma_p \cdot \bsigma_p}
  \be_i \cdot \bsigma_p
  \ .
\end{align}
The choice of $C_{11}$ that yields a Cartan matrix with unit determinant is
\begin{equation}
\label{Cpp}
  C_{11}
  =
  \left\{
  \begin{array}{cl}
  \displaystyle p/(n{+}1{-}p) & \SU(n{+}1) \ ,
  \\
  \displaystyle n/2 & \Spin(2n{+}1) ~\mbox{or}~ \Spin(2n) \ ,
  \\
  \displaystyle n/4 & \Sp(n) \ .
  \end{array}
  \right.
\end{equation}
The resulting Cartan matrices are the same as
the standard Cartan matrices~(\ref{SUn1Cmx}) and~(\ref{spinCmx}),
but with the first row and column replaced by:
\begin{subequations}
\label{Cartanp}
\begin{align}
\label{SUnCartanp}
  \SU(n{+}1) :
  &
  \begin{array}{r@{\ }c@{\ }l@{\ }c@{\quad}c@{\quad}c@{\quad}c@{\quad}l}
  C_{1j}
  &=&
  \Bigl(
  &
  \displaystyle\frac{p}{n{+}1{-}p} & ...0... & \overset{p}{1} & ...0...
  &
  \Bigr)
  \ ,
  \\
  C_{i1}
  &=&
  \Bigl(
  &
  \displaystyle\frac{p}{n{+}1{-}p} & ...0... & \overset{p}{\displaystyle \frac{n{+}1}{(n{+}1{-}p)^2}} & ...0...
  &
  \Bigr)^\transpose
  ,
  \end{array}
\\
\label{Spin2n1Cartanp}
  \Spin(2n{+}1) ~\mbox{or}~ \Sp(n) :
  &
  \begin{array}{r@{\ }c@{\ }l@{\ }c@{\quad}c@{\quad}c@{\quad}l}
  C_{1j}
  &=&
  \Bigl(
  &
  \displaystyle\frac{n}{2} & ...0... & 1
  &
  \Bigr)
  \ ,
  \\[1ex]
  C_{i1}
  &=&
  \Bigl(
  &
  \displaystyle\frac{n}{2} & ...0... & 1
  &
  \Bigr)^\transpose
  ,
  \end{array}
\\
\label{Spin2nCartanp}
  \Spin(2n) :
  &
  \begin{array}{r@{\ }c@{\ }l@{\ }c@{\quad}c@{\quad}c@{\quad}c@{\quad}l}
  C_{1j}
  &=&
  \Bigl(
  &
  \displaystyle\frac{n}{4} & ...0... & \overset{p}{1} & ...0...
  &
  \Bigr)
  \ ,
  \\[1ex]
  C_{i1}
  &=&
  \Bigl(
  &
  \displaystyle\frac{n}{4} & ...0... & \overset{p}{1} & ...0...
  &
  \Bigr)^\transpose
  ,
  \end{array}
\end{align}
\end{subequations}
where $...0...$ denotes a (possibly empty) sequence of zeros,
and the $p$ overscript signifies the $p$th column or row.

All of the Cartan matrices~(\ref{Cartanp}) have unit determinant.
However, the self-dual condition also requires the Cartan matrix
to be integral.
From the expressions~(\ref{Cartanp}) it follows that
the Cartan matrices are integral if and only if $n$
satisfies the condition
\begin{equation}
\label{nk}
  \left\{
  \begin{array}{cc}
  n{+}1 = k m^2 
  ~\mbox{where}~
  m \equiv n{+}1{-}p
  & \SU(n{+}1) \ ,
  \\[.5ex]
  n = 2 k & \Spin(2n{+}1) ~\mbox{or}~ \Sp(n) \ ,
  \\[.5ex]
  n = 4 k & \Spin(2n) \ ,
  \end{array}
  \right.
\end{equation}
for some integral $k$.
For $n$ satisfying condition~(\ref{nk}),
the lengths squared of the spinor roots $\bsigma_p$ are
\begin{equation}
\label{spk}
  \bsigma_p \cdot \bsigma_p
  =
  \left\{
  \begin{array}{cl}
  \displaystyle
  (km{-}1)/k & \SU(k m^2) \ ,
  \\
  \displaystyle k/2 & \Spin(4k{+}1) \ ,
  \\
  \displaystyle 2k & \Sp(2k) \ ,
  \\
  \displaystyle k & \Spin(8k) \ .
  \end{array}
  \right.
\end{equation}
The components $\sigma_{pj}$ of a spinor root $\bsigma_p$,
equations~(\ref{SUnspinor}) and~(\ref{Spin2n1Spnspinor}),
are rational numbers with denominator
\begin{equation}
\label{spj}
  \textrm{denominator}(\sigma_{pj})
  =
  \left\{
  \begin{array}{cl}
  \displaystyle
  (n{+}1)/(n{+}1{-}p) = k m & \SU(n{+}1) \ ,
  \\
  \displaystyle 2 & \Spin(2n{+}1) ~\mbox{or}~ \Spin(2n) \ ,
  \\
  \displaystyle 1 & \Sp(n) \ .
  \end{array}
  \right.
\end{equation}
The groups associated with the standard lattices are actually the
group divided by its centre,
which is $\mathbb{Z}_{km^2}$ for $\SU(km^2)$,
$\mathbb{Z}_2$ for $\Spin(4k{+}1)$ and $\Sp(2k)$,
and $\mathbb{Z}_2 \times \mathbb{Z}_2$ for $\Spin(8k)$.
For $\SU(km^2)$,
the self-dual $m$ lattice is a factor of $km$, equation~(\ref{spj}),
finer than the standard lattice,
and the associated group is $\SU(km^2)/\mathbb{Z}_{m}$.
For $\Spin(4k{+}1)$ and $\Spin(8k)$,
the self-dual lattice is a factor of 2, equation~(\ref{spj}),
finer than the standard lattice,
and the associated groups are
$\Spin(4k{+}1)$ and $\Spin(8k)/\mathbb{Z}_2$.
For $\Sp(2k)$,
the self-dual lattice coincides with the standard lattice,
and the associated group is $\Sp(2k)/\mathbb{Z}_2$.


A direct product of self-dual Cartan matrices of groups
yields a self-dual Cartan matrix for the direct product of the groups.
Further self-dual tori can be found by orbifolding,
modding direct products with respect to elements of their centre
\cite{Conway:1982}.
The self-dual Cartan matrix of a group of rank 1 can be taken
to be the $1 \times 1$ unit matrix.

\subsection{Evading the tachyonic threat}
\label{evadetachyon-sec}

When open strings are quantized on a compactification torus,
zero-mass modes
of the bosonic string must have momentum squared equal to 2
\cite[\S3.8]{Hamilton:2026b},
as originally argued for heterotic strings by \cite{Gross:1985a}.
This translates into the requirement that the string modes be quantized
on nearest-neighbour pairs with separation squared equal to 2.
If there are pairs with separation less than 2,
then the excitations of such modes are tachyonic.
Such tachyonic excitations are unacceptable,
because they correspond to spin~1 gauge bosons.
This is unlike the ground state tachyon, which is acceptable because
it is a spin~0 Lorentz scalar and can be identified as a (the) Higgs field.
Pairs with separation greater than 2 contribute massive bosonic modes,
which do not contribute to the gauge group of massless modes,
and are therefore acceptable.

The spinor root is tachyonic if its length squared~(\ref{spk}) is less than 2,
which can happen if the rank $n$ of the group is small.
A potential solution to the tachyonic threat is to
take the spinor root to be an integral multiple $l$ of the basic spinor root
$\bsigma_p$ given by equations~(\ref{SUnspinor})--(\ref{Spin2n1simple}).
Multiplying the spinor root by $l$ multiplies
the first row $C_{1j}$ and column $C_{i1}$ of the Cartan matrix~(\ref{Cartanp})
by $l$ and $1/l$ respectively,
leaving $C_{11}$ unchanged.
For $\Spin(2n{+}1)$, $\Sp(n)$, or $\Spin(2n)$,
no such multiplication is possible, that is, the multiplier $l$ must equal 1,
because the first row and column of the Cartan matrix both contain a value 1,
which would become respectively $l$ and $1/l$,
which are both integral only if $l = 1$.

$\Spin(2n{+}1)$ and $\Sp(n)$ are not simply-laced, \S\ref{sep2-sec},
and they are not viable as gauge groups on a bosonic torus.

For $\Spin(8k)$, equation~(\ref{spk}) shows that the spinor root
of a self-dual lattice of $\Spin(8k)/\mathbb{Z}_2$ has length squared $\geq 2$
provided that $k \geq 2$.
In the case $k = 1$, corresponding to $\Spin(8)/\mathbb{Z}_2$,
the spinor root is tachyonic.
In the special case $k = 2$, corresponding to $\Spin(16)/\mathbb{Z}_2$,
the spinorial root has length squared 2.
This spinorial root is not on the standard lattice,
since equation~(\ref{spj}) implies that
self-dual lattices of $\Spin(8k)/\mathbb{Z}_2$
are a factor 2 finer than the $\Spin(8k)/(\mathbb{Z}_2{\times}\mathbb{Z}_2)$
standard lattices.
The gauge group in the special case is not $\Spin(16)/\mathbb{Z}_2$
but rather the larger group $\EE_8$:
the 120 adjoint generators of $\Spin(16)/\mathbb{Z}_2$ 
combine with the $2^7 = 128$ spinor simple roots
to yield the 248 adjoint generators of $\EE_8$,
the only Lie group whose standard Cartan matrix is self-dual and Euclidean.
This is consistent with the fact that $\Spin(16)$ does not appear in
the \cite{Conway:1982}'s list,
but $\EE_8$ and $\Spin(8k)$ with $k \geq 3$ do.

For $\SU(km^2)$ on the other hand,
the spinor root {\em can\/} be taken to be an integer $l$ times $\bsigma_p$.
If this is done, the first row and column~(\ref{SUnCartanp})
of the Cartan matrix become
\begin{equation}
\label{SUnCartanpk}
  \SU(km^2) :
  \begin{array}{r@{\ }c@{\ }l@{\ }c@{\quad}c@{\quad}c@{\quad}c@{\quad}l}
  C_{1j}
  &=&
  \Bigl(
  &
  \displaystyle km{-}1 & ...0... & \overset{p}{l} & ...0...
  &
  \Bigr)
  \ ,
  \\
  C_{i1}
  &=&
  \Bigl(
  &
  \displaystyle km{-}1 & ...0... & \overset{p}{\displaystyle \frac{k}{l}} & ...0...
  &
  \Bigr)^\transpose
  ,
  \end{array}
\end{equation}
which remains integral provided that $l$ is a divisor of $k$.

\latticetilefig

The lattice generated by a spinor root $l \bsigma_{n+1-m}$
may be tachyonic even if the root is itself non-tachyonic
(length squared $\geq 2$).
The shortest path between a spinor root $l \bsigma_{n+1-m}$ and any standard
root is obtained by adding and subtracting integers from the components
of the spinor root while keeping their sum equal to zero,
until every component lies within the interval $[-1,1]$.
The shortest path corresponds to the length squared of the spinor root
$\bsigma_{n+1-lm}$ with $lm$ in place of $m$.
The largest value of $lm$ is $km$, which is always less than $n{+}1 = km^2$.
The length squared of the root
$\bsigma_{n+1-lm}$ is
\begin{equation}
\label{spkl}
  \SU(k m^2) : \ 
  \frac{lm (n{+}1{-}lm)}{n{+}1}
  =
  \frac{l(km-l)}{k}
  =
  lm - \frac{l^2}{k}
  \ .
\end{equation}
All three parameters $\{m,k,l\}$, Table~\ref{notation},
are needed to characterize a torus fully,
because although $\SU(km^2)$ lattices with the same $k m^2$ and $lm$
specify the same lattice and the same group $\SU(km^2)/\mathbb{Z}_{lm}$,
the direction of the spinor root,
which determines the direction of periodicity of the torus along that root,
is specified by $m$.

If $m = 1$, and if $l$ takes its largest possible value $l = k$,
then the length squared~(\ref{spkl}) is 0,
meaning that the spinor lattice coincides with the standard lattice
$\SU(n{+}1)/\mathbb{Z}_{n+1}$,
and there is no tachyon.
Thus self-dual lattices of $\SU(n{+}1)/\mathbb{Z}_{n+1}$
with $\{m,k,l\} = \{1,n{+}1,n{+}1\}$
exist and are non-tachyonic for any $n$.

Figure~\ref{latticetile} illustrates the example of
the self-dual $\SU(3)/\mathbb{Z}_3$ $\{1,3,3\}$ lattice, along with
the standard non-self-dual $\SU(3)/\mathbb{Z}_3$ lattice,
and the tachyonic self-dual $\SU(3)$ $\{1,3,1\}$ lattice.

Table~\ref{etab} gives the self-dual root systems and Cartan matrices
for irreducible Lie groups of ranks 1 and 2.
The Cartan matrix of the self-dual $\SU(2)/\mathbb{Z}_2$ $\{1,2,2\}$ lattice
consists of the $1 \times 1$ unit matrix
$\begin{pmatrix} 1 \end{pmatrix}$.
The $\Spin(5)$ and $\Sp(2)/\mathbb{Z}_2$ lattices are not simply-laced,
\S\ref{sep2-sec}.

\etab

If the length squared~(\ref{spkl}) takes the special value 2,
then the spinorial roots contribute additional massless gauge bosons
over and above those of the nominal $\SU(n{+}1)$ group,
and the gauge group is not $\SU(n{+}1)$ but rather some larger group.
From equation~(\ref{spkl}),
the special value 2 is attained when $m = (l/k) + (2/l)$,
which is achieved by just two groups, $\SU(8)$ and $\SU(9)$.

For $\SU(8)$, the special lattice where the spinor root has length squared 2
occurs for $\{m,k,l\} = \{1,8,4\}$ or $\{2,2,2\}$.
The gauge group in this case is not $\SU(8)/\mathbb{Z}_4$
but rather $\EE_7/\mathbb{Z}_2$:
the 63 adjoint generators of $\SU(8)$ combine with the
$\binomial{8}{4} = 70$ simple spinor roots to yield the
133 adjoint generators of $\EE_7$.
A genuine $\SU(8)/\mathbb{Z}_8$ lattice on the other hand is attained by
$\{m,k,l\} = \{1,8,8\}$.
The lattices of both $\EE_7$ and $\SU(8)$ are non-Euclidean,
and neither appears in \cite{Conway:1982}'s list.

For $\SU(9)$, the special lattice where the spinor root has length squared 2
occurs for $\{m,k,l\} = \{1,9,3\}$ or $\{3,1,1\}$.
The gauge group in this case is not $\SU(9)/\mathbb{Z}_3$ but rather $\EE_8$:
the 80 adjoint generators of $\SU(9)$
combine with the $2 \binomial{9}{3} = 168$ simple spinor roots
to yield the 248 adjoint generators of $\EE_8$.
A genuine $\SU(9)/\mathbb{Z}_9$ lattice on the other hand is attained by
$\{m,k,l\} = \{1,9,9\}$.
The lattice of $\EE_8$ is Euclidean,
but the lattice of $\SU(9)$ is not;
the former appears in \cite{Conway:1982}'s list,
while the latter does not.

The Cartan matrix~(\ref{SUnCartanpk}) is symmetric,
and the metric therefore Euclidean, if $k = l^2$.
In this case the length squared~(\ref{spkl}) of the spinor root
$\bsigma_{n+1-lm}$
is $lm{-}1$
which is non-tachyonic (0),
tachyonic (1), critical (2), and non-tachyonic ($> 2$)
as $lm = 1$, 2, 3, and $\geq 4$.
Since $n{+}1 = k m^2$,
the groups with Euclidean metric are $\SU((lm)^2)$
with argument equal to the square of an integer $lm$.
The smallest such group is $\SU(4)/\mathbb{Z}_2$ $\{1,4,2\}$,
but that lattice is tachyonic, therefore inadmissible.
A genuine $\SU(4)/\mathbb{Z}_4$ lattice is attained by $\{m,k,l\} = \{1,4,4\}$,
but that lattice is non-Euclidean,
and $\SU(4)$ does not appear in \cite{Conway:1982}'s list.
The next Euclidean lattice, $lm = 3$, is that for $\SU(9)$,
which has been considered above.
The next Euclidean lattice, $lm = 4$,
is that for $\SU(16)/\mathbb{Z}_4$ $\{4,1,1\}$ or $\{2,4,2\}$.

Certain self-dual $\SU(4k)$ lattices are sublattices
of self-dual $\Spin(8k)$ lattices with spinor root
$\bsigma_n = \{ \tfrac{1}{2}, ..., \tfrac{1}{2} \}$,
the second of the two spinor roots~(\ref{Spin2n1simple}).
A self-dual $\SU(4k)/\mathbb{Z}_{4k}$ $\{1,4k,4k\}$ lattice
coincides with the non-self-dual standard lattice,
and is a sublattice of the standard non-self-dual
$\Spin(8k)/(\mathbb{Z}_2{\times}\mathbb{Z}_2)$ lattice,
which is itself a sublattice of the self-dual
$\Spin(8k)/\mathbb{Z}_2$ lattice.
Self-dual $\SU(4k)/\mathbb{Z}_{2k}$ $\{1,4k,2k\}$ and $\{2,k,k\}$ lattices
are a factor 2 finer than the standard lattice,
and are sublattices of the self-dual $\Spin(8k)/\mathbb{Z}_2$ lattice.

Self-dual $\Spin(8k)/\mathbb{Z}_2$
lattices are non-tachyonic only for $k \geq 2$.
In the special case $k = 2$,
the self-dual $\SU(8)/\mathbb{Z}_4$ $\{1,8,4\}$ and $\{2,2,2\}$ lattices
are actually those of $\EE_7/\mathbb{Z}_2$, not $\SU(8)/\mathbb{Z}_4$,
and they embed in the self-dual $\Spin(16)/\mathbb{Z}_2$ lattice,
which is actually that of $\EE_8$, not $\Spin(16)/\mathbb{Z}_2$.
The $\SU(8)/\mathbb{Z}_8$ $\{1,8,8\}$ lattice is on the other hand a genuine
self-dual $\SU(8)/\mathbb{Z}_8$ lattice,
which is a sublattice of the self-dual $\EE_7/\mathbb{Z}_2$ lattice,
which is a sublattice of the self-dual $\EE_8$ lattice.
The self-dual product lattice
$\SU(8)_R/\mathbb{Z}_8 \times \SU(8)_L/\mathbb{Z}_8$
is a sublattice of $\EE_{8} \times \EE_{8}$,
which is one of the lattices of heterotic string theory
\cite{Gross:1985a}.

The self-dual
$\SU(16)/\mathbb{Z}_{16}$ $\{1,16,16\}$ lattice
coincides with the non-self-dual standard lattice.
The self-dual
$\SU(16)/\mathbb{Z}_8$ $\{1,16,8\}$, and $\{2,4,4\}$ lattices
are a factor 2 finer than the standard lattice,
and are sublattices of the self-dual
$\Spin(32)/\mathbb{Z}_2$ lattice,
which is the other of the lattices of heterotic string theory
\cite{Gross:1985a}.


\subsection{Simply-laced root systems}
\label{sep2-sec}

Massless gauge bosons on a bosonic torus arise
(1) from Kaluza-Klein modes, whose number equals the rank $n$ of the lattice,
and
(2) from simple roots of length squared equal to 2
\cite{Gross:1985a}.
If the dimension of the gauge group is $d$,
then the number of roots of length squared 2 must be exactly $d{-}n$.
Such lattices are called simply-laced.
This subsection~\ref{sep2-sec} shows that only $\SU(n{+}1)$ and $\Spin(2n)$
are simply-laced, therefore viable as gauge groups on a bosonic torus.
$\Spin(2n{+}1)$ and $\Sp(n)$ are not simply-laced,
and are not viable.

The standard root system of $\SU(n{+}1)$
has $n(n{+}1)$ roots (raising and lowering operators) of the form
\begin{equation}
\label{esimp}
  \{ ..0.. , 1 , ..0.. , -1 , ..0.. \}
  ~\mbox{and}~
  \{ ..0.. , -1 , ..0.. , 1 , ..0.. \}
  \ ,
\end{equation}
which have lengths squared 2.
The standard root systems of $\Spin(2n{+}1)$, $\Sp(n)$
and $\Spin(2n)$ have,
in addition to $(n{-}1)n$ roots of the form~(\ref{esimp}),
$(n{-}1)n$ roots of the form
\begin{equation}
\label{ep}
  \{ ..0.. , 1 , ..0.. , 1 , ..0.. \}
  ~\mbox{and}~
  \{ ..0.. , -1 , ..0.. , -1 , ..0.. \}
  \ ,
\end{equation}
which likewise have lengths squared 2.
In all, the number of roots of length-squared 2 is
\begin{equation}
\label{dnact}
  \textrm{number of length$^2$ 2 roots}
  =
  \left\{
  \begin{array}{cl}
  \displaystyle n(n{+}1) & \SU(n{+}1) \ ,
  \\
  \displaystyle 2n(n{-}1) &
  \Spin(2n{+}1) ~\mbox{or}~ \Sp(n) ~\mbox{or}~ \Spin(2n) \ .
  \end{array}
  \right.
\end{equation}
By comparison, the dimension $d$ minus rank $n$ of the gauge group is
\begin{equation}
\label{dnreq}
  d - n
  =
  \left\{
  \begin{array}{cl}
  \displaystyle n(n{+}1) & \SU(n{+}1) \ ,
  \\
  \displaystyle 2 n^2 & \Spin(2n{+}1) ~\mbox{or}~ \Sp(n) \ ,
  \\
  \displaystyle 2n(n{-}1) & \Spin(2n) \ ,
  \end{array}
  \right.
\end{equation}
which agrees with the number of length-squared 2 roots only for
$\SU(n{+}1)$ and $\Spin(2n)$.

The reason for the discrepancy in the case of
$\Spin(2n{+}1)$ and $\Sp(n)$ is that they have,
in addition to the length-squared 2 roots,
$2n$ roots of the form
\begin{equation}
  \left\{
  \begin{array}{cl}
  \{ ..0.. , 1 , ..0.. \}
  ~\mbox{and}~
  \{ ..0.. , -1 , ..0.. \}
  & \Spin(2n{+}1) \ ,
  \\
  \{ ..0.. , 2 , ..0.. \}
  ~\mbox{and}~
  \{ ..0.. , -2 , ..0.. \}
  & \Sp(n) \ ,
  \end{array}
  \right.
\end{equation}
which have lengths squared respectively 1 and 4.
The length-squared 1 roots of $\Spin(2n{+}1)$ are tachyonic,
so $\Spin(2n{+}1)$ is inadmissible as a gauge group.
The length-squared 4 roots of $\Sp(n)$ would yield massive
rather than massless gauge bosons.
While the resulting $\Sp(n)$ torus is acceptable,
the gauge group of massless bosons is that of $\Spin(2n)$ and not $\Sp(n)$,
so $\Sp(n)$ is not acceptable as a gauge group.

Of the exceptional groups,
only $\EE_7/\mathbb{Z}_2$ and $\EE_8$ are both self-dual and simply-laced.
$\GG_2$ and $\FF_4$ are self-dual but not simply-laced,
while $\EE_6$ and $\EE_7$ are simply-laced but not self-dual.

\section{Holonomy group of the fermionic D-brane}
\label{holonomy-sec}

The purpose of this section~\ref{holonomy-sec}
is to point out that the fermionic D-brane must be a Calabi-Yau
manifold after symmetry breaking to the standard model,
because the holonomy group must be a subgroup of the symmetry group.

The holonomy group of a manifold is the group of transformations
of the tangent space when parallel transported around all possible piecewise
differentiable closed loops
\cite{Nomizu:1961}.
The holonomy group of the fermionic D-brane must be a subgroup of the gauge
group, the group of local symmetry transformations of the tangent space.
If the geometry of the $N = 10$ compact components of the fermionic D-brane is
Riemannian, then the holonomy group of the D-brane can be at most $\Spin(10)$.
Although $\Spin(10)$ is a subgroup of the gauge group $\SU(16)$,
the two groups share the same spinor representation.

An essential conjecture of \cite{Hamilton:2026}
is that the open-string tachyon is just the Higgs field.
If this is correct,
then instability of the tachyon leads not to the decay of D-branes,
as proposed by Sen
and others
\cite{Sen:1999b,Sen:2003,Sen:2005,Bergshoeff:2000},
but rather to the reduction of the holonomy group of the D-brane.

The grand Higgs field $\langle \bT \rangle$, equation~(\ref{Higgsnuvac}),
breaks $\Spin(10)$ to the Pati-Salam group
$\Spin(4)_w \times \Spin(6)_c$.
This is true even in the regime where the gauge group $\SU(16)$ is broken
only to $\SU(8)_R \times \SU(8)_L$,
and not yet to the Pati-Salam group.
The de Rham \cite{deRham:1952} decomposition theorem states
that if the holonomy group is a product,
then the parent manifold is a direct product,
provided that the manifold is
simply connected,
Riemannian (i.e.\ spacelike), compact,
and torsion-free,
e.g.\ \cite[\S10.43]{Besse:1997}.
If the manifold is not simply-connected, then the de Rham decomposition theorem
applies to the manifold's universal cover.
If torsion does not vanish, then the holonomy group places no constraint
on the possible product structure of the manifold.

Spinors have a natural complex structure, and the Clifford algebra
generated by outer products of spinors inherits that complex structure.
A complex manifold of $n$ complex dimensions
($2n$ real dimensions)
with $\U(n)$ holonomy
is called a K{\"a}hler $n$-fold,
while one
with $\SU(n)$ holonomy
is called a Calabi-Yau $n$-fold,
e.g.\ \cite{Moroianu:2007}.
Calabi-Yau manifolds 
have the property that they are Ricci-flat
(carry zero energy-momentum),
which famously makes them prime suspects for the hypothesized
6 hidden dimensions of 10~dimensional superstring theory
\cite{Candelas:1985}.


After Pati-Salam symmetry breaking to the standard model,
the holonomy group must be a subgroup of the standard model group
$\U(1)_Y \times \SU(2)_L \times \SU(3)_c$.
The hypercharge $\U(1)_Y$ factor cannot contribute to the holonomy group,
because $\U(1)_Y \subset \U(1)_R \times \U(1)_{B-L}$
rotates both the weak and colour parts of the tangent space
\cite[transformation~(58)]{Hamilton:2022b},
so it cannot rotate a separate factor of the manifold
as would be required by the de Rham theorem;
and $\U(1)_Y$ cannot be subsumed into just one of
either the weak $\SU(2)_L$ or the colour $\SU(3)_c$ factors,
yielding a putative holonomy group either $\U(2)_L \times \SU(3)_c$
or $\SU(2)_L \times \U(3)_c$.
Therefore the holonomy group is at most
$\SU(2)_L \times \SU(3)_c$.
If the holonomy group is
$\SU(2)_L \times \SU(3)_c$,
then by the de Rham theorem the universal cover of the D-brane is
the direct product of a weak Calabi-Yau two-fold
with a colour Calabi-Yau three-fold.
The holonomy group could also be a subgroup of
$\SU(2)_L \times \SU(3)_c$;
for example,
the holonomy group could be $\SU(3)_c$,
in which case the manifold would be a direct product
of a flat two-fold (a torus) and a Calabi-Yau three-fold.

After electroweak symmetry breaking to the present-day gauge group
$\U(1)_Q \times \SU(3)_c$,
the universal cover of the D-brane simplifies to a direct product
of a flat two-fold with a colour Calabi-Yau three-fold.
Again, the $\U(1)_Q$ electromagnetic factor cannot contribute
to a separate factor of the manifold.

An equivalent condition for a complex manifold to be Calabi-Yau
is the existence of a covariantly constant spinor
\cite{Bao:2020}.
Indeed, after Pati-Salam symmetry breaking to the standard model
at $\sim 10^{12} \unit{GeV}$
there is a covariantly constant spinor,
the right-handed neutrino $\nu_\Upup$,
which is a singlet under all standard-model transformations.
The grand Higgs field~(\ref{Higgsnuvac}) breaks $t$-symmetry,
and is able to generate a Majorana mass term
$\bar{\nu} \cdot \langle \bT \rangle \nu
= \nu^\dagger \bgamma^-_t \langle \bT \rangle \nu$
for the right-handed neutrino by flipping its $t$-bit,
$\nu_\Upup \leftrightarrow \bar{\nu}_{\Downup}$
\cite{Hamilton:2022b}.
However,
the right-handed neutrino can acquire its Majorana mass only after
Pati-Salam symmetry breaking to the standard model,
because only then is the right-handed neutrino isolated into a standard-model
singlet with zero conserved standard-model charge.

\section{Conclusions}
\label{conclusions-sec}

Old-fashioned bosonic string theory has a great advantage over
supersymmetric string theory in that the old theory correctly predicts
the algebraic relation between fermions and bosons seen in the standard model,
whereas supersymmetry does not.
Bosonic string theory was originally discarded as a theory of the strong force
because it predicted cross-sections
decaying exponentially above the string (strong) scale,
whereas QCD, which became part of the standard model in the mid 1970s,
correctly predicted a milder power-law decay
\cite{Miller:1972}.
Nowadays string theory is understood to be a theory of quantum gravity,
and the string scale probably lies at far higher energy.

Textbooks commonly reject bosonic string theory on the grounds that
the spectrum of bosonic strings does not include fermions,
and that the ground state of the bosonic string is tachyonic.
In a recent paper
\cite{Hamilton:2026},
we offered arguments rebutting the textbook narrative.

The purpose of the present paper has been to explore
what might be the possible geometry of an open bosonic string theory
that fits the standard model.
The basic setup is that fermions occupy the D-brane boundary of open strings,
and that, as in heterotic theory \cite{Gross:1985a},
additional bosonic dimensions
fill out the compactification torus of a compact gauge group.
A key string-theory constraint is the Chan-Paton condition
that the gauge group transform in a tensor
representation of the spinor representation.
As pointed out in the 1970s
\cite{Georgi:1975,Fritzsch:1975},
a generation of fermions of the standard model
transforms in the spinor representation of the group $\Spin(N)$
(the covering group of $\SO(N)$) with $N = 10$.
In that case the Chan-Paton condition imposes that the gauge group
be the group $G^2(N) = \U(2^{N/2-1}) = \U(16)$,
Table~\ref{group},
generated by multivectors of grade 2~(mod~4).

The fact that $\Spin(10)$ chirality coincides with Dirac $\Cl(3,1)$ chirality
implies that the $\U(1)_N = \U(1)_{yzrgb}$ factor of
$\U(16) = \U(1)_{yzrgb} \times \SU(16)$
can be interpreted consistently as generating a transverse spatial rotation
of the 3+1 large spacetime dimensions,
leaving $\SU(16)$ as the internal compact gauge group.
The coincidence of chiralities points to a redundancy
between the 5 bits of $\Spin(10)$ and the 2 bits of the Dirac algebra.
Section~\ref{geomDbrane-sec}
explores whether it is possible to accommodate
the internal gauge group $G^2(N)$ (modulo a $\U(1)_N$ factor)
and the Dirac algebra $\Cl(3,1)$
as commuting subalgebras of $\Cl(N{+}1,1)$ in $N{+}2$ dimensions,
as required by the Coleman-Mandula theorem
\cite{Coleman:1967,Mandula:2015}.
Section~\ref{geomDbrane-sec} concludes
that this is possible in and only in $N = 2$~(mod~8) compact dimensions,
equation~(\ref{N2mod8}),
consistent with $N = 10$.
The basis vectors
of the Dirac algebra are given in terms of the basis vectors
of $\Cl(N{+}1,1)$ by equations~(\ref{vectorsspinNg}).
The Dirac vectors satisfy the Dirac algebra, as they should,
and they commute with the generators of the internal group $\SU(2^{N/2-1})$,
as required by Coleman-Mandula,
provided that imaginary generators of $\SU(2^{N/2-1})$
are modified by multiplying them by $\varkappa_N$,
adjustment~(\ref{adjustgen}).
The nature and necessity of that adjustment is explained in the
accompanying paragraph.

The gauge group
$\SU(16)$
has rank 15,
implying a bosonic compactification torus of that dimension,
\S\ref{geomtorus-sec}.
Combined with the 11+1 dimensions of the fermionic D-brane,
the total number of dimensions is $12{+}15 = 27$,
one more than the number 26 required by bosonic string theory.

We previously argued \cite{Hamilton:2022b}
in favour of a grand unified theory theory based on $\Spin(11,1)$,
in which the Dirac algebra $\Cl(3,1)$ and the $\Spin(10)$ algebra
are commuting subalgebras of $\Cl(11,1)$ as required by Coleman-Mandula.
\cite{Hamilton:2022b} concluded that
there is a unique minimal symmetry-breaking chain
from the grand unified group to the standard model,
and a unique associated minimal symmetry-breaking Higgs sector
consisting of a single multiplet in the adjoint representation
of the gauge group.
\cite{Hamilton:2022b} argued that the grand unified group was $\Spin(11,1)$,
or perhaps $\Spin(10,1)$,
but the present paper reaches a different conclusion,
that the grand unified group was $\SU(16)$.
The grand Higgs field $\langle \bT \rangle$,
equation~(\ref{Higgsnuvac}),
remains unchanged.
The grand Higgs field $\langle \bT \rangle$
breaks $\SU(16)$ to $\U(1)_{rgb} \times \SU(8)_R \times \SU(8)_L$,
transformation~(\ref{SU16SU8SU8}),
where $\U(1)_{rgb}$ is the abelian group generated by
the colour pseudoscalar $I_{rgb}$.
Whereas before grand symmetry breaking
the 10 dimensional pseudoscalar $I_N = I_{yzrgb}$
generated a transverse spatial rotation,
equation~(\ref{lorentzspinNgJs3}),
after grand symmetry breaking
the colour pseudoscalar $I_{rgb}$
generates a transverse spatial rotation,
equation~(\ref{lorentzspin10ewJs3}).
The vectors of the Dirac algebra are modified from
equations~(\ref{vectorsspinNg}) before grand symmetry breaking
to equations~(\ref{vectorsspin10ew}) after grand symmetry breaking;
the latter agree with those of \cite[eqs.~(25)]{Hamilton:2022b}.

The gauge group $\SU(8)_R \times \SU(8)_L$ has rank 14,
which combined with the 11+1 dimensions of the fermionic D-brane,
yields a total of
$12{+}14 = 26$ dimensions,
in agreement with the number 26 required by bosonic string theory.

The grand symmetry breaking envisaged in \cite{Hamilton:2022b}
differs in three interesting ways from that of the present paper.
First,
whereas \cite{Hamilton:2022b} argued that spacetime had 11+1 (or possibly 10+1)
dimensions before grand symmetry breaking,
the present paper leads to the conclusion that there were 3+1
large spacetime dimensions before as well as after grand symmetry breaking.
Second, in \cite{Hamilton:2022b}
grand unification occurred at $\approx 10^{15} \unit{GeV}$,
below the lower limit of $\approx 4 \times 10^{15} \unit{GeV}$
estimated by \cite{King:2021b} from the Super-Kamiokande lower limit
on the proton lifetime \cite{Takenaka:2020}.
The presence of a $\SU(8)_R \times \SU(8)_L$ phase above $10^{15} \unit{GeV}$,
Figure~\ref{coupling16},
alleviates the possible tension.
Third,
\cite{Hamilton:2022b} puzzled over the fact that
the 4 time-weak bivectors
$\bgamma^+_t \bgamma^\pm_k$, $k = y,z$
have precisely the properties of the unbroken 4-component electroweak multiplet
required by the Weinberg theory \cite{Weinberg:1967}
of electroweak symmetry breaking,
yet those bivectors failed to commute with the grand Higgs field
$\langle \bT \rangle$
and so should not have been available as an unbroken symmetry.
The present paper offers an elegant solution to the problem,
which is that the longitudinal dimension $\bgamma^+_t$ was already part of the
3+1 large spacetime dimensions, equation~(\ref{vectorsspinNg3}),
and was not available to be part of any internal gauge symmetry.

In string theory,
a bosonic compactification torus
must be self-dual, non-tachyonic, and simply-laced.
The Cartan matrices of the non-exceptional simple Lie groups are
not self-dual,
but, as in heterotic $\Spin(32)$ theory \cite{Gross:1985a},
a self-dual torus can be constructed by replacing one of the standard
roots with a spinor root.
Section~\ref{geomtorus-sec} shows that the groups
$\SU(n{+}1)/\mathbb{Z}_{n+1}$
for any $n \geq 1$,
and $\Spin(8k)/\mathbb{Z}_2$ for $k \geq 3$,
admit spinor-root-substituted, self-dual, non-tachyonic, simply-laced
compactification tori.
The bosonic $\SU(16)/\mathbb{Z}_{16}$
torus is a subtorus of
the $\Spin(32)/\mathbb{Z}_2$ torus of heterotic string theory,
while the $(\SU(8)_R/\mathbb{Z}_8) \times (\SU(8)_L/\mathbb{Z}_8)$
torus is a subtorus of
the $\EE_{8} \times \EE_{8}$ torus of heterotic string theory.

Modding an $\SU(n{+}1)$ group by its centre $\mathbb{Z}_{n+1}$
ensures that the gauge group $\SU(n{+}1)/\mathbb{Z}_{n+1}$
adjusts charges by integral amounts,
thereby mapping fermions into fermions (and bosons into bosons),
rather than changing charges by nonintegral amounts.
Modding leaves the adjoint representation unchanged,
because all generators of a group commute with all elements of its centre.

\cite{Hamilton:2022b}'s conclusion that the Higgs fields
that mediate symmetry breaking in the $\Cl(11,1)$ theory
belong to a single Higgs multiplet transforming in the adjoint representation
of the gauge group
is consistent with the string-theory requirement that the
open-string tachyon transform, like other open strings,
in the adjoint representation.
If the open-string tachyon is the Higgs field,
then symmetry breaking leads not to a decay of D-branes
as proposed by Sen \cite{Sen:1999b,Sen:2003,Sen:2005,Bergshoeff:2000},
but rather to a reduction of the holonomy group of the
10 compact dimensions of the fermionic D-brane.
Spinors have a natural complex structure,
and the D-brane manifold inherits that structure.
Manifolds of $n$ complex dimensions ($2n$ real dimensions)
are called $n$-folds.
The holonomy group must be a subgroup of the gauge group,
and if the fermionic D-brane forms a Riemannian manifold,
then its holonomy group can be no larger than $\Spin(10)$.
The de Rham \cite{deRham:1952} theorem states that (absent torsion)
if the holonomy group is a product,
then the underlying manifold is a direct product.
After grand symmetry breaking,
the holonomy group is a subgroup of the Pati-Salam group
$\Spin(4)_w \times \Spin(6)_c$,
and the manifold must be a direct product
of a weak 2-fold and a colour 3-fold.
After Pati-Salam symmetry breaking to the standard model
$\U(1)_Y \times \SU(2)_L \times \SU(3)_c$,
the manifold must be a product of a weak Calabi-Yau 2-fold
with a colour Calabi-Yau 3-fold;
the $\U(1)_Y$ factor rotates both weak and colour sectors,
and cannot generate a separate factor of the manifold.
After electroweak symmetry breaking to the present-day gauge group
$\U(1)_Q \times \SU(3)_c$,
the manifold simplifies to the product of a weak flat 2-fold (a torus)
with a colour Calabi-Yau 3-fold.
Calabi-Yau manifolds 
have the property that they are Ricci-flat
(carry zero energy-momentum).
A D-brane carrying (almost) zero energy
would be consistent with the low energy of the vacuum today, the dark energy.

The general conclusion is that classic bosonic string theory,
albeit at the grand rather than the strong scale,
looks quite promising, perhaps surprisingly so.
It deserves further rigorous scrutiny.

The present paper has confined itself to addressing the possible
geometry of an open bosonic string theory that agrees with the standard model.
In a companion paper \cite{Hamilton:2026b}
we pursue string-theory aspects of the model.

\section*{Acknowledgments}
We thank Edilson Reyes for correspondence
regarding the stability of the electroweak Higgs field,
and anonymous referees for helpful suggestions.

\section*{Funding}

This research did not receive any specific grant from funding agencies
in the public, commercial, or not-for-profit sectors.

\section*{Data}

This research has no associated data.


\begin{appendices}

\section{Cl(11,1) chart of fermions}

In the $\Cl(11,1)$ model,
the $2^6 = 64$ spinors of a generation (the electron generation) of fermions
fill the following chart,
arranged in columns by the number of $\Cl(10)$ up-bits,
reproduced from \cite[chart~(18)]{Hamilton:2022b}:
\begin{equation}
\label{tyzrgbtab}
  \begin{array}{c@{\quad}c@{\quad}c@{\quad}c@{\quad}c@{\quad}c}
  \hline
  \multicolumn{6}{c}{\mbox{Fermions of $\Cl(11,1)$, arranged by the number of $\Cl(10)$ up-bits}}
  \\
  0 & 1 & 2 & 3 & 4 & 5
  \\
  \hline
  \noalign{\vskip .5ex}
  \mbox{--} : \ 
  \substack{\displaystyle
  \bar{\nu}_{\Updown}
  \\\displaystyle
  \nu_{\Downdown}
  }
  &
  y : \ 
  \substack{\displaystyle
  \bar{\nu}_{\Downdown}
  \\\displaystyle
  \nu_{\Updown}
  }
  &
  \phantom{d}\bar{c} : \ 
  \substack{\displaystyle
  \bar{u}_{\Updown}^{\, \bar{c}}
  \\\displaystyle
  u_{\Downdown}^{\, c}
  }
  &
  \phantom{d}y\bar{c} : \
  \substack{\displaystyle
  \bar{u}_{\Downdown}^{\, \bar{c}}
  \\\displaystyle
  u_{\Updown}^{\, c}
  }
  &
  zrgb : \ 
  \substack{\displaystyle
  \nu_{\Downup}
  \\\displaystyle
  \bar{\nu}_{\Upup}
  }
  &
  yzrgb : \ 
  \substack{\displaystyle
  \nu_{\Upup}
  \\\displaystyle
  \bar{\nu}_{\Downup}
  }
  \\[2ex]
  &
  z : \ 
  \substack{\displaystyle
  \bar{e}_{\Downdown}
  \\\displaystyle
  e_{\Updown}
  }
  &
  yz : \ 
  \substack{\displaystyle
  \bar{e}_{\Updown}
  \\\displaystyle
  e_{\Downdown}
  }
  &
  rgb : \ 
  \substack{\displaystyle
  e_{\Upup}
  \\\displaystyle
  \bar{e}_{\Downup}
  }
  &
  yrgb : \ 
  \substack{\displaystyle
  e_{\Downup}
  \\\displaystyle
  \bar{e}_{\Upup}
  }
  &
  \\[2ex]
  &
  c : \ 
  \substack{\displaystyle
  d_{\Upup}^{\, c}
  \\\displaystyle
  \bar{d}_{\Downup}^{\, \bar{c}}
  }
  &
  yc : \ 
  \substack{\displaystyle
  d_{\Downup}^{\, c}
  \\\displaystyle
  \bar{d}_{\Upup}^{\, \bar{c}}
  }
  &
  \phantom{d}z\bar{c} : \ 
  \substack{\displaystyle
  \bar{d}_{\Downdown}^{\, \bar{c}}
  \\\displaystyle
  d_{\Updown}^{\, c}
  }
  &
  \phantom{d}yz\bar{c} : \ 
  \substack{\displaystyle
  \bar{d}_{\Updown}^{\, \bar{c}}
  \\\displaystyle
  d_{\Downdown}^{\, c}
  }
  \\[2ex]
  &
  &
  zc : \ 
  \substack{\displaystyle
  u_{\Downup}^{\, c}
  \\\displaystyle
  \bar{u}_{\Upup}^{\, \bar{c}}
  }
  &
  yzc : \ 
  \substack{\displaystyle
  u_{\Upup}^{\, c}
  \\\displaystyle
  \bar{u}_{\Downup}^{\, \bar{c}}
  }
  &
  &
  \\[1.7ex]
  \hline
  \end{array}
\end{equation}
The left element of each entry (before the colon) signifies which
of the $\Cl(10)$ $yzrgb$ bits are up, from -- (no bits up)
in the leftmost (0) column,
to $yzrgb$ (all bits up)
in the rightmost (5) column;
the index $c$ denotes any of the three colours $r,g,b$,
while $\bar{c}$ denotes any of the three anticolours $gb,br,rg$,
the bit-flip of a colour $c$.
The right element (after the colon) of each entry of~(\ref{tyzrgbtab})
is the corresponding fermion-antifermion pair,
the upper and lower parts having $t$-bit respectively up and down.
The fermions comprise 8 different species,
consisting of (electron) neutrinos $\nu$, electrons $e$,
and up and down quarks $u^c$ and $d^c$
in each of three colours $c = r,g,b$.
Each species of fermion appears in 8 different entries,
consistent with the 8 real degrees of freedom of a Dirac spinor.
The Dirac boost bit is $\Uparrow$ or $\Downarrow$ as
the time-weak chirality $\varkappa_{tyz}$ is positive or negative.
The Dirac spin bit is $\uparrow$ or $\downarrow$ as
the colour chirality $\varkappa_{rgb}$ is positive or negative.
The fermion is right- or left-handed as the $\Cl(11,1)$ chirality
$\varkappa_{tyzrgb}$ is positive or negative.
A spinor is a fermion (unbarred) or antifermion (barred)
as the time-colour chirality $\varkappa_{trgb}$ is positive or negative.

Bott-Cartan 8-fold periodicity
\cite{Cartan:1908,Bott:1959,Bott:1970,Coquereaux:1982}
means that there is a close relation between
$\Cl(11,1)$ and $\Cl(3,1)$.
The chart in $\Cl(3,1)$
analogous to the $\Cl(11,1)$ chart~(\ref{tyzrgbtab})
contains $2^2 = 4$ spinors, comprising the 4 real (2 complex) components
of a single (for example right-handed) Weyl spinor $e_\Upup$
and its (left-handed) conjugate antispinor $\bar{e}_\Updown$:
\begin{equation}
\label{cl31tab}
  \begin{array}{c@{\quad\quad}c}
  \hline
  0 & 1
  \\
  \hline
  \noalign{\vskip .5ex}
  \bar{e}_\Updown
  &
  e_\Upup
\\[.5ex]
  e_\Downdown
  &
  \bar{e}_\Downup
\\[.5ex]
  \hline
  \end{array}
\end{equation}
The $\Cl(3,1)$ chart~(\ref{cl31tab}) is arranged by the number of spin up-bits,
which is 0 for $\downarrow$ and 1 for $\uparrow$.
The upper and lower rows are the equivalent of $\Cl(11,1)$
$t$-bit up and down,
which translates in $\Cl(3,1)$ to boost bit up $\Uparrow$ and down $\Downarrow$.

\section{Embedding Spin(10) in SU(16)}

The group $\SU(16)$ has rank 15,
meaning it has 15 mutually commuting diagonal generators,
which comprise
the 5 bivector generators $I_k$
and the 10 hexavector generators $I_{klm}$,
with indices $k,l, ...$ running over $y,z,r,g,b$,
equation~(\ref{Ikm}).
The group $\SU(16)$ has dimension 255,
comprising 45 bivector and 210 hexavector generators in $\Cl(10)$.
The 45 bivectors, the generators of $\Spin(10)$, consist of
5 diagonal generators $I_k$ and 40 nondiagonal generators.
The 210 hexavector generators
consist of 10 diagonal generators $I_{klm}$,
$10{\times}12 = 120$ products of a diagonal quadvector $I_{kl}$
and a nondiagonal bivector,
and $5{\times}16 = 80$ products of a diagonal bivector $I_k$
and a nondiagonal quadvector.
The 40 nondiagonal bivectors
and 120 products of $I_{kl}$ and a nondiagonal bivector
combine to 160 generators that flip 2 bits.
The 80 products of $I_k$ and a nondiagonal quadvector flip 4 bits.

The fermions (and gauge bosons) separate
into two distinct conjugate representations
of $\SU(16)$.
One of the spinor representations contains
8 right-handed fermions $\psi_\Upup$
together with
8 right-handed antifermions $\bar{\psi}_\Downdown$,
while the conjugate representation contains
8 left-handed antifermions $\bar{\psi}_\Updown$
together with
8 left-handed fermions $\psi_\Downup$.
Without loss of generality, restrict to the spinor representation
of $\SU(16)$
containing right-handed fermions $\psi_\Upup$
and right-handed antifermions $\bar{\psi}_\Downdown$.

The nondiagonal generators of $\SU(16)$ split into
$\Spin(10)$ generators that flip 2 bits,
and non-$\Spin(10)$ generators that flip 4 bits.
The subgroup $\SU(8)_R \times \SU(8)_L$ of $\SU(16)$ transitions are given
in equations~(\ref{nueudUpup})--(\ref{SU8}) below.
The remaining $\SU(16)/(\SU(8)_R \times \SU(8)_L)$ transitions
are as follows.
The $24{+}72 = 96$ bivector+hexavector generators
that flip 2 bits generate non-Pati-Salam $\Spin(10)$ transitions
(note that each $\leftrightarrow$ accounts for 2 transformations
$\rightarrow$ and $\leftarrow$)
\begin{equation}
\label{SU16SU8}
  \frac{\SU(16)}{\SU(8)_R \times \SU(8)_L}
  \supset 
  \frac{\Spin(10)}{\Spin(4)_w \times \Spin(6)_c}
  : \ \ 
  \begin{matrix}
  \nu_{\Upup}
  \\[.5ex]
  e_{\Upup}
  \end{matrix}
  \,\leftrightarrow\,
  \begin{matrix}
  \bar{u}^{\bar{c}}_{\Downdown}
  \\[.5ex]
  \bar{d}^{\bar{c}}_{\Downdown}
  \end{matrix}
  \,\leftrightarrow\,
  \begin{matrix}
  u^{c^\prime}_{\Upup}
  \\[.5ex]
  d^{c^\prime}_{\Upup}
  \end{matrix}
  \,\leftrightarrow\,
  \begin{matrix}
  \bar{\nu}_{\Downdown}
  \\[.5ex]
  \bar{e}_{\Downdown}
  \end{matrix}
  \ .
\end{equation}
The 32 hexavector generators
that flip 4 bits are
\begin{equation}
\label{SU16}
  \left. \frac{\SU(16)}{\SU(8)_R \times \SU(8)_L}
  \right/ \!
  \frac{\Spin(10)}{\Spin(4)_w \times \Spin(6)_c}
  : \ \ 
  \begin{matrix}
  \nu_{\Upup}
  \\[.5ex]
  e_{\Upup}
  \end{matrix}
  \,\leftrightarrow\,
  \begin{matrix}
  \bar{\nu}_{\Downdown}
  \\[.5ex]
  \bar{e}_{\Downdown}
  \end{matrix}
  \ , \quad
  \begin{matrix}
  u^c_{\Upup}
  \\[.5ex]
  d^c_{\Upup}
  \end{matrix}
  \,\leftrightarrow\,
  \begin{matrix}
  \bar{u}^{\bar{c}}_{\Downdown}
  \\[.5ex]
  \bar{d}^{\bar{c}}_{\Downdown}
  \end{matrix}
  \ .
\end{equation}
The weak-colour transformations~(\ref{SU16}) could be accomplished
by three separate weak and colour $\Spin(10)$ steps~(\ref{SU16SU8}).

\section{Embedding the Pati-Salam group in SU(8)$_R$$\,\times\,$SU(8)$_L$}

The group $\SU(8)_R \times \SU(8)_L$ has rank 14,
its 14 diagonal generators
comprising the 5 bivector generators $I_k$
and the 9 hexavector generators $I_{klm}$ excluding $I_{rgb}$.
The group $\SU(8)_R \times \SU(8)_L$ has dimension $2{\times}63 = 126$,
comprising 21 bivector and 105 hexavector generators in $\Cl(10)$.
The bivectors are
the $6{+}15 = 21$ generators of the Pati-Salam group
$\Spin(4)_w \times \Spin(6)_c$, and consist of
$2{+}3 = 5$ diagonal generators $I_k$ and $4{+}12 = 16$
nondiagonal generators.
The 105 hexavector generators
consist of 9 diagonal generators $I_{klm}$,
$12{+}36 = 48$ products of a diagonal quadvector $I_{kl}$
and a nondiagonal weak or colour bivector,
and $3{\times}16 = 48$ products of a diagonal colour bivector $I_k$
and a nondiagonal quadvector with 2 weak bits and 2 colour bits.
The $4{+}12 = 16$ nondiagonal bivectors
and $12{+}36 = 48$ hexavector products of $I_{kl}$ and a nondiagonal bivector
combine to $16{+}48 = 64$ weak and colour generators that flip 2 bits.
The 48 hexavector products of $I_k$ and a nondiagonal quadvector
flip 2 weak bits and 2 colour bits.

The fermions (and gauge bosons) separate
into two distinct conjugate representations
of $\SU(8)_R \times \SU(8)_L$.
One of the spinor representations contains
8 right-handed fermions $\psi_\Upup$
($\psi$ running over $\nu_e$, $e$, $u^c$, $d^c$, $c = r,g,b$)
transforming under $\SU(8)_R$,
together with
8 right-handed antifermions $\bar{\psi}_\Downdown$
transforming under $\SU(8)_L$,
while the conjugate representation contains
8 left-handed antifermions $\bar{\psi}_\Updown$
(conjugates of $\psi_\Upup$)
transforming under the conjugate $\SU(8)_R$,
together with
8 left-handed fermions $\psi_\Downup$
(conjugates of $\bar{\psi}_\Downdown$)
transforming under the conjugate $\SU(8)_L$.
Without loss of generality, restrict to the spinor representation
of $\SU(8)_R \times \SU(8)_L$
containing
right-handed fermions $\psi_\Upup$
and right-handed antifermions $\bar{\psi}_\Downdown$.

The nondiagonal generators of $\SU(8)_R \times \SU(8)_L$ split into
Pati-Salam generators that flip 2 bits,
and non-Pati-Salam generators that flip 4 bits.
The $4{+}12 = 16$ bivector+hexavector weak $\SU(8)_R \times \SU(8)_L$
generators that flip 2 bits
generate $\Spin(4)_w = \SU(2)_R \times \SU(2)_L$ transformations
(note that each $\leftrightarrow$ accounts for 2 transformations
$\rightarrow$ and $\leftarrow$)
\begin{subequations}
\label{nueudUpup}
\begin{alignat}{5}
\label{nueudUpupw}
  \SU(8)_R
  \supset 
  \SU(2)_R
  &:
  \quad 
  &
  \nu_{\Upup}
  &
  \,\leftrightarrow\,
  e_{\Upup}
  \ ,
  &
  \quad
  u^c_{\Upup}
  &
  \,\leftrightarrow\,
  d^c_{\Upup}
  \ ,
\\
\label{nueudDowndownw}
  \SU(8)_L
  \supset 
  \SU(2)_L
  &:
  \quad 
  &
  \bar{\nu}_{\Downdown}
  &
  \,\leftrightarrow\,
  \bar{e}_{\Downdown}
  \ ,
  &
  \bar{u}^{\bar c}_{\Downdown}
  &
  \,\leftrightarrow\,
  \bar{d}^{\bar c}_{\Downdown}
  \ .
\end{alignat}
\end{subequations}
The $12{+}36 = 48$ bivector+hexavector colour $\SU(8)_R \times \SU(8)_L$
generators that flip 2 bits generate $\Spin(6)_c$ transitions
\begin{subequations}
\label{nueudDowndown}
\begin{alignat}{5}
\label{nuuddUpupw}
  \SU(8)_R
  \supset 
  \SU(3)_{c,R}
  &:
  \ 
  &
  u^c_\Upup
  &
  \,\leftrightarrow\,
  u^{c^\prime}_\Upup
  \ , \quad
  &
  d^c_{\Upup}
  &
  \,\leftrightarrow\,
  d^{c^\prime}_{\Upup}
  \ ,
\\
\label{nuuddDowndownw}
  \SU(8)_L
  \supset 
  \SU(3)_{c,L}
  &:
  \quad
  &
  \bar{u}^{\bar c}_\Downdown
  &
  \,\leftrightarrow\,
  \bar{u}^{{\bar c}^\prime}_\Downdown
  \ ,
  &
  \bar{d}^{\bar c}_{\Downdown}
  &
  \,\leftrightarrow\,
  \bar{d}^{{\bar c}^\prime}_{\Downdown}
  \ ,
\\
\label{nueudUpupc}
  \SU(8)_R
  \supset 
  \frac{\Spin(6)_{c,R}}{\SU(3)_{c,R}}
  &:
  \quad
  &
  \nu_{\Upup}
  &
  \,\leftrightarrow\,
  u^c_{\Upup}
  \ ,
  &
  e_{\Upup}
  &
  \,\leftrightarrow\,
  d^c_{\Upup}
  \ ,
\\
\label{nueudDowndownc}
  \SU(8)_L
  \supset 
  \frac{\Spin(6)_{c,L}}{\SU(3)_{c,L}}
  &:
  \quad
  &
  \bar{\nu}_{\Downdown}
  &
  \,\leftrightarrow\,
  \bar{u}^{\bar c}_{\Downdown}
  \ ,
  &
  \bar{e}_{\Downdown}
  &
  \,\leftrightarrow\,
  \bar{d}^{\bar c}_{\Downdown}
  \ .
\end{alignat}
\end{subequations}
The diagonal factors $I_{kl}$ that go into hexavector generators
of the Pati-Salam transitions~(\ref{nueudUpup}) and~(\ref{nueudDowndown})
serve to distinguish the transitions into separate representations,
and do not produce generators outside the Pati-Salam group.
The 48 hexavector $\SU(8)_R \times \SU(8)_L$ non-Pati-Salam $\Spin(10)$
transformations that simultaneously flip 2 weak bits and 2 colour bits are
\begin{subequations}
\label{SU8}
\begin{alignat}{7}
  \frac{\SU(8)_R}{\SU(2)_R \times \Spin(6)_{c,R}}
  &:
  \quad
  &
  \nu_\Upup &
  \,\leftrightarrow\,
  d^c_\Upup
  \ , \quad
  &
  e_\Upup
  &
  \,\leftrightarrow\,
  u^c_\Upup
  \ , \quad
  &
  u^c_\Upup
  &
  \,\leftrightarrow\,
  d^{c^\prime}_\Upup
  \ ,
\\
  \frac{\SU(8)_L}{\SU(2)_L \times \Spin(6)_{c,L}}
  &:
  \quad
  &
  \bar{\nu}_\Downdown &
  \,\leftrightarrow\,
  \bar{d}^{\bar{c}}_\Downdown
  \ ,
  &
  \bar{e}_\Downdown
  &
  \,\leftrightarrow\,
  \bar{u}^{\bar{c}}_\Downdown
  \ ,
  &
  \bar{u}^{\bar{c}}_\Downdown
  &
  \,\leftrightarrow\,
  \bar{d}^{\bar{c}^\prime}_\Downdown
  \ .
\end{alignat}
\end{subequations}
The weak-colour transformations~(\ref{SU8}) could be accomplished
by two separate weak and colour Pati-Salam steps.

\end{appendices}

\bibliography{bh}

@PREAMBLE{ {\providecommand{\noopsort}[1]{}} }

@Article{Agrawal:2020,
       author = "Agrawal, Pankaj and Saha, Debashis and Xu, Ling-Xiao and Yu, Jiang-Hao and Yuan, C.-P.",
        title = "Determining the shape of the {H}iggs potential at future colliders",
         year = "2020",
      journal = "Phys.\ Rev.\ D",
       volume = "101",
          eid = "075023",
archivePrefix = "arXiv",
 primaryClass = "hep-ph",
       eprint = "1907.02078",
          doi = "10.1103/PhysRevD.101.075023"
}

@Article{Alvarez-Gaume:1983b,
    author = "{\'A}lvarez-Gaum{\'e}, Luis and Witten, Edward",
    title = "Gravitational anomalies",
    year = "1983",
    journal = "Nucl.\ Phys.\ B",
    volume = "234",
    pages = "269--330",
    doi = "10.1016/0550-3213(84)90066-X"
}

@Inproceedings{Alvarez-Gaume:2022,
      author="{\'A}lvarez-Gaum{\'e}, Luis and V{\'a}zquez-Mozo, Miguel {\'A}.",
      title="Anomalies and the {G}reen-{S}chwarz Mechanism",
      booktitle = "Handbook of Quantum Gravity",
      year="2023",
      editor    = "Bambi, C. and Modesto, L. and Shapiro I. L.",
      publisher = "Springer",
      address = "Singapore",
      archivePrefix="arXiv",
      primaryClass="hep-th",
      eprint="2211.06467",
      doi = "10.1007/978-981-19-3079-9_68-1"
}

@Article{Angelantonj:2002,
	author = "Angelantonj, C. and Sagnotti, A.",
	title = "Open strings",
	year = 2002,
	journal = "Phys.\ Rept.",
	volume = "371",
	pages = "1--150",
archivePrefix = "arXiv",
       eprint = "hep-th/0204089",
	doi = "10.1016/s0370-1573(02)00273-9"
}

@Article{Baer:2015,
    author = "Baer, Howard and Barger, Vernon and Savoy, Mike",
    title = "Supergravity gauge theories strike back: there is no crisis for {SUSY} but a new collider may be required for discovery",
    year = "2015",
    journal = "Physica Scripta",
    volume = "90",
    eid = "068003",
      archivePrefix  = "arXiv",
      primaryClass   = "hep-ph",
      eprint         = "1502.04127",
    doi = "10.1088/0031-8949/90/6/068003"
}

@Article{Baez:2009dj,
      author         = "Baez, John C. and Huerta, John",
      title          = "The Algebra of Grand Unified Theories",
      journal        = "Bull.\ Am.\ Math.\ Soc.",
      volume         = "47",
      year           = "2010",
      pages          = "483--552",
      archivePrefix  = "arXiv",
      primaryClass   = "hep-th",
      eprint         = "0904.1556",
      doi            = "10.1090/S0273-0979-10-01294-2",
}

@Misc{Bao:2020,
      author="Bao, Jiakang and He, Yang-Hui and Hirst, Edward and Pietromonaco, Stephen",
      title="Lectures on the {C}alabi-{Y}au Landscape",
      year="2020",
      archivePrefix="arXiv",
      primaryClass="hep-th",
      eprint="2001.01212",
      doi = "10.48550/arXiv.2001.01212"
}

@Book{Becker:2007,
     author    = "Becker, Katrin and Becker, Melanie and Schwarz, John",
     title     = "String theory and {M}-theory: A modern introduction",
     publisher = "Cambridge University Press",
      address   = "Cambridge, England",
     year      = "2007",
     doi       = "10.1017/CBO9780511816086"
}

@Article{Bergshoeff:2000,
   author="Bergshoeff, Eric A. and de Roo, Mees and de Wit, Tim C. and Eyras, Eduardo and Panda, Sudhakar",
   title="T-duality and actions for non-{BPS} {D}-branes",
   year="2000",
   journal="JHEP",
   volume="05",
   pages="009",
      archivePrefix="arXiv",
      eprint="hep-th/0003221",
   doi={10.1088/1126-6708/2000/05/009}
}

@Book{Besse:1997,
     author    = "Besse, Arthur L.",
     title     = "Einstein Manifolds",
     journal   = "Ergebnisse der Mathematik und ihrer Grenzgebiete 3. Folge Band 10, A Series of Modern Surveys in Mathematics",
     volume    = "10",
     publisher = "Springer-Verlag",
     address   = "Berlin Heidelberg GmbH",
     year      = "1997",
     pagetotal = "512",
           doi = "10.1007/978-3-540-74311-8"
}

@Article{Bluhm:1989,
    author = "Bluhm, Robert and Samuel, Stuart",
    title = "Off-shell conformal field theory at the one-loop level",
    year = "1989",
    journal = "Nucl.\ Phys.\ B",
    volume = "325",
    pages = "275--328",
    doi = "10.1016/0550-3213(89)90458-6"
}

@Misc{Bose:2022,
      shortauthor="{Bose et al.}",
      author="{Bose et al. (322 authors)}",
      title="Report of the Topical Group on Physics Beyond the Standard Model at Energy Frontier for {S}nowmass 2021",
      year="2022",
      archivePrefix="arXiv",
      primaryClass="hep-ph",
      eprint="2209.13128",
      doi = "10.48550/arXiv.2209.13128"
}

@Article{Bott:1959,
 author = "Raoul Bott",
 title = "The Stable Homotopy of the Classical Groups",
 year = "1959",
 journal = "Annals of Mathematics",
 volume = "70",
 pages = "313--337",
 publisher = "Annals of Mathematics",
 doi = "10.2307/1970106"
}

@Article{Bott:1970,
     author    = "Bott, Raoul",
     title     = "The Periodicity Theorem For The Classical Groups And Some Of Its Applications",
     journal   = "Advances in Mathematics",
     volume    = "4",
     year      = "1970",
     pages     = "353--411",
     doi       = "10.1016/0001-8708(70)90030-7"
}

@Article{Brauer:1935,
    author      = "Brauer, Richard and Weyl, Hermann",
    title       = "Spinors in $n$ Dimensions",
    year	= "1935",
    journal	= "American Journal of Mathematics",
    volume	= "57",
    pages	= "425--449",
    doi         = "10.2307/2371218"
}

@Article{Buttazzo:2013,
   author="Buttazzo, Dario and Degrassi, Giuseppe and Giardino, Pier Paolo and Giudice, Gian F. and Sala, Filippo and Salvio, Alberto and Strumia, Alessandro",
   title="Investigating the near-criticality of the {H}iggs boson",
   year="2013",
   journal="JHEP",
   volume="12",
   pages="089",
      archivePrefix  = "arXiv",
      primaryClass   = "hep-ph",
      eprint         = "1307.3536",
   doi="10.1007/jhep12(2013)089"
}

@Article{Candelas:1985,
      author         = "Candelas, P. and Horowitz, G. T. and Strominger, A. and Witten, E.",
      title          = "Vacuum Conﬁgurations for Superstrings",
      year           = "1985",
      journal        = "Nucl.\ Phys.\ B",
      volume         = "258",
      pages          = "46--74",
      doi            = "10.1016/0550-3213(85)90602-9"
}

@Book{Cartan:1908,
     author    = "Study, Eduard and Cartan, {\'E}lie",
     title     = "Nombres complexes",
     journal = "Encyclop{\'e}die des sciences math{\'e}matiques; tome 1, volume 1, fascicule 3",
     year      = "1908",
     pages     = "329--468",
     publisher = "Editions Jacques Gabay (2005)",
     address   = "Paris, France"
}

@Article{Coleman:1967,
     author    = "Coleman, Sidney and Mandula, Jeffrey",
     title     = "All Possible Symmetries of the {S} Matrix",
     journal   = "Phys.\ Rev.",
     volume    = "159",
     year      = "1967",
     pages     = "1251--1256",
     doi       = "10.1103/PhysRev.159.1251"
}

@Article{Constantin:2025,
      author="Constantin, L. and Kraml, S. and Mahmoudi, F.",
      title="The {LHC} has ruled out Supersymmetry -- really?",
      year="2025",
      journal = "Nucl.\ Phys.\ B",
      volume = "1018",
      eid = "117012",
      archivePrefix="arXiv",
      primaryClass="hep-ph",
      eprint="2505.11251",
      doi = "10.1016/j.nuclphysb.2025.117012"
}

@Article{Conway:1982,
    author = "Conway, J. H. and Sloane, N. J. A.",
    title = "On the enumeration of lattices of determinant one",
    year = "1982",
    journal = "Journal of Number Theory",
    volume = "15",
    pages = "83--94",
    doi = "10.1016/0022-314X(82)90084-1"
}

@Article{Coquereaux:1982,
    author = "Coquereaux, R.",
    title = "Modulo 8 periodicity of real {C}lifford algebras and particle physics",
    year = "1982",
    journal = "Phys.\ Lett.\ B",
    volume = "115",
    pages = "389--395",
    issn = "0370-2693",
    doi = "10.1016/0370-2693(82)90524-X"
}

@Book{Cornwell:1997,
     author    = "Cornwell, J. F.",
     title     = "Group Theory in Physics---An Introduction",
     publisher = "Academic Press",
      address   = "San Diego, CA, USA",
     year      = "1997",
     doi       = "10.1016/B978-0-12-189800-7.X5000-6"
}

@Misc{Boubaa:2020,
      author="Boubaa, Dris and Faisel, Gaber and Khalil, Shaaban",
      title="Beyond {SM} Physics and searches for {SUSY} at the {LHC}",
      year="2020",
      archivePrefix="arXiv",
      primaryClass="hep-ph",
      eprint="2005.08069",
      doi = "10.48550/arXiv.2005.08069"
}

@Article{Degrassi:2012,
   author="Degrassi, Giuseppe and Di Vita, Stefano and Elias-Mir{\'o}, Joan and Espinosa, Jos{\'e} R. and Giudice, Gian F. and Isidori, Gino and Strumia, Alessandro",
   title="Higgs mass and vacuum stability in the {S}tandard {M}odel at {NNLO}",
   year="2012",
   journal="JHEP",
   volume="08",
   pages="098",
      archivePrefix="arXiv",
      primaryClass="hep-ph",
      eprint="1205.6497",
   doi="10.1007/jhep08(2012)098"
}

@Article{deRham:1952,
    author = "{de Rham}, Georges",
    title = "Sur la r{\'e}ductibilit{\'e} d'un espace de {R}iemann",
    year = "1952",
    journal = "Commentarii mathematici {H}elvetici",
    volume = "26",
    pages = "328--344",
    doi = "10.1007/BF02564308"
}

@Article{Dienes:2006,
	author = "Dienes, Keith R.",
	title = "Statistics on the heterotic landscape: Gauge groups and cosmological constants of four-dimensional heterotic strings",
	year = "2006",
	journal = "Phys.\ Rev.\ D",
	volume = "73",
	eid = "106010",
      archivePrefix  = "arXiv",
      eprint         = "hep-th/0602286",
	doi = "10.1103/physrevd.73.106010"
}

@Article{Dynkin:1952a,
     author    = "Dynkin, E. B.",
     title     = "Semisimple subalgebras of semisimple {L}ie algebras",
     journal   = "Amer.\ Math.\ Soc.\ Translations, Series 2",
     volume    = "6",
     year      = "1957",
     pages     = "111--244",
     doi       = "10.1090/trans2/006"
}

@Article{Dynkin:1952b,
     author    = "Dynkin, E. B.",
     title     = "Maximal subgroups of the classical groups",
     journal   = "Amer.\ Math.\ Soc.\ Translations, Series 2",
     volume    = "6",
     year      = "1957",
     pages     = "245--378",
     doi       = "10.1090/trans2/006"
}

@Misc{Fox:2022,
      shortauthor    = "{Fox et al.}",
      author         = "{Fox et al. (56 authors)}",
      title="{TF}08 {S}nowmass Report: {BSM} Model Building",
      year="2022",
      archivePrefix="arXiv",
      primaryClass="hep-ph",
      eprint="2210.03075",
      doi = "10.48550/arXiv.2210.03075"
}

@Article{Friedan:1986,
    author = "Friedan, Daniel and Martinec, Emil and Shenker, Stephen",
    title = "Conformal invariance, supersymmetry and string theory",
    year = "1986",
    journal = "Nucl.\ Phys.\ B",
    volume = "271",
    pages = "93--165",
    doi = "10.1016/S0550-3213(86)80006-2"
}

@Article{Fritzsch:1975,
    author = "Fritzsch, Harald and Minkowski, Peter",
    title  = "Unified Interactions of Leptons and Hadrons",
   journal = "Annals of Physics",
      year = "1975",
    volume = "93",
     pages = "193--266",
     doi   = "10.1016/0003-4916(75)90211-0"
}

@article{Fujikawa:1988,
    author = "Fujikawa, Kazuo and Inagaki, Takeshi and Suzuki, Hiroshi",
    title = "{BRS} anomaly and the {W}eyl freedom in string theory",
    year = "1988",
    journal = "Phys.\ Lett.\ B",
    volume = "213",
    pages = "279--284",
    doi = "10.1016/0370-2693(88)91761-3"
}

@Inproceedings{Georgi:1975,
     author    = "Georgi, Howard",
     booktitle = "Particles and Fields -- 1974, Proc. Meeting of the APS Division of Particles and Fields, Williamsburg, Virginia",
     editor    = "Carlson, C. E.",
     year      = "1975",
     pages     = "575",
     publisher = "AIP, New York"
}

@Article{Gerasimov:2000,
   author="Gerasimov, Anton A. and Shatashvili, Samson L.",
   title="On exact tachyon potential in open string field theory",
   year="2000",
   journal="JHEP",
   volume="10",
   pages="034",
      archivePrefix="arXiv",
      eprint="hep-th/0009103",
   doi="10.1088/1126-6708/2000/10/034"
}

@Article{Goddard:1973,
    author = "Goddard, P. and Goldstone, J. and Rebbi, C. and Thorn, C. B.",
    title = "Quantum dynamics of a massless relativistic string",
    year = "1973",
    journal = "Nucl.\ Phys.\ B",
    volume = "56",
    pages = "109--135",
    doi = "10.1016/0550-3213(73)90223-X"
}

@Article{Goldstone:1962,
  author = "Goldstone, Jeffrey and Salam, Abdus and Weinberg, Steven",
  title = "Broken Symmetries",
  year = "1962",
  journal = "Phys.\ Rev.",
  volume = "127",
  pages = "965--970",
  doi = "10.1103/PhysRev.127.965"
}

@Book{Green:1987a,
     author    = "Green, Michael B. and Schwarz, John H. and Witten, Edward",
     title     = "Superstring Theory: Introduction",
     publisher = "Cambridge University Press",
     address   = "Cambridge, England",
     year      = "1987",
     doi       = "10.1017/CBO9781139248563"
}

@Article{Gross:1985a,
    author = "Gross, David J. and Harvey, Jeffrey A. and Martinec, Emil and Rohm, Ryan",
    title = "Heterotic string theory ({I}). {T}he free heterotic string",
    year = "1985",
    journal = "Nucl.\ Phys.\ B",
    volume = "256",
    pages = "253--284",
    doi = "10.1016/0550-3213(85)90394-3"
}

@Article{Hamilton:2022b,
      author         = "Hamilton, Andrew J. S. and McMaken, Tyler",
      title          = "Unification of the four forces in the {S}pin(11,1) geometric algebra",
      year           = "2023",
      journal        = "Physica Scripta",
      volume         = "98",
      eid            = "085306",
      archivePrefix  = "arXiv",
      primaryClass   = "hep-th",
      eprint         = "2307.01243",
      doi            = "10.1088/1402-4896/acdaff"
}

@Article{Hamilton:2023a,
      author         = "Hamilton, Andrew J. S.",
      title          = "The Supergeometric Algebra",
      year           = "2023",
      journal        = "Adv.\ App.\ Clifford Algebras",
      volume         = "33",
      eid            = "12",
      archivePrefix  = "arXiv",
      primaryClass   = "math-ph",
      eprint         = "2212.11998",
      doi            = "10.1007/s00006-022-01256-6"
}

@Article{Hamilton:2026,
    author = "Hamilton, Andrew and McMaken, Tyler",
    title = "A {C}lifford algebra approach to bosonic strings with fermionic boundaries",
    year = "2026",
    journal = "Phil.\ Trans.\ Roy.\ Soc.\ A",
    volume = "384",
    number = "2326",
    eid = "20250095",
      archivePrefix  = "arXiv",
      primaryClass   = "hep-th",
      eprint         = "2611.18780",
    doi = "10.1098/rsta.2025.0095"
}

@Article{Hamilton:2026b,
      author         = "Hamilton, Andrew J. S. and McMaken, T.",
      title          = "Clifford(11,1) String Theory {II}: {S}trings",
      year           = "2027",
      journal        = "Advances in Applied Clifford Algebras",
      volume         = "37",
      eid            = "2",
      doi            = "10.1007/s00006-026-01474-2"
}

@Book{Hawkins:2000,
     author    = "Hawkins, Thomas",
     title     = "Emergence of the theory of {L}ie groups: an essay in the history of mathematics 1869--1926",
     publisher = "Springer-Verlag",
     address   = "New York",
     year      = "2000",
     ISBN      = "9780387989631",
     doi       = "10.1007/978-1-4612-1202-7"
}

@Article{Hiller:2024,
      author="Gudrun Hiller and Tim H{\"o}hne and Daniel F. Litim and Tom Steudtner",
      title="Vacuum Stability in the Standard Model and Beyond",
      year="2024",
      journal="Phys.\ Rev.\ D",
      volume="110",
      eid="115017",
      archivePrefix="arXiv",
      primaryClass="hep-ph",
      eprint="2401.08811",
      doi="10.1103/PhysRevD.110.115017"
}

@Inproceedings{Kazakov:2000ra,
      author         = "Kazakov, D. I.",
      title          = "Beyond the standard model: {I}n search of supersymmetry",
      booktitle      = "2000 European School of high-energy physics, Caramulo, Portugal, 20 Aug-2 Sep 2000: Proceedings",
      year           = "2000",
      pages          = "125--199",
      archivePrefix  = "arXiv",
      eprint         = "hep-ph/0012288",
      doi = "10.48550/arXiv.hep-ph/0012288"
}

@Article{King:2021b,
	author = "King, Stephen F. and Pascoli, Silvia and Zhou, Ye-Ling and Turner, Jessica",
	title = "Confronting {SO}(10) {GUT}s with proton decay and gravitational waves",
	year = "2021",
	journal = "JHEP",
	volume = "10",
	pages = "225",
      archivePrefix  = "arXiv",
      primaryClass   = "hep-ph",
      eprint         = "2106.15634",
	doi = "10.1007/jhep10(2021)225"
}

@Article{Kostelecky:1988,
    author = "Kosteleck{\'y}, V. Alan and Samuel, Stuart",
    title = "The static tachyon potential in the open bosonic string theory",
    year = "1988",
    journal = "Phys.\ Lett.\ B",
    volume = "207",
    pages = "169--173",
    doi = "10.1016/0370-2693(88)91410-4"
}

@Article{Mandula:2015,
     author    = "Mandula, Jeffrey E.",
     title     = "Coleman-{M}andula theorem",
     journal   = "Scholarpedia",
     volume    = "10(6)",
     year      = "2015",
     eid       = "7476",
     doi       = "10.4249/scholarpedia.7476"
}

@Article{Marcus:1987,
    author = "Marcus, Neil and Sagnotti, Augusto",
    title = "Group theory from ``quarks'' at the ends of strings",
    year = "1987",
    journal = "Phys.\ Lett.\ B",
    volume = "188",
    pages = "58--64",
    doi = "10.1016/0370-2693(87)90705-2"
}

@Article{Martin:2015,
   author="Martin, Stephen P.",
   title="Four-loop standard model effective potential at leading order in {QCD}",
   year="2015",
   journal="Phys.\ Rev.\ D",
   volume="92",
   eid="054029",
      archivePrefix="arXiv",
      primaryClass="hep-ph",
      eprint="1508.00912",
   DOI="10.1103/physrevd.92.054029"
}

@Article{Miller:1972,
  author = "Miller, G. and Bloom, E. D. and Buschhorn, G. and Coward, D. H. and DeStaebler, H. and Drees, J. and Jordan, C. L. and Mo, L. W. and Taylor, R. E. and Friedman, J. I. and Hartmann, G. C. and Kendall, H. W. and Verdier, R.",
  title = "Inelastic Electron-Proton Scattering at Large Momentum Transfers and the Inelastic Structure Functions of the Proton",
  year = "1972",
  journal = "Phys.\ Rev.\ D",
  volume = "5",
  pages = "528--544",
  doi = "10.1103/PhysRevD.5.528"
}

@Book{Moroianu:2007,
    author="Moroianu, Andrei",
    title="Lectures on K{\"a}hler Geometry",
    year="2007",
    series="London Mathematical Society Student Texts",
    publisher="Cambridge University Press",
      address   = "Cambridge, England",
    doi="10.1017/CBO9780511618666"
}

@Article{Nomizu:1961,
    author = "Nomizu, Katsumi",
    title = "Recent development in the theory of connections and holonomy groups",
    year = "1961",
    journal = "Advances in Mathematics",
    volume = "1",
    pages = "1--49",
    doi = "10.1016/0001-8708(65)90035-6"
}

@Article{Pati:1974,
     author    = "Pati, Jogesh C. and Salam, Abdus",
     title     = "Lepton number as the fourth color",
     journal   = "Phys.\ Rev.\ D",
     volume    = "10",
     year      = "1974",
     pages     = "275--289",
     doi       = "10.1103/PhysRevD.10.275"
}

@Article{Paton:1969,
     author    = "Paton, J. E. and Chan, Hong-Mo",
     title     = "Generalized {V}eneziano model with isospin",
     journal   = "Nucl.\ Phys.\ B",
     volume    = "10",
     year      = "1969",
     pages     = "516--520",
     doi       = "10.1016/0550-3213(69)90038-8"
}

@Article{Polchinski:1995mt,
      author         = "Polchinski, Joseph",
      title          = "Dirichlet Branes and {R}amond-{R}amond char\-ges",
      journal        = "Phys.\ Rev.\ Lett.",
      volume         = "75",
      year           = "1995",
      pages          = "4724--4727",
      archivePrefix  = "arXiv",
      eprint         = "hep-th/9510017",
      doi            = "10.1103/PhysRevLett.75.4724",
      reportNumber   = "NSF-ITP-95-122",
      SLACcitation   = "%%CITATION = HEP-TH/9510017;%%"
}

@Misc{Polchinski:1997,
      title="{TASI} Lectures on {D}-Branes",
      author="Joseph Polchinski",
      year="1997",
      archivePrefix="arXiv",
      eprint="hep-th/9611050",
      doi = "10.48550/arXiv.hep-th/9611050"
}

@Book{Polchinski:1998a,
     author    = "Polchinski, Joseph",
     title     = "String Theory Volume I: An Introduction to the Bosonic String",
     publisher = "Cambridge University Press",
      address   = "Cambridge, England",
     year      = "1998",
     doi       = "10.1017/CBO9780511816079"
}

@Article{Polyakov:1981,
      author    = "Polyakov, A. M.",
      title     = "Quantum geometry of bosonic strings",
      year      = "1981",
      journal   = "Phys.\ Lett.\ B",
      volume    = "103",
      pages     = "207--210",
      doi       = "10.1016/0370-2693(81)90743-7"
}

@Article{Reyes:2022,
   author="Reyes, Edilson and Fazio, Raffaele",
   title="High-Precision Calculations of the {H}iggs Boson Mass",
   year="2022",
   journal="Particles",
   volume="5",
   number="1",
   pages="53--73",
      archivePrefix  = "arXiv",
      primaryClass   = "hep-ph",
      eprint         = "2112.15295",
   doi="10.3390/particles5010006"
}

@Article{Samuel:1988,
    author = "Samuel, Stuart",
    title = "Covariant off-shell string amplitudes",
    year = "1988",
    journal = "Nucl.\ Phys.\ B",
    volume = "308",
    pages = "285--316",
    doi = "10.1016/0550-3213(88)90566-4"
}

@Article{Sen:1999a,
   author="Sen, Ashoke",
   title="Descent relations among bosonic {D}-branes",
   year="1999",
   journal="International Journal of Modern Physics A",
   volume="14",
   pages="4061--4077",
 archivePrefix = "arXiv",
        eprint = "hep-th/9902105",
   doi="10.1142/s0217751x99001901"
}

@Article{Sen:1999b,
   author="Sen, Ashoke",
   title="Supersymmetric world-volume action for non-{BPS} {D}-branes",
   year="1999",
   journal="JHEP",
   volume="10",
   pages="008",
 archivePrefix = "arXiv",
        eprint = "hep-th/9909062",
   doi="10.1088/1126-6708/1999/10/008"
}

@Article{Sen:2000,
   author="Sen, Ashoke and Zwiebach, Barton",
   title="Tachyon condensation in string field theory",
   year="2000",
   journal="JHEP",
   volume="03",
   pages="002",
archivePrefix = "arXiv",
       eprint = "hep-th/9912249",
   doi="10.1088/1126-6708/2000/03/002"
}

@Article{Sen:2003,
       author = "Sen, Ashoke",
        title = "Tachyons in String Theory",
         year = "2003",
      journal = "Annales Henri Poincar{\'e}",
       volume = "4",
        pages = "S31--S42",
          doi = "10.1007/s00023-003-0904-3"
}

@Article{Sen:2005,
	author = "Sen, Ashoke",
	title = "Tachyon dynamics in open string theory",
	year = "2005",
	journal = "Int.\ J.\ Mod.\ Phys.\ A",
	volume = "20",
	pages = "5513--5656",
 archivePrefix = "arXiv",
        eprint = "hep-th/0410103",
	doi = "10.1142/s0217751x0502519x"
}

@Article{Sher:1989,
    author = "Sher, Marc",
    title = "Electroweak {H}iggs potential and vacuum stability",
    year = "1989",
    journal = "Physics Reports",
    volume = "179",
    pages = "273--418",
    doi = "10.1016/0370-1573(89)90061-6"
}

@Article{Shirokov:2016,
       author = "Shirokov, D. S.",
        title = "On some {L}ie groups containing spin group in {C}lifford algebra",
         year = "2016",
      journal = "JGSP",
       volume = "42",
        pages = "73--94",
archivePrefix = "arXiv",
 primaryClass = "math-ph",
       eprint = "1607.07363",
          doi = "10.7546/jgsp-42-2016-73-94"
}

@Article{Sohnius:1985,
    author = "Sohnius, Martin F.",
    title = "Introducing supersymmetry",
    year = "1985",
    journal = "Physics Reports",
    volume = "128",
    pages = "39--204",
    doi = "10.1016/0370-1573(85)90023-7"
}

@Article{Susskind:1970,
     author    = "Susskind, L.",
     title     = "Dual-symmetric theory of hadrons.--{I}",
     journal   = "Il Nuovo Cimento A",
     volume    = "69",
     year      = "1970",
     pages     = "457--496",
     doi       = "10.1007/BF02726485"
}

@Article{Takenaka:2020,
      shortauthor    = "{Takenaka et. al.}",
      author         = "{Takenaka, A. et al. (The Super-Kamiokande Collaboration, 214 authors)}",
	title = "Search for Proton Decay via $p \rightarrow e^+ \pi^0$ and $p \rightarrow \mu^+ \pi^0$ with an enlarged fiducial volume in {S}uper-{K}amiokande {I}-{IV}",
	year = "2020",
	journal = "Phys.\ Rev.\ D",
	volume = "102",
	eid = "112011",
      archivePrefix  = "arXiv",
      primaryClass   = "hep-ex",
      eprint         = "2010.16098",
	doi = "10.1103/physrevd.102.112011"
}

@Article{Weinberg:1967,
     author    = "Weinberg, Steven",
     title     = "A Model of Leptons",
     journal   = "Phys.\ Rev.\ Lett.",
     volume    = "19",
     year      = "1967",
     pages     = "1264--1266",
     doi       = "10.1103/PhysRevLett.19.1264"
}

@Article{Wilczek:1998,
     author    = "Wilczek, Frank",
     title     = "{SO(10)} marshals the particles",
     journal   = "Nature",
     year      = "1998",
     volume    = "394",
     pages     = "15",
     doi       = "10.1038/27761"
}

@Misc{Yamatsu:2015,
	author = "Yamatsu, Naoki",
      title="Finite-Dimensional {L}ie Algebras and Their Representations for Unified Model Building",
      year="2015",
      archivePrefix="arXiv",
      primaryClass="hep-ph",
      eprint="1511.08771",
      doi = "10.48550/arXiv.1511.08771"
}


\end{document}